\pdfoutput=1
\documentclass[12pt,letterpaper]{article}
\usepackage{float}
\usepackage{jheppub}
\usepackage[dvipsnames,table]{xcolor}
\usepackage{graphicx,amsmath,amssymb,multirow,array,bm,mathrsfs,bbold,bbm}
\usepackage{appendix}
\usepackage{footmisc}
\usepackage{epsf,amsfonts,slashed,soul}
\usepackage{lipsum}
\usepackage{microtype}
\usepackage{pifont}
\usepackage{dsfont}
\usepackage{tikz}
\usepackage{verbatim}
\usepackage{placeins}
\usepackage{physics}
\usepackage{comment}
\usepackage{amsthm}
\usepackage{cancel}
\usepackage{esint}

\newcommand{\be}{\begin{equation}}
\newcommand{\ee}{\end{equation}}
\newcommand{\bea}{\begin{eqnarray}}
\newcommand{\eea}{\end{eqnarray}}

\newtheorem{lemma}{Lemma}

\let\reviewbibliography\thebibliography
\renewcommand{\thebibliography}[1]{%
  \reviewbibliography{#1}%
  \setlength{\itemsep}{3pt plus 0.2ex minus 0.05ex}%
}
\hypersetup{
  pdftitle={A Toric Kinematic Space and a Two-Sided Crofton Formula},
  pdfdisplaydoctitle=true
}

\newcommand{\eqsp}[1]{\begin{equation}\begin{split}#1\end{split}\end{equation}}
\newcommand{\arccosh}{{\rm arccosh}}

\begin{document}

\title{A Toric Kinematic Space\\ and a Two-Sided Crofton Formula}

\author[a]{Bowen Chen,}
\author[b]{Bart{\l}omiej Czech,}
\author[b]{Ricardo Esp\'{i}ndola,}
\author[b]{and Dachen Zhang}

\affiliation[a]{School of Quantum \& Kavli Institute for Theoretical Sciences, University of Chinese Academy of Sciences, Beijing 100190, China}
\affiliation[b]{Chen-Ning Yang Institute for Advanced Study, Tsinghua University, Beijing 100084, China}

\emailAdd{chenbowen@ucas.ac.cn}
\emailAdd{bartlomiej.czech@gmail.com}
\emailAdd{ricardo.esro1@gmail.com}
\emailAdd{zdc18@tsinghua.org.cn}


\abstract{
We introduce a new kinematic space, which characterizes the entanglement structure of two-sided pure quantum states, including the thermofield double state. The new kinematic space has the topology of the Euclidean torus. Conditional mutual information supplies a natural top form on the toric kinematic space, which in the context of asymptotically AdS$_3$ two-sided black holes serves as the Crofton form. In the AdS$_3$/CFT$_2$ correspondence, the Crofton integral over the toric kinematic space vanishes in each Ryu-Takayanagi phase and localizes on a subset of phase transitions. Under generic assumptions, we prove that this phase transition locus necessarily wraps a nontrivial cycle on the kinematic torus, so it does not enclose a phase domain. This counterintuitive property---that loci of phase transitions are not phase boundaries---arises because global complementation is quotiented out in the definition of the torus. In the bulk, the phase transition locus wrapping a noncontractible cycle of the torus translates into a Crofton-type evaluation of differential entropy on some closed bulk curve; which cycle is wrapped decides on which side of the horizon the curve lives. Our analysis reveals previously unknown topological aspects of entanglement in two-sided asymptotically AdS$_3$ black holes. The construction is motivated by and advances the holographic entropy cone program: the relation between two-sided Crofton integrals and black hole entropy is a facet of the holographic entropy cone on infinitely many regions. 
}

\maketitle
\thispagestyle{empty}
\setcounter{page}{0}

\section{Introduction}

A modern perspective on the AdS/CFT correspondence \cite{Maldacena:1997re,Witten:1998qj} is that the bulk AdS geometry is a map of quantum entanglement in the CFT state \cite{Ryu:2006bv, Ryu:2006ef, Hubeny:2007xt, Swingle:2009bg, VanRaamsdonk:2010pw, Czech:2012bh, Swingle:2012wq, Maldacena:2013xja, Engelhardt:2014gca, Almheiri:2014lwa, Dong:2016eik}. This map typically organizes CFT entanglement by space, scale \cite{RG1, RG2} and internal directions \cite{Mollabashi:2014qfa, Karch:2014pma}, but it can also encapsulate more exotic entanglement structures and phenomena \cite{Balasubramanian:2014sra, Brown:2019python}, including a solution to the black hole information paradox \cite{Penington:2019npb, Penington:2019kki, Almheiri:2019psf, Almheiri:2019qdq}. The idea of mapping quantum entanglement using an auxiliary geometric structure has a close analogue in tensor networks, which are often used as toy models of holographic duality \cite{Swingle:2009bg, Swingle:2012wq, Pastawski:2015qua, Hayden:2016cfa}.

A distinct geometric structure useful for organizing quantum entanglement is {\bf kinematic space} \cite{Czech:2015qta}. It is a manifold whose point-like elements are finite-size systems, with a curvature two-form supplied by an infinitesimal limit of conditional mutual information. For a holographic CFT on one circle, the kinematic space enjoys dual interpretations: as the geometric space of boundary intervals or as the manifold of bulk geodesics. Multiple foundational concepts in the information-theoretic approach to the AdS$_3$/CFT$_2$ correspondence find a common origin and a natural home in kinematic space. This includes bulk curvature \cite{Czech:2019vih} and bulk parallel transport \cite{Chen:2022fbg}, the modular Berry holonomies \cite{Czech:2017zfq, Czech:2019vih} (analogues of Berry phases constructed from modular Hamiltonians), OPE blocks \cite{Czech:2016xec, Fitzpatrick:2016mtp}, the integral geometric description of bulk lengths \cite{Czech:2015qta, Czech:2017zfq}, and others. Up to discretization artifacts, the space of intervals on a circle has the same causal structure and isometries \cite{Czech:2015kbp} as the Multi-scale Entanglement Renormalization Ansatz (MERA) \cite{Vidal:2006sxo, Vidal:2008zz}---a tensor network, which efficiently prepares CFT$_2$ ground states. These properties endow the kinematic space of the CFT$_2$ ground state with a unique metric: that of two-dimensional de Sitter space \cite{Czech:2015qta}. 

\begin{figure}[t]
 \centering
     \includegraphics[width=0.99\textwidth]{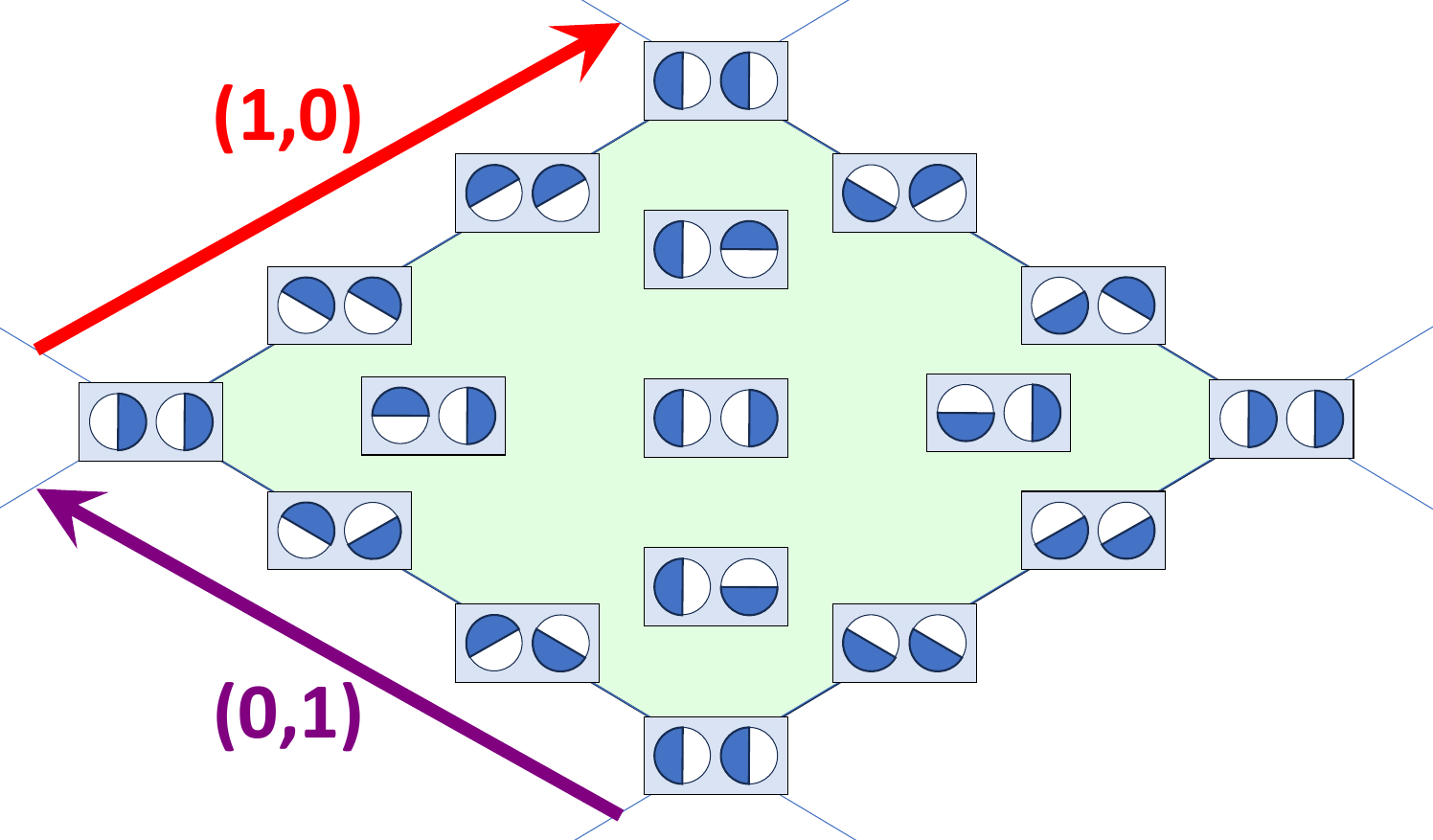}
     \caption{The kinematic torus as the space of equal-sized bidivisions of two circles. Fundamental cycles are half-rotations on each side; this operation is a cycle because it produces a complementation-equivalent bidivision. Going once around one circle is the cycle $(1, \pm 1)$.}
     \label{fig:torusscheme}
\end{figure} 

More than a decade after kinematic space v1.0 was introduced, we release a new version---one that is radically different in its detailed properties, but the same as the space of intervals in its quintessential, defining features. Here is a brief summary of its characteristics:
\begin{enumerate}
\item The new kinematic space characterizes entanglement properties of pure two-sided states, of which the thermofield double state is the most common example.
\item Thinking of each side as a circle, the new kinematic space comprises unions of semicircles on each side, modded out by complementation. Equivalently, it comprises [nearly] equal-sized bidivisions of each side; see Figure~\ref{fig:torusscheme}.
\item This kinematic space has the topology of the Euclidean torus.
\item The fundamental cycles of the torus define a subtle operation: moving half way around each side and taking the complement. Going once around a single side corresponds to cycles~$(1, \pm 1$).
\item The top form on the kinematic torus arises from an infinitesimal limit of conditional mutual information. Extending the nomenclature of~\cite{Czech:2015qta}, we refer to it as the Crofton form.
\item In the AdS$_3$/CFT$_2$ correspondence, bidivisions of boundary pure states are associated with bulk Ryu-Takayanagi (RT) surfaces \cite{Ryu:2006bv,Ryu:2006ef}. The Crofton form vanishes within each Ryu-Takayanagi phase and localizes on RT phase transitions.
\item Under mild assumptions, the locus of RT phase transitions localizes on nonintersecting loops, at least one of which wraps a nontrivial cycle on the torus. 
\item The last point means that the locus of phase transitions is not a \emph{phase boundary}. The geometric origin of this counterintuitive feature is that complementation is quotiented out from the definition of the torus.
\item Integrating the Crofton form over the torus produces geometric objects, which generalize differential entropy \cite{Balasubramanian:2013lsa}.
\end{enumerate}
\medskip 
Points 2, 5, 9 are analogues of the construction in \cite{Czech:2015qta}; this is why we call the new object a kinematic space. Points 6-8 characterize the phase structure of Ryu-Takayanagi surfaces in two-sided asymptotically AdS$_3$ black holes in topological terms. To our knowledge and understanding, this aspect of minimal surfaces in BTZ-like black holes is reported here for the first time.

We did not stumble upon the toric kinematic space randomly. Its form was suggested to us by the recently discovered infinite family of toric inequalities \cite{Czech:2023xed, Czech:2024rco}, which co-define the holographic entropy cone \cite{Bao:2015bfa}. Indeed, the statement
\begin{equation}
\oiint_{\rm torus} \textrm{(Crofton form)} \geq S(\textrm{black hole}),
\label{eq:toricinfschematic}
\end{equation}
appropriately labeled, is the first known holographic entropy inequality for infinitely many regions. We know this because the technical version of (\ref{eq:toricinfschematic})---inequality~(\ref{continuumLR})---is the infinite-party limit of inequalities~(\ref{eq:toric}). Many statements proved in this paper would have been far more difficult to understand and prove without recourse to discrete precursors, which are organized around inequalities~(\ref{eq:toric}). For this reason, we view the invention of the toric kinematic space as an application of the holographic entropy cone program.

We give a cross-referenced overview of our results in Section~\ref{sec:overview}, after reviewing the necessary background on differential entropy (Section~\ref{sec:diffent}) and the dihedral inequalities (Section~\ref{sec:dihedral}).
\medskip

\paragraph{Organization} Section~\ref{sec:review} contains the necessary background and a guide to our key results. Section~\ref{sec:entropyineq} introduces the toric kinematic space and the two-sided Crofton form. Section~\ref{sec:bhappl} applies the construction to a two-sided black hole. In Section~\ref{sec:constraints}, we consider the distribution of phases of Ryu-Takayanagi surfaces on the kinematic torus. Section~\ref{sec:topcycles} discusses the topological aspects of phase transitions; we show that the loci of phase transitions form nonintersecting loops, at least one of which wraps a nontrivial cycle. Section~\ref{sec:loopsdiffent} analyzes how the two-sided Crofton formula relates to differential entropy. The Discussion section sketches generalizations and potential applications. We illustrate our conclusions in the setting of the two-sided BTZ black hole \cite{Banados:1992wn} in Appendix~\ref{App:BTZ}. Appendices~\ref{app:physical-realizability} and \ref{app:continuumloop} contain auxiliary calculations.

\section{Review and preliminaries}
\label{sec:review}

\subsection{Differential entropy, Crofton formula, kinematic space}
\label{sec:diffent}

This material originally appeared in \cite{Czech:2015qta}; see also \cite{Balasubramanian:2013lsa, Headrick:2014eia, Czech:2014ppa}.

\paragraph{Differential entropy} Consider a static asymptotically AdS$_3$ spacetime and let $0 \leq \theta < 2\pi$ (with $\theta \equiv \theta + 2\pi$) be a coordinate on an equal time slice of its asymptotic boundary. We wish to study a closed bulk curve $\mathcal{C}$, which lives on a static slice of the bulk spacetime. If curve $\mathcal{C}$ is smooth, one can characterize it by producing the complete family of its tangent geodesics.\footnote{The discussion can also be generalized to certain non-smooth curves; see \cite{Czech:2014ppa}.}

Let us identify geodesics by their left and right boundary endpoints at $\theta=u$ (left endpoint) and $\theta=v$ (right endpoint). This parameterization of geodesics breaks down when the spacetime admits multiply wrapped geodesics; examples where this happens include the conical defect geometry and the BTZ black hole \cite{Banados:1992wn}. This complication plays a significant role in the present paper. If we temporarily ignore it, however, then we can think of the manifold spanned by $u$ and $v$ in two ways: as the space of oriented geodesics or as the space of boundary intervals $(u,v)$. In that latter meaning, we refer to the manifold as {\bf kinematic space} \cite{Czech:2015qta}. 

Under the simplest circumstances, demanding that a geodesic be tangent to $\mathcal{C}$ gives a single condition on $u$ and $v$. For example, one can use $v$ as a free parameter and assert that a geodesic with endpoints $(u,v)$ is tangent to $\mathcal{C}$ when $u$ satisfies a certain functional dependence on $v$:
\begin{equation}
{\rm tangency\!:} \quad u = u(v) 
\label{eq:tangency}
\end{equation}
We can of course treat $u$ and $v$ in a more egalitarian way and express tangency to $\mathcal{C}$ more abstractly as `a curve in kinematic space.' A crucial fact about the spacetime curve $\mathcal{C}$ and the `tangency curve' in kinematic space is the following relationship \cite{Balasubramanian:2013lsa}: 
\begin{equation}
\textrm{circumference of $\mathcal{C}$} = S_{\rm diff} \equiv \oint dv\, \frac{\partial S(u,v)}{\partial v} \Big|_{u = u(v)}
\label{diffent}
\end{equation}
Here $S(u,v)$ is the length of the geodesic that subtends interval $(u,v)$. The quantity on the right hand side of~(\ref{diffent}) is known as {\bf differential entropy}.

When the geodesic connecting boundary points $\theta=u$ and $\theta=v$ is the minimal surface homologous to $(u,v)$ then by the Ryu-Takayanagi proposal $S(u,v)$ is also the entanglement entropy of the boundary interval $(u,v)$.\footnote{Here and throughout the paper we set the dimensionful factor of $4G_N$ to unity and ignore the quantum corrections to the Ryu-Takayanagi formula \cite{Faulkner:2013ana, Engelhardt:2014gca}.\label{footass}} This is the reason why (\ref{diffent}) is referred to as differential \emph{entropy}. The BTZ spacetime is a canonical example where the geodesic connecting $u$ and $v$ is not necessarily the minimal surface homologous to $(u,v)$; see Section~\ref{sec:phases}. Once again, this complication will take on an additional significance further in the paper. 

\paragraph{Crofton formula}
Consider two different closed curves $\mathcal{C}_1$ and $\mathcal{C}_2$. Assume for simplicity that the curves do not intersect, though this assumption can be removed. Each curve comes with its own `tangency curve' $u_1(v)$ and $u_2(v)$ in $u$-$v$-space (kinematic space). Substituting~(\ref{diffent}) and using Stokes's theorem in kinematic space, we obtain:
\begin{align}
& \big(\textrm{circumference of $\mathcal{C}_1$}\big) - \big(\textrm{circumference of $\mathcal{C}_2$}\big) \nonumber \\
& \,\,\,\,\,\,\,\,\, = \oint dv\, \frac{\partial S(u,v)}{\partial v} \Big|_{u = u_1(v)} - \oint dv\, \frac{\partial S(u,v)}{\partial v} \Big|_{u = u_2(v)} 
= \int_R
du dv\, \frac{\partial^2 S(u,v)}{\partial u\, \partial v}
\label{stokes}
\end{align}
The region of integration $R$ lies between the two tangency curves, namely at fixed $v$ we integrate over $u_2(v) < u < u_1(v)$. Geometrically, the region comprises oriented geodesics with endpoints at $u$ and $v$, which intersect the larger curve $\mathcal{C}_1$ but do not reach the smaller curve $\mathcal{C}_2$. (Had we allowed the curves to intersect, a more careful statement would be necessary.)

If the bulk geometry does not contain horizons or dense matter sources then curve $\mathcal{C}_2$ in formula~(\ref{stokes}) can be shrunk to zero size. Horizons are an obvious obstruction to shrinking $\mathcal{C}_2$, but so are sufficiently dense matter sources. This is because the lensing effect causes deep-reaching geodesics to deflect and self-intersect \cite{Czech:2014ppa, Freivogel:2014lja}, whereupon they are not minimal surfaces for any boundary regions. The argument we are presenting can sometimes be adapted to accommodate non-minimal geodesics, but this relies on additional, non-generic assumptions \cite{Balasubramanian:2014sra}.

\begin{figure}[t]
 \centering
     \includegraphics[width=0.6\textwidth]{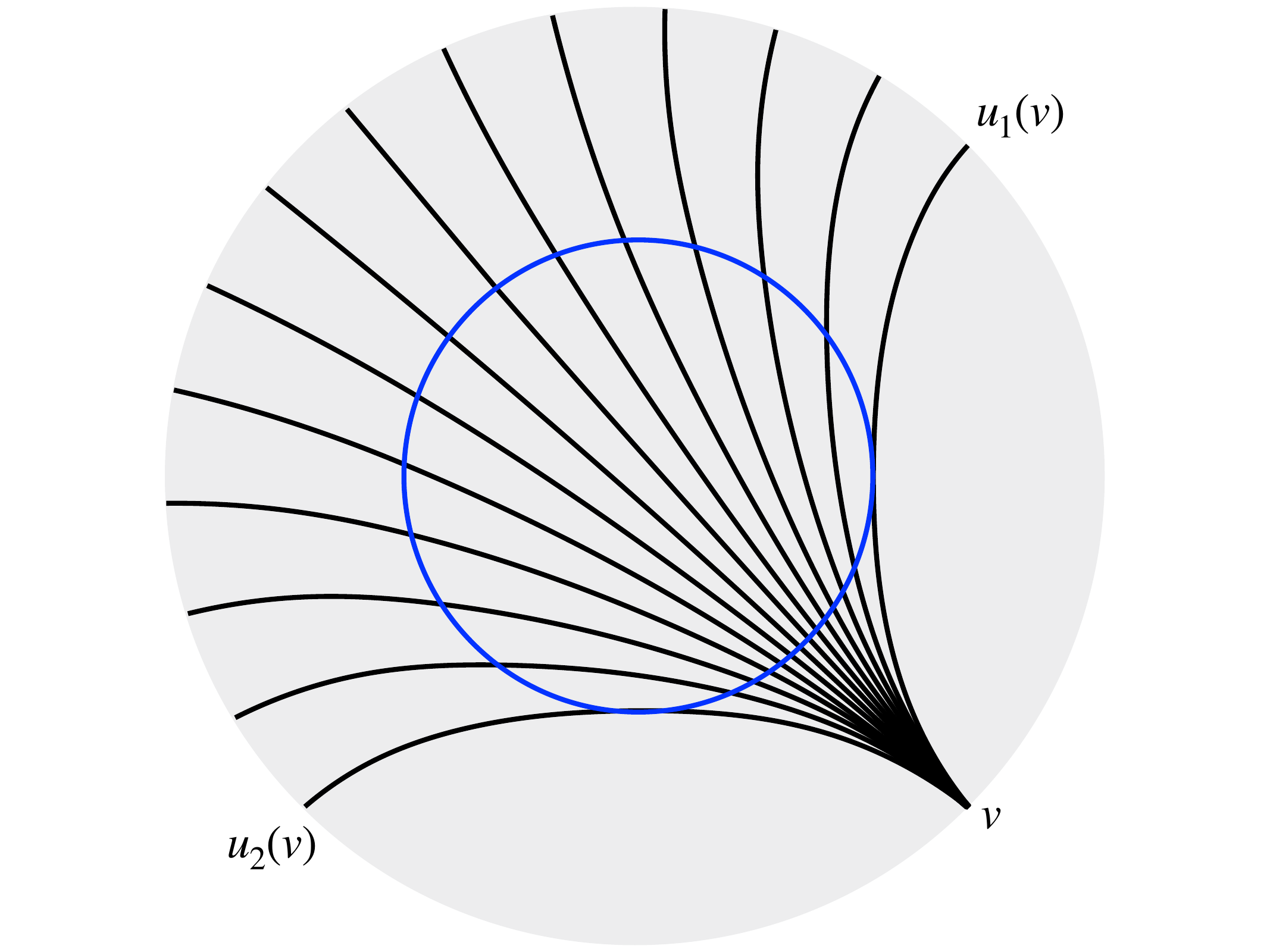}
     \caption{Intersecting geodesics at fixed $v$.}
     \label{Fig:intersecting}
\end{figure} 

Let us sidestep this complication and assume that $\mathcal{C}_2$ in formula~(\ref{stokes}) can be shrunk to zero size such that the tangency curve $u_2(v)$ in kinematic space remains well defined. If so, we can further deform $\mathcal{C}_2$ to $-\mathcal{C}_1$, that is the orientation-reversed image of $\mathcal{C}_1$. This is illustrated in Figure~\ref{Fig:intersecting}. After substituting $-\mathcal{C}_1$ for $\mathcal{C}_2$ in equation~(\ref{stokes}), we arrive at:
\begin{equation}
\textrm{circumference of $\mathcal{C}$} = \frac{1}{2} 
\int_{\rm intersecting} du dv\, \frac{\partial^2 S(u,v)}{\partial u\, \partial v}
\label{crofton}
\end{equation}
The region of integration in (\ref{crofton}) comprises all oriented geodesics that intersect $\mathcal{C}$. This can be verified by inspecting Figure~\ref{Fig:intersecting}, but it can also be seen more abstractly, by recognizing that the boundary of the locus of intersection is the locus of tangency. 

Equation~(\ref{crofton}) is known as the {\bf Crofton formula} \cite{Czech:2015qta}. We emphasize that a key step in deriving it from (\ref{stokes}) is to take another curve $\mathcal{C}_2$ and shrink it to zero size---a device which is often inapplicable. One innovation in this paper is a two-sided generalization of (\ref{crofton}), which evades this obstruction; see formula~(\ref{continuumuv}).

\begin{figure}[t]
 \centering
     \includegraphics[width=0.4\textwidth]{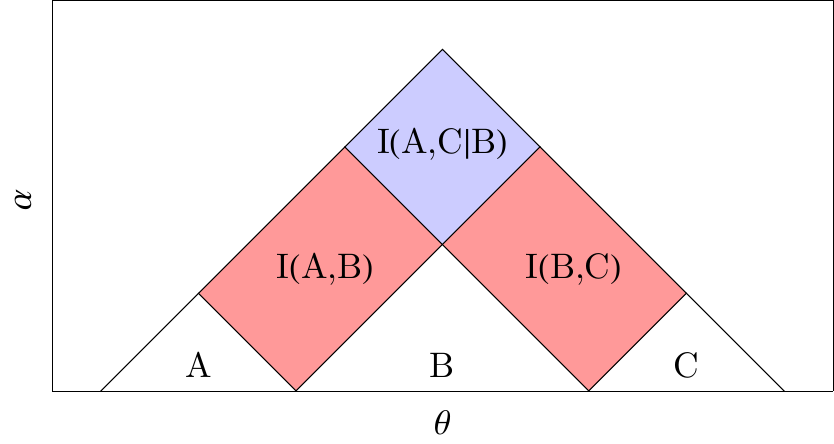}
     \hfill
     \includegraphics[width=0.4\textwidth]{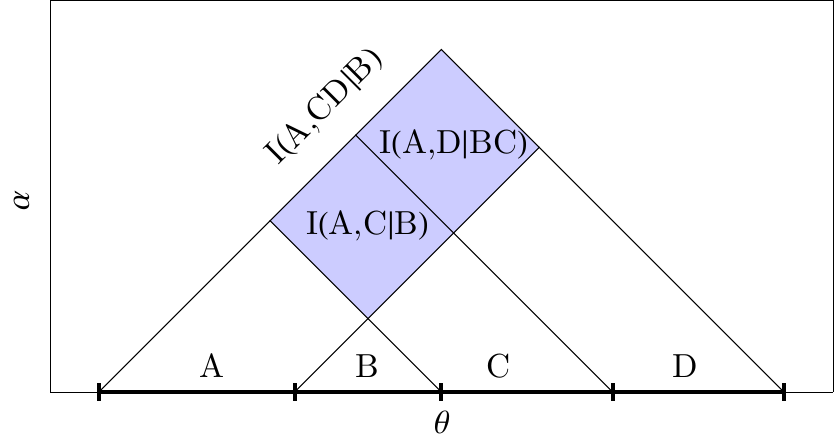}
     \caption{Left: conditional mutual information as areas in the tensor network representation. Right: the chain rule for conditional mutual information. Figure is taken from \cite{Czech:2015qta} with authors' permission.}
     \label{Fig:tn}
\end{figure}

\paragraph{Kinematic space}
Stokes's theorem in (\ref{stokes}) and the integration in (\ref{crofton}) are applied in $u$-$v$-space. When the complication described above applies---when geodesics are not necessarily minimal surfaces---we must be careful about the meaning of $u$ and $v$. Do they represent the left and right endpoint of an oriented geodesic, or a boundary interval $(u,v)$ and its Ryu-Takayanagi surface? In this paper, we reserve the term {\bf kinematic space} for the latter interpretation: as the space of certain boundary regions (here---intervals) and their associated \emph{minimal} surfaces. This space is illustrated in Figure~\ref{Fig:tn}.

Quantity $S(u,v)$ in equations~(\ref{diffent}-\ref{crofton}) is the entanglement entropy of boundary interval $(u,v)$. As a consequence, the integrand in (\ref{crofton}) enjoys some attractive properties:
\begin{itemize}
\item It is a conditional mutual information. Up to third order terms in $du, dv$, it can be rewritten as:
\begin{equation}
du dv\, \frac{\partial^2 S(u,v)}{\partial u\, \partial v} \approx S(u, v+dv) + S(u-du, v) - S(u,v) - S(u-du, v+dv)\,\,\,
\label{twoform}
\end{equation}
This has the same form as:
\begin{equation}
I(A:C | B) = S_{AB} + S_{BC} - S_B - S_{ABC} ,
\label{cmi}
\end{equation}
with $A = (u-du, u]$ and $B = (u,v)$ and $C = [v, v+dv)$, up to endpoint conventions that are immaterial in the continuum limit. With a slight abuse of notation, we can therefore rewrite the Crofton formula as:
\begin{equation}
\textrm{circumference of $\mathcal{C}$} = \frac{1}{2} 
\int_{\rm intersecting} I\big(du : dv\, |\, (u,v) \big)
\label{croftoncmi}
\end{equation}
\item It is non-negative because $I(A:C\, |\, B) \geq 0$ for any regions $A, B, C$, independent of the Ryu-Takayanagi proposal. This fact is the strong subadditivity of entanglement entropy \cite{Lieb1973}.  
\end{itemize}

Equation~(\ref{croftoncmi}) rewrites the length of a curve as a linear combination of conditional mutual informations. Recall, however, that the derivation of (\ref{crofton}) and (\ref{croftoncmi}) assumed that curve $\mathcal{C}$ could be shrunk to a point without compromising the tangency curve in kinematic space. Formula~(\ref{continuumuv}), which we introduce in this paper, functions in a similar way but does not depend on this assumption.

For that purpose, we invent another kinematic space with the topology of a torus; see Section~\ref{sec:entropyineq} and Figure~\ref{Fig:torus for EWN}. To help the reader to appreciate this innovation, let us highlight the features that make the $u$-$v$-space in equations~(\ref{diffent}-\ref{croftoncmi}) relevant and useful:
\begin{itemize}
\item We saw in (\ref{twoform}-\ref{cmi}) that for infinitesimal $A$ and $C$ the conditional mutual information $I(A:C | B)$ is a two-form. Thinking of this two-form as an area element, we can regard kinematic space as being glued up from infinitesimal areas that are conditional mutual informations. 
\item The identification between `area' in kinematic space and conditional mutual information works not only on the infinitesimal but also on the finite level; see Figure~\ref{Fig:tn}. This is simply the chain rule for conditional mutual information:
\begin{equation}
I (A : C\, |\, B) + I( A : D\, |\, BC) = I(A : CD\, |\, B),
\label{cmibomb}
\end{equation}
\item Natural coordinates on kinematic space are the endpoints of the interval. Thus, one-forms $du$ or $dv$ represent infinitesimally shrinking or enlarging the interval: from $(u,v)$ to $(u+du, v)$ and $(u, v+dv)$.  
\end{itemize}

\subsection{Dihedral inequalities}
\label{sec:dihedral}

The holographic entropy cone program asks which values of von Neumann entropies (entanglement entropies) cannot be represented as areas of Ryu-Takayanagi surfaces. The origin of this nomenclature is that a family of linear constraints on the entanglement entropies of various subsystems carves a cone in the linear space of potential entropy values \cite{Bao:2015bfa}.

The earliest-discovered family of such constraints comprises the dihedral inequalities; see~(\ref{cyclic}) below. Consider an odd number $m$ of subsystems called $A_i$ ($1 \leq i \leq m$), where the index is understood cyclically ($i \equiv i+m$). We introduce a compact notation for the union of a smallest majority (respectively, largest minority) of consecutively indexed regions:
\begin{equation}
A_i^+ = A_i A_{i+1} \ldots A_{i+(m-1)/2}
\qquad {\rm and} \qquad
A_i^- = A_i A_{i+1} \ldots A_{i+(m-3)/2}
\label{defaipm}
\end{equation}
These definitions make sense because we assume $m$ to be odd. 

If all subsystems' entropies can be represented as minimal areas in a common bulk geometry according to the Ryu-Takayanagi proposal then the entropies satisfy the {\bf dihedral inequalities}:
\begin{equation}
\sum_{i=1}^m S_{A_i^+} ~\geq~ \sum_{i=1}^m S_{A_i^-} + S_{A_1 A_2 \ldots A_m}
\label{cyclic}
\end{equation}
For later use, we observe that pure states on $A_1 A_2 \ldots A_m$ automatically saturate inequalities~(\ref{cyclic}) because in such states $S_{A_i^+} = S_{A_{i+(m+1)/2}^-}$.

The $m=1$ version of (\ref{cyclic}) is $S_{A_1} \geq S_{A_1}$ so from now on we only work with $m\geq 3$. The $m=3$ instance is the monogamy of mutual information, which was discovered in \cite{Hayden:2011ag} and further discussed and interpreted in \cite{Cui:2018dyq}. The full family~(\ref{cyclic}) was formulated and proved to be valid in \cite{Bao:2015bfa}. Reference~\cite{Czech:2024rco} proved that the dihedral inequalities are atomic constraints, in the sense that the non-negative quantity defined by (\ref{cyclic}) cannot be written as a sum of two non-trivial quantities, which are individually non-negative. A common terminology for this property is that inequalities~(\ref{cyclic}) are \emph{facets} of the holographic entropy cone.

\begin{figure}[t]
 \centering
     \includegraphics[width=1.\textwidth]{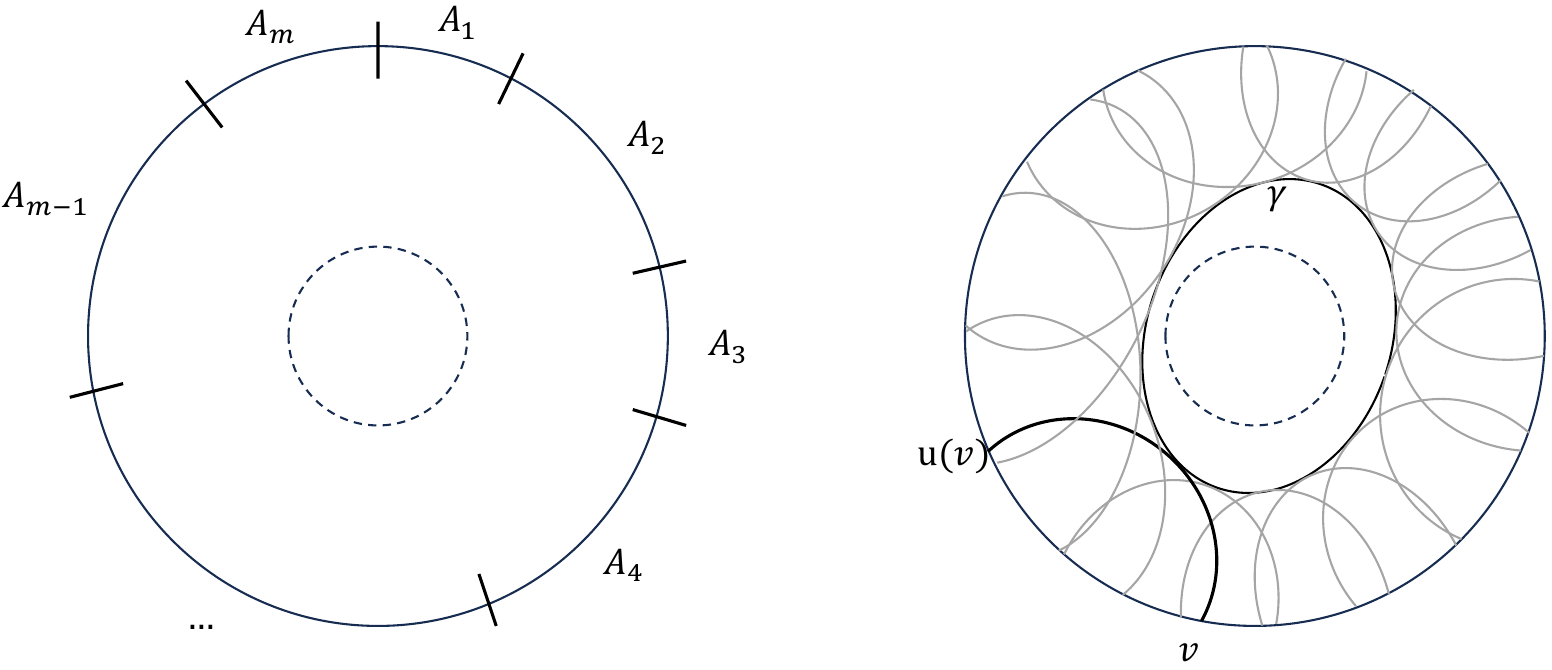}
     \caption{Left: The asymptotic boundary circle is partitioned into consecutive intervals $A_i$, whose union covers the entire boundary. For a mixed holographic CFT$_2$ state, the entropy $S_{A_1A_2\ldots A_m}$ is the horizon area. Right: In the continuum limit, the intervals entering the dihedral inequality become boundary intervals $(u(v),v)$ whose RT surfaces are tangent to a bulk curve $\mathcal{C}$. The boundary intervals $A_i$ need not have equal size and $\mathcal{C}$ need not be a circle.}
     \label{Fig:diff}
\end{figure}

\paragraph{Relation to differential entropy}
To make contact with Section~\ref{sec:diffent}, let the regions $A_i$ be consecutive intervals on the asymptotic boundary of a static $2+1$-dimensional asymptotically AdS$_3$ geometry. We assume that the union of all the $A_i$s covers the full asymptotic circle. If the holographic CFT$_2$ on the circle is in a mixed state then $S_{A_1 A_2 \ldots A_m}$ represents the horizon area of a black hole in the bulk. (We continue with the assumptions from footnote~\ref{footass}.) The setup is illustrated in Figure~\ref{Fig:diff}.

We concentrate on the sums in (\ref{cyclic}). They can be rewritten as a combination of conditional entropies:
\begin{equation}
\sum_{i=1}^m S_{A_i^+} - \sum_{i=1}^m S_{A_i^-} = \sum_{i=1}^m S(A_{i+(m-1)/2} \,|\, A_i^-)
\label{diffentdiscrete}
\end{equation}
where $S(X | Y) \equiv S_{XY} - S_Y$.
Our interest is in the continuum limit $m \to \infty$. In this limit, the regions $A_i$ still cover the circle, but they become infinitesimal in size and their endpoints cover the asymptotic circle densely. Then each conditional entropy in (\ref{diffentdiscrete}) becomes a partial derivative of the entanglement entropy:
\begin{equation}
S(A_{i+(m-1)/2} \,|\, A_i^-) \quad \to \quad dv\, \frac{\partial S(u,v)}{\partial v} \Big|_{u = u(v)}
\label{conds}
\end{equation}
where we identify $A_{i+(m-1)/2}$ with the interval $[v, v+dv)$. To complete the identification, we have to ensure that the interval $(u(v) ,v)$ is the continuum version of $A_i^-$; we return to this point below. For now, observe that (\ref{diffentdiscrete}) is literally the Riemann sum for the differential entropy formula:
\begin{equation}
\lim_{m \to \infty} \,\sum_{i=1}^m S(A_{i+(m-1)/2} \,|\, A_i^-) =
\oint dv\, \frac{\partial S(u,v)}{\partial v} \Big|_{u = u(v)}
\label{riemannsum}
\end{equation}
Therefore, in the setup under consideration, the continuum limit of the dihedral inequalities becomes the geometric statement:
\begin{equation}
\lim_{m \to \infty} \Big(\textrm{inequality~(\ref{cyclic})}\Big) \quad \longrightarrow \quad 
S_{\rm diff} \geq S_{\textrm{black hole}}
\label{dihedralgeometric}
\end{equation}
We see that the dihedral inequalities `know about' the differential entropy formula (\ref{diffent}). One question we wish to ask is whether they also `know about' the Crofton formula~(\ref{crofton}).

\paragraph{Which curves represent the dihedral inequalities?} 
Not all closed bulk curves can arise in relationship~(\ref{dihedralgeometric}). Those which can are described in kinematic space by tangency curves $u(v)$ that obey:
\begin{equation}
u(u(v)) = v.
\label{uuvv}
\end{equation}
This is because intervals $A_i^\pm$ and $A_{i+(m\pm1)/2}^\mp$ are disjoint and cover the entire circle, so (\ref{riemannsum}) demands the same from intervals $(u(v), v)$ and $(u(u(v)), u(v))$.  Note that the intervals $A_i$ need not all be equal size, nor do we assume that the state is rotationally invariant. Therefore, the class of curves encountered in this way is much broader than merely circles of an appropriate radius; see Figure~\ref{Fig:diff}. 

\subsection{Overview of results}
\label{sec:overview}

This paper introduces a new kinematic space. Whereas v1.0 (Figure~\ref{Fig:tn}) comprised intervals of arbitrary size on one circle, here we take unions of semicircle-like intervals drawn from two circles, modded out by complementation. We say `semicircle-like' because we require the intervals to have {\bf coordinate size} $\pi$ on a circle with coordinate circumference $2\pi$.  

As shown in Figure~\ref{fig:torusscheme}, this kinematic space has the topology of the torus. Because complementation is modded out in the definition, the cycles of the torus are as follows:
\begin{itemize}
\item Going halfway around each circle (in either relative direction) defines a fundamental cycle. It is a cycle because half-rotated semicircles define the same bidivision as the original semicircles. This is exemplified by the left / right corners of the fundamental domain shown in Figure~\ref{fig:torusscheme}, which highlight complementary semicircles to those in the top / bottom corners, but define the same bidivision.
\item We emphasize that going halfway around one circle without an accompanying rotation around the other circle does not lead to an equivalent bidivision, so it is not a cycle. This is exemplified by the central configuration in Figure~\ref{fig:torusscheme}, which identifies a bidivision that is distinct from the corners.
\item Rotating once around a single circle corresponds to cycles $(1, \pm 1)$.
\end{itemize}
Other aspects of the toric kinematic space closely resemble the story reviewed in the preceding subsections:
\begin{itemize}
\item The kinematic space comes with a natural two-form, viz. the integrand in (\ref{continuumLR}). It is analogous to the integrand in (\ref{crofton}).
\item In a holographic setup involving two-sided black holes, integrating this two-form over all of kinematic space produces expressions, which closely resemble equation~(\ref{crofton}). Specifically, under mild assumptions the Crofton integral localizes on loops, at least one of which produces~(\ref{eq:edge-sum-diffent2}). A more complete geometric characterization of the Crofton form integrated over the kinematic torus is the subject of Section~\ref{sec:loopsdiffent}.
\item Recall that the existence of a horizon is an obstruction to rewriting differential entropy~(\ref{diffent}) as the Crofton integral~(\ref{crofton}). Relation~(\ref{eq:edge-sum-diffent2}) shows that the new Crofton integral evades this obstruction.
\item The Crofton integral is bounded from below by the entropy of the black hole, viz.~inequality~(\ref{continuumLR}). This relationship arises as the continuum limit of the discrete inequality~(\ref{eq:toric}) in a way that is directly analogous to (\ref{dihedralgeometric}). 
\end{itemize}

In Section~\ref{sec:inequality}, we begin our study of the toric kinematic space with the toric inequalities~(\ref{eq:toric}) and a graphical scheme for representing them; see Figure~\ref{Fig:torus for EWN}. In the continuum limit, this graphical scheme reproduces Figure~\ref{fig:torusscheme}. At the discrete level, the kinematic torus is an interwoven mesh of two distinct classes of bidivisions: $A_i^+ B_j^-$ / $A_{i+(m+1)/2}^- B_{j^+(n-1)/2}^+$, and $A_i^- B_j^-$ / $A_{i+(m-1)/2}^+ B_{j^+(n-1)/2}^+$. (We use definitions~(\ref{defaipm}), extended in the obvious way to a cyclic array of $n$ regions $B_j$.) The continuum limit erases the distinction between them.

A novel application of the toric kinematic space is how it encapsulates the phase structure of Ryu-Takayanagi surfaces. A complete characterization of the possible phases and transitions between them is given in Sections~\ref{sec:phases} and \ref{sec:EWN} and summarized in Figure~\ref{Fig:phases}. In Section~\ref{sec:localize}, we show that the Crofton form vanishes within each Ryu-Takayanagi phase and on certain phase transitions. In the end, the Crofton integral localizes on a subset of phase transitions. Constraints on the distribution of phases on the kinematic torus are the subject of Section~\ref{sec:constraints}. 

Under the assumption that the wormhole connecting the two boundaries is not too short and not too narrow, we find that the locus of phase transition on which the Crofton integral localizes has definite topological properties on the kinematic torus:
\begin{itemize}
\item It consists of nonintersecting loops (Section~\ref{sec:lines}).
\item An odd number of these loops wrap either the $(1,1)$ cycle or the $(1,-1)$ cycle on the torus (Section~\ref{sec:loops}).
\item The Crofton integral contains the differential entropy of a closed curve, which wraps around the wormhole, viz. equation~(\ref{pqcontinuumsimple}). Whether that curve lies on the left or the right side of the horizon is determined by whether the locus of phase transition wraps the $(1,1)$ or the $(1,-1)$ cycle on the kinematic torus. 
\end{itemize}
As emphasized above, the locus of phase transition is not a phase boundary. That is because complementation generically changes Ryu-Takayanagi phases, but it has been modded out from the definition of the kinematic torus. This device---characterizing phases not in terms of phase domains, but in terms of pairs of complementary phases---reveals a new set of topological tools with which to characterize phase structures. We discuss potential applications of this methodology in Section~\ref{Discussion}.

\section{A toric kinematic space}
\label{sec:entropyineq}

Some results in this section were previously announced in \cite{Czech:2023xed}, but the presentation is new and more detailed.

\subsection{Toric inequalities and their graph representation}
\label{sec:inequality}

Our starting point is the doubly infinite family of toric inequalities \cite{Czech:2023xed, Czech:2024rco}. They apply to pure states of $(m+n)$-partite systems, with $m, n$ both odd. We distinguish $m$ subsystems $A_i$ ($1 \leq i \leq m$) and $n$ subsystems $B_j$ ($1 \leq j \leq n$). As we did when considering the dihedral inequalities~(\ref{cyclic}), we take the indices to be cyclically ordered such that $i \equiv i + m$ and $j \equiv j + n$. We also make use of notation (\ref{defaipm}). 

With these assumptions, the toric inequalities take the form:
\begin{equation}
\label{eq:toric}
\sum_{i=1}^m \sum_{j=1}^n S_{A_i^+ B_j^-}
\geq 
\sum_{i=1}^m \sum_{j=1}^n S_{A_i^- B_j^-} \,+ S_{A_1A_2... A_m}~.
\end{equation}
They are holographic entropy inequalities, i.e. they were proven to hold \cite{Czech:2023xed} if the entropies are computed by areas of minimal surfaces as stipulated in the Ryu-Takayanagi proposal. 

Observe that the $n=1$ subfamily of (\ref{eq:toric}) gives the dihedral inequalities (\ref{cyclic}) because at $n=1$ the $B_j^-$ defined in (\ref{defaipm}) are empty. The `facetness' of the dihedral inequalities~(\ref{cyclic}) extends to the full toric family~(\ref{eq:toric}) \cite{Czech:2024rco}. This means that all inequalities~(\ref{eq:toric})---for any odd $m$ and $n$---are atomic holographic inequalities: they cannot be written as a sum of two non-trivial quantities, which are individually non-negative. 

For $m \neq n$, inequality~(\ref{eq:toric}) is invariant under $D_m \times D_n$, which acts on the indices of $A_i$ and $B_j$ like it does on the vertices of a regular $m$-gon and $n$-gon. When $m = n$, the symmetry group is enhanced to $(D_m \times D_m) \rtimes \mathbb{Z}_2$, where the $\mathbb{Z}_2$ collectively exchanges the $A_i$ / $B_j$ regions. To understand the $\mathbb{Z}_2$ reflection, rewrite select terms in (\ref{eq:toric}) using complements:
\begin{equation}
\label{eq:toric2}
\sum_{i=1}^m \sum_{j=1}^n S_{A_i^- B_j^+}
\geq 
\sum_{i=1}^m \sum_{j=1}^n S_{A_i^- B_j^-} \,+ S_{B_1B_2... B_n}~.
\end{equation}
This has the same form as (\ref{eq:toric}), with $A$- and $B$-type regions exchanged.

\begin{figure}[t]
 \centering
     \includegraphics[width=1.0\textwidth]{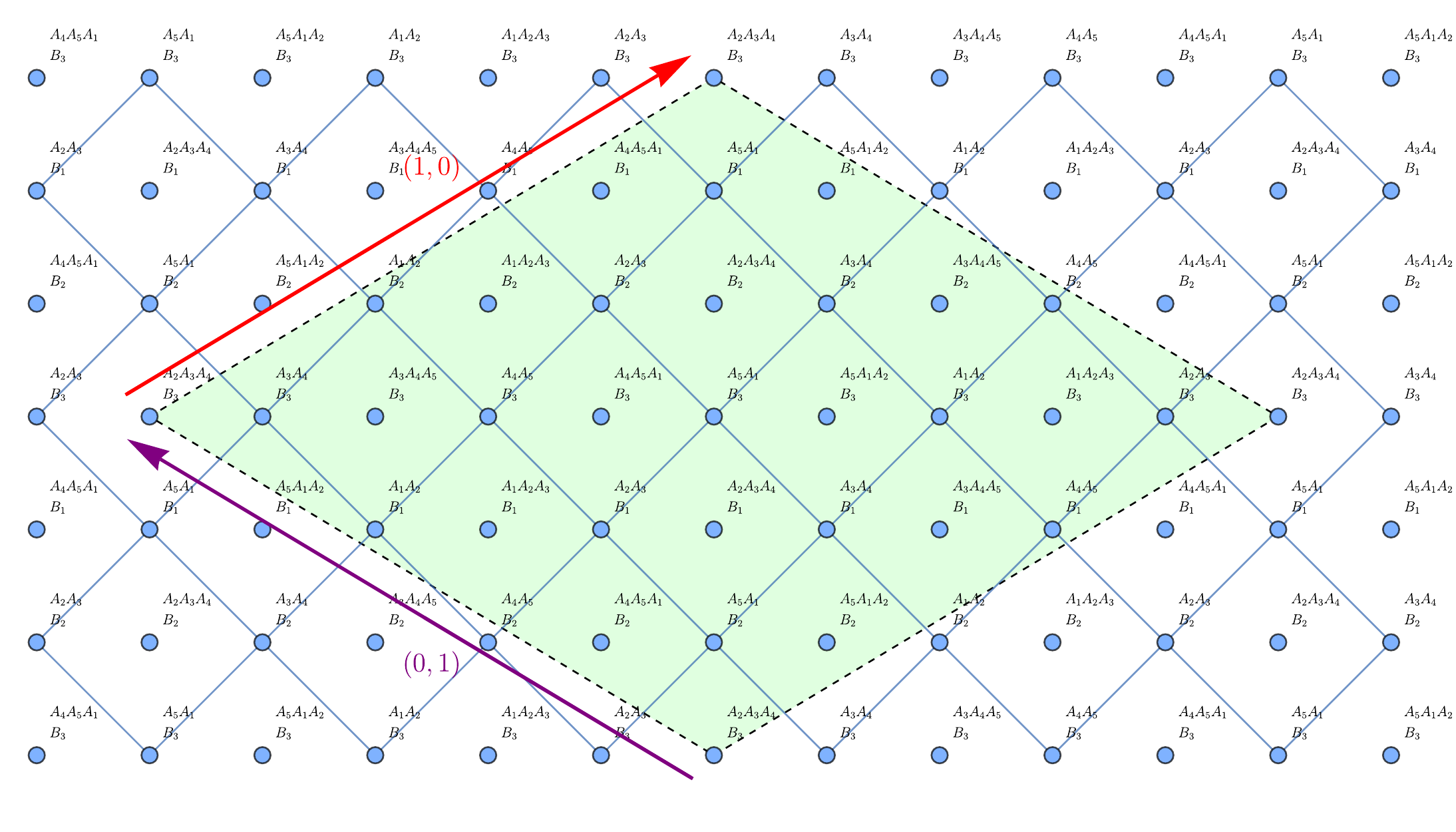}
     \caption{Graph associated with inequality~(\ref{eq:toric}) for $(m,n) = (5,3)$. The pattern of vertices and faces is periodic; we highlight one fundamental domain.}
     \label{Fig:torus for EWN}
\end{figure} 

\paragraph{Graph representation} The structure of inequalities~(\ref{eq:toric}) can be succinctly represented using a graph, which plays a pivotal role in this paper. The idea is to build a graph embedded on a surface, such that every term on the left hand side of (\ref{eq:toric}) is represented by a face and every term in the sum on the right hand side has a corresponding vertex. The connectivity in the graph is fixed by the following rule: the face associated to $F_{ij} \equiv A_i^+ B_j^-$ and the vertex associated to $V_{k\ell} \equiv A_k^- B_\ell^-$ are incident if and only if the underlying regions do not cross:
\begin{equation}
\textrm{incidence} \quad \Longleftrightarrow \quad \textrm{non-crossing} \quad \Longleftrightarrow 
\quad V_{k\ell} \subset F_{ij}~~{\rm or}~~V_{k\ell} \subset \overline{F_{ij}}
\label{graphrules}
\end{equation}
The overbar denotes taking the complement. A priori, `non-crossing' also includes the possibility $V_{k\ell} \supset F_{ij}$, but this does not occur when the inequalities are written in the form~(\ref{eq:toric}). Note, however, that we are working with pure states so each term in (\ref{eq:toric}) could be rewritten using the complement. The non-crossing conditions---and therefore the graphs associated to the toric inequalities---are invariant under taking complements.

Organizing the data about the inequality by pairs of non-crossing terms is motivated by a property of Ryu-Takayanagi surfaces called entanglement wedge nesting \cite{Headrick:2014cta} (EWN), which says that a larger boundary region must have its RT surface reach deeper into the bulk. The graphical representation of inequalities~(\ref{eq:toric}) is indispensable for demonstrating their validity \cite{Czech:2023xed, nestingisnotcontracting}. In the next subsection, we recognize this graph as a discrete version of a new type of kinematic space.

A priori, it is not guaranteed that rules~(\ref{graphrules}) define a sensible graph. However, a closer look at~(\ref{eq:toric}) reveals that:
\begin{itemize}
\item For every term on the left hand side, there are four non-crossing terms on the right hand side. That is, every face is a square.
\item For every term in the sum on the right hand side, there are four non-crossing terms on the left hand side. That is, every vertex is 4-valent.
\item The resulting graph is embedded on a torus.
\end{itemize}
An example is shown in Figure~\ref{Fig:torus for EWN}. 

\subsection{The torus is a kinematic space}
\label{sec:toricks}

In Section~\ref{sec:diffent}, we encountered kinematic space as a manifold such that:
\begin{itemize}
\item points on kinematic space correspond to subsystems,
\item the manifold is assembled from conditional mutual informations interpreted as area elements.
\end{itemize}
The graph defined in the previous subsection shares these properties, only at the discrete level. To see this, let us inspect a single edge on the graph; see Figure~\ref{Fig:four choices of edges}:
\begin{figure}[h!]
 \centering     
 \includegraphics[width=0.6\textwidth]{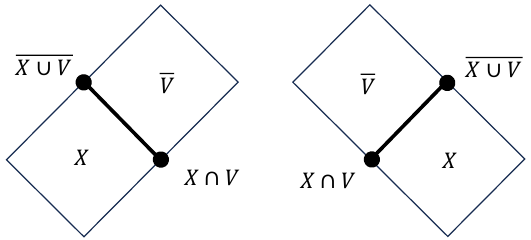}
     \caption{Vertices and faces attached to left-moving and right-moving edges.}
     \label{Fig:four choices of edges}
\end{figure} 

\paragraph{Edges are conditional mutual informations} Each edge divides two faces from one another. For left-moving edges (ones that go from bottom right to top left), the faces represent the left hand side terms:
\be
\label{eq:choice1}
X = A_i^+ B_j^- \quad {\rm and} \quad \overline{V} = A_{i+(m+1)/2}^+ B_{j+(n+1)/2}^-~.
\ee
For right-moving edges, we have $\overline{V} = A_{i+(m-1)/2}^+ B_{j+(n+1)/2}^-$ instead.

Likewise, each edge has two endpoints. For left-moving edges, the endpoints represent the right hand side terms:
\begin{equation}
\label{eq:choice1 vertex}
\overline{X \cup V} = A_{i+(m+1)/2}^- B_{j+(n+1)/2}^- \quad {\rm and} \quad X \cap V = A_{i+1}^- B_{j}^-~.
\end{equation}
The endpoints of right-moving edges are also related to the faces as $\overline{X \cup V}$ and $X \cap V$, only there $X \cap V = A_{i}^- B_{j}^-$. Collecting these four terms together, we see that every edge is associated with the combination:
\begin{equation}
{\rm CMI}_{\rm edge} \equiv S_X+S_V-S_{X\cap V}-S_{X\cup V} = I\big(X \setminus V \,:\, V \setminus X \,|\, X \cap V\big).
\label{cmiedge}
\end{equation}
We used the purity of the state to trade the entropies of $\overline{V}$ and $\overline{X \cup V}$ for their complements. 

Summing over all edges (both left-moving and right-moving), we see that inequalities~(\ref{eq:toric}) can be rewritten in the form:
\eqsp{\label{eq:CMI sum}
\frac{1}{4}\sum_{\textrm{all edges}}{\rm CMI}_{\rm edge}\geq S_{A_1A_2...A_m} ~.
}
The factor of $1/4$ is there because every vertex is 4-valent and every face has four edges around it. 

Alternatively, we can have the sum run only over left-moving edges, or only over right-moving edges:
\begin{align}
\frac{1}{2}\sum_{\textrm{left-moving edges}}{\rm CMI}_{\rm edge} &\geq S_{A_1A_2...A_m} 
\label{discreteleft} \\
\frac{1}{2}\sum_{\textrm{right-moving edges}}{\rm CMI}_{\rm edge} &\geq S_{A_1A_2...A_m}
\label{discreteright}
\end{align}
The correct factor is $1/2$ because every face and every vertex is incident to two edges of each kind.

Recalling that every conditional mutual information is non-negative by strong subadditivity, we recognize inequalities~(\ref{eq:toric}) as a holographic improvement over a collection of strong subadditivities. The improvement term is $S_{A_1 A_2 \ldots A_m}$. 

\begin{figure}[t]
 \centering
     \includegraphics[width=0.4\textwidth]{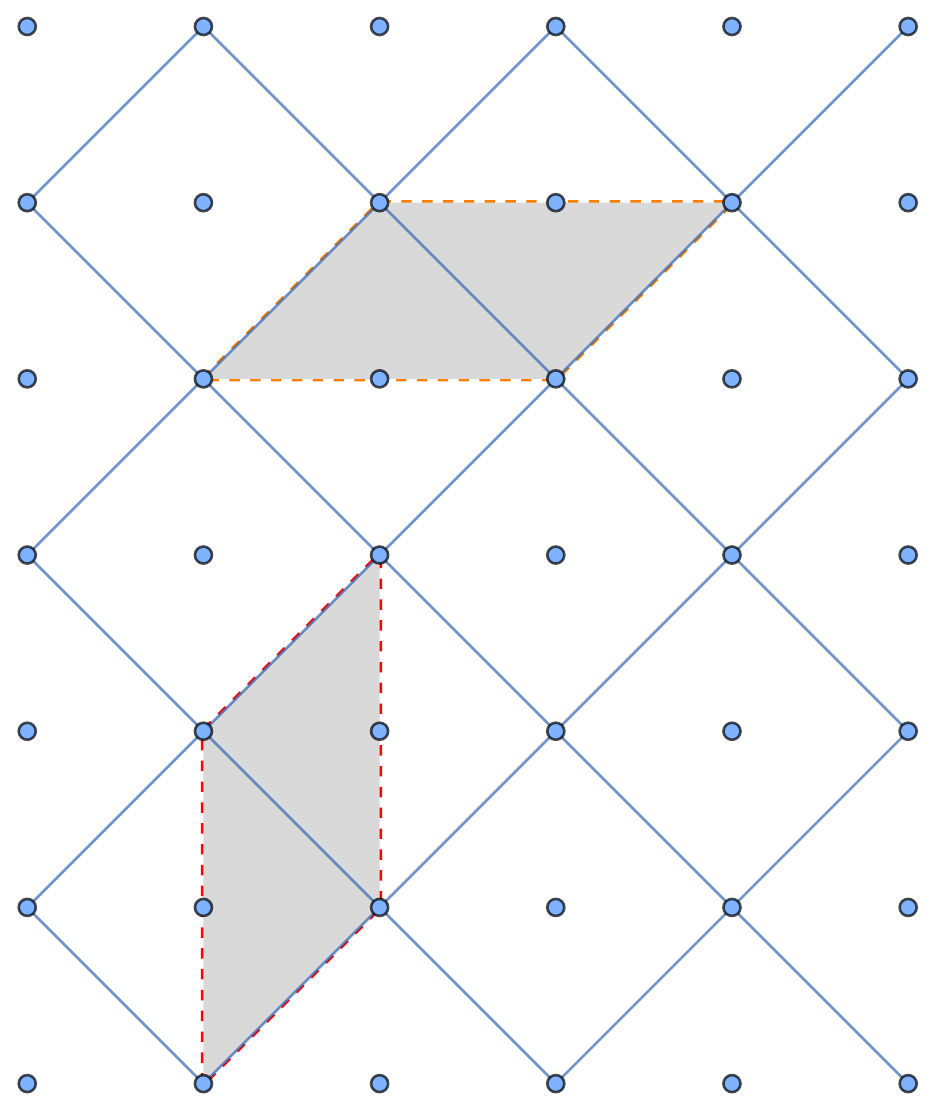}
     \hfill
     \includegraphics[width=0.4\textwidth]{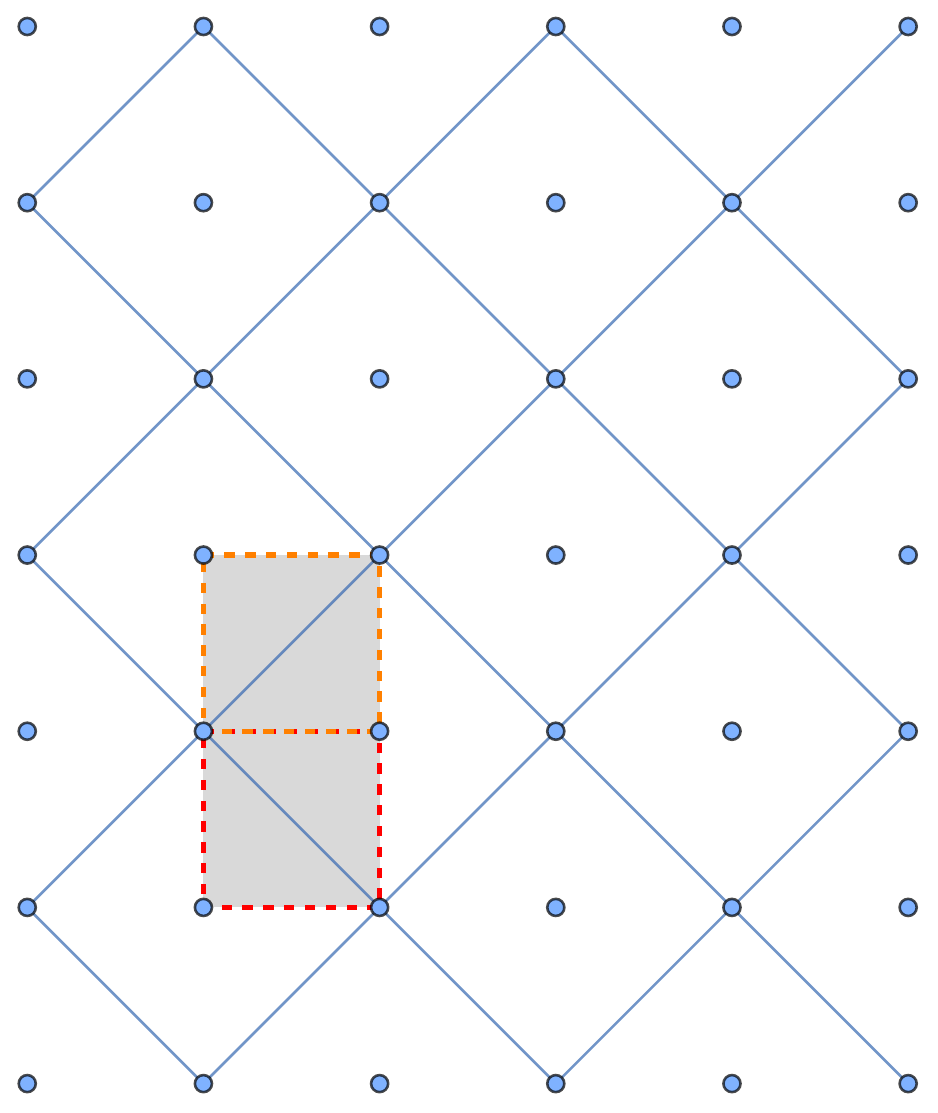}
     \caption{Left: Two possible tilings by little areas attached to left-moving edges; each vertex/face is counted twice. Right: A tiling by little areas attached to both left-moving and right-moving edges; each vertex and face is counted four times. This explains the overall factors in (\ref{eq:CMI sum}), (\ref{discreteleft}) and (\ref{discreteright}).}
     \label{Fig:tiling}
\end{figure}

\paragraph{Conditional mutual informations as areas}
As in Section~\ref{sec:diffent}, we can also think of the conditional mutual informations~(\ref{cmiedge}) as little pieces of area, which---when glued together---assemble the torus in Figure~\ref{Fig:torus for EWN}. In Figure~\ref{Fig:tiling}, we show examples of shapes, which could be glued into a torus in this way. By the previous paragraph, a shape associated to a conditional mutual information must also be canonically attached to an edge in the graph. We emphasize that the shapes in Figure~\ref{Fig:tiling} should not be taken literally; the only meaningful thing about them is their area, which is proportional to~(\ref{cmiedge}).

We display shapes, which suffice for gluing the torus using only left-moving edges and then using all edges. Notice that their areas cover a half (respectively a quarter) of each square and a half (respectively a quarter) of the neighborhood of each vertex. These proportions reflect the numerical factors in the rewritings (\ref{eq:CMI sum}-\ref{discreteright}).

\paragraph{Contrast with the kinematic space from Section~\ref{sec:diffent}} There are important differences, which distinguish this new kinematic space from the one we encountered previously:
\begin{itemize}
\item There is no chain rule. Unlike in Figure~\ref{Fig:tn}, when we combine two neighboring smallest areas into one larger one, there are no cancellations. Taking an example from Figure~\ref{Fig:torus for EWN}:
\begin{align}
     & \big( S_{A_1 A_2 A_3 B_1} + S_{A_4 A_5 A_1 B_3} - S_{A_2 A_3 B_1} - S_{A_4 A_5 B_3} \big) \nonumber \\ 
+\, & \big( S_{A_4 A_5 A_1 B_3} + S_{A_2 A_3 A_4 B_2} - S_{A_5 A_1 B_3} - S_{A_2 A_3 B_2} \big)
\label{noncancel}
\end{align}
This is in contrast to equation~(\ref{cmibomb}), where a negative term from one piece of area would cancel out against a positive term from a neighboring area.
\item Due to this non-cancellation, each individual entropy in (\ref{eq:CMI sum}) comes with a definite sign. This is the origin of the distinction between vertices and faces in Figure~\ref{Fig:torus for EWN}. In contrast, the kinematic space considered in Section~\ref{sec:diffent} does not arise as a continuum limit of any graph like Figure~\ref{Fig:torus for EWN}.
\item Because (\ref{noncancel}) cannot be written as a single conditional mutual information, we see that only the smallest areas---the ones shown in Figure~\ref{Fig:tiling}---represent conditional mutual informations. In contrast, in Section~\ref{sec:diffent} equation~(\ref{cmibomb}) implied that finite-sized squares also represented conditional mutual informations \cite{Czech:2015qta}, as shown in Figure~\ref{Fig:tn}.
\item Unlike in Section~\ref{sec:diffent}, the coordinates on kinematic space do not correspond to simply shrinking / enlarging the system. Instead, they describe a more elaborate operation, which we presently describe.
\end{itemize}

\paragraph{Coordinates on kinematic space} Let us inspect what happens when we go up or down (respectively left or right) from an initial location in Figure~\ref{Fig:torus for EWN}. We make steps from face to vertex to face, etc.

Taking $A_1 A_2 A_3 B_1$ as the starting point and moving {\bf upward}, we pass:
\begin{equation}
A_1 A_2 A_3 B_1 \to A_4 A_5 B_3 \to A_1 A_2 A_3 B_2 \to A_4 A_5 B_1 \to A_1 A_2 A_3 B_3 \to A_4 A_5 B_2 
~\,\raisebox{-3pt}{%
  \scalebox{2}[1]{%
    \rotatebox[origin=c]{270}{$\curvearrowright$}}}
\end{equation}
At general values of parameters $(m,n)$, the operations that produce the upward motion in the graph are:
\begin{equation}
A_i^+ B_{j}^- 
~\xrightarrow{ ~\overline{(\ldots) \,\cup\, B_{j+(n-1)/2}} ~}~
A_{i+(m+1)/2}^- B_{j+(n+1)/2}^-
~\xrightarrow{ ~\overline{(\ldots) \,\cup\, B_{j}} ~}~
A_i^+ B_{j+1}^- 
~\longrightarrow \ldots
\label{upward}
\end{equation}
We see that moving up and down on the graph in Figure~\ref{Fig:torus for EWN} involves adding subsystems \emph{and} taking complements. Relative to the kinematic space in Section~\ref{sec:diffent}, {\bf complementation} is a new ingredient.

We now inspect what happens when we move {\bf rightward}. Again taking $A_1 A_2 A_3 B_1$ as the starting point, we pass:
\begin{equation}
A_1 A_2 A_3 B_1 \to A_2 A_3 B_1 \to A_2 A_3 A_4 B_1 \to \ldots
\end{equation}
At general values of parameters $(m,n)$, rightward motion is enacted by:
\begin{equation}
A_i^+ B_{j}^- 
~\xrightarrow{ ~(\ldots)\,\setminus\, A_i ~}~
A_{i+1}^- B_{j}^-
~\xrightarrow{ ~(\ldots) \,\cup\, A_{i+(m+1)/2} ~}
A_{i+1}^+ B_{j}^- 
~\longrightarrow \ldots
\label{leftward}
\end{equation}
While there is no complementation, we alternately add and subtract subsystems.

One may ask whether the use of complements in (\ref{upward}) could be removed by presenting the inequality in a different way. For example, could we not avoid the use of the complement by rewriting (\ref{upward}) in the form below?
\begin{equation}
A_i^+ B_{j}^- 
~\xrightarrow{ ~{(\ldots) \,\cup\, B_{j+(n-1)/2}} ~}~
A_i^+ B_j^+
~\xrightarrow{ ~{(\ldots) \,\setminus\, B_{j}} ~}~
A_i^+ B_{j+1}^- 
~\longrightarrow \ldots
\label{upward2}
\end{equation}
This is possible locally but not globally. To see this, observe that rewriting~(\ref{upward2}) associates a vertex to $A_i^+ B_j^+$, which is the complement of $A_{i+(m+1)/2}^- B_{j+(n+1)/2}^-$. However, because the total number of vertices is $m \cdot n$ which is odd, there is no way to assign vertices to a combination of systems $A_*^- B_*^-$ and $A_*^+ B_*^+$ in a regular way. Moreover, any assignment of vertices to systems of type $A_*^- B_*^-$ and type $A_*^+ B_*^+$ will inevitably produce a pair of neighboring vertices of the same type. The relationship between such a pair will again be captured by (\ref{upward}) and (\ref{leftward}). This shows that complementation is an essential ingredient in describing the relationships between neighboring regions in Figure~\ref{Fig:torus for EWN}. 

This argument is one instance of the important role, which the oddness of $m$ and $n$ plays in this paper. In the next subsection, we take the continuum limit $m, n \to \infty$, which obscures the parity of these parameters. Nevertheless, several claims in our paper will require returning to the discretuum and invoking the oddness of $m$ and $n$.


\subsection{Continuum limit of the inequality and of kinematic space}
\label{sec:continuum}
We start with a collection of subsystems $A_i$ and $B_j$ in a pure state, with $1 \leq i \leq m$ and $i \equiv i + m$ (and likewise for the index $j$). Now make the number of subsystems in each family infinite. 

To do so, we introduce continuous parameters $\phi^A, \phi^B \in S^1$ and identify intervals
\begin{equation}
(\phi^A_L, \phi^A_R) = (2 \pi i_L / m, 2\pi i_R / m)
\quad \longleftrightarrow \quad 
\!\!\!A_{i_L} A_{i_L+1} \ldots A_{i_R-1} = A_{m\phi^A_L/2\pi}^{(m(\phi^A_R-\phi^A_L)/2\pi)},
\label{continuum1}
\end{equation}
and similarly for $(\phi^B_L, \phi^B_R)$. Then we have
\begin{align}
A_i^+ 
\quad & \to \quad 
(\phi^A_L, \phi^A_R) = (2 \pi i / m, 2 \pi i / m + \pi) 
\nonumber \\
S_{A_i^+ B_j^-} - S_{A_{i+1}^- B_j^-} 
\quad & \to \quad
- \,d\phi^A_L\, \frac
{\partial S\big( \phi^A_L,\, \phi^A_R; \,\phi^B_L,\,\phi^B_L + \pi \big)}
{\partial \phi^A_L}\Bigg|_{\phi^A_R = \phi^A_L + \pi}
\end{align}
In the second line, $S\big( \phi^A_L,\, \phi^A_R; \,\phi^B_L,\,\phi^B_R\big)$ is the entropy of $(\phi^A_L, \phi^A_R) \cup (\phi^B_L, \phi^B_R)$, understood via (\ref{continuum1}). 

Under these identifications, the discrete {\bf kinematic space} considered in Section~\ref{sec:toricks} becomes the continuous {\bf torus} $S^1 \times S^1$ shown in Figure~\ref{fig:torusscheme}. Using (\ref{discreteleft}), the continuum limit of inequalities~(\ref{eq:toric}) can be written as:
\begin{equation}
\frac{1}{2} \int_{S^1 \times S^1}  d\phi^A_L\, d\phi^B_R \,
\left. \frac
{\partial^2 S\big( \phi^A_L,\, \phi^A_R; \,\phi^B_L,\,\phi^B_R\big)}
{\partial \phi^A_L\, \partial \phi^B_R} 
\right|_{\raisebox{1ex}{$\substack{\scriptscriptstyle \phi^A_R = \phi^A_L + \pi \\[-0.2ex] \\ \scriptscriptstyle \phi^B_L = \phi^B_R - \pi}$}}
\,\geq\, S\big( \textrm{all~$A$-subsystems} \big)
\label{continuumLR}
\end{equation}
The same expression with $A, B$ interchanged is also valid. 

Alternatively, we can start with rewriting (\ref{discreteright}) and arrive at:
\begin{equation}
- \frac{1}{2} \int_{S^1 \times S^1}  d\phi^A_L\, d\phi^B_L \,
\left. \frac
{\partial^2 S\big( \phi^A_L,\, \phi^A_R; \,\phi^B_L,\,\phi^B_R\big)}
{\partial \phi^A_L\, \partial \phi^B_L} 
\right|_{\raisebox{1ex}{$\substack{\scriptscriptstyle \phi^A_R = \phi^A_L + \pi \\[-0.2ex] \\ \scriptscriptstyle \phi^B_R = \phi^B_L + \pi}$}}
\,\geq\, S\big( \textrm{all~$A$-subsystems} \big)
\label{continuumLL}
\end{equation}
An identical expression with left and right endpoints interchanged ($L \leftrightarrow R$) is also valid. All four integrals are related to one another by partial integration over the $A$- and $B$-circles. 

The minus sign in front of (\ref{continuumLL}) arises because of the difference between the actions of $d\phi^{A,B}_R$ and $d\phi^{A,B}_L$. The former expand the intervals (in the discretuum, expand $A_i^-$ to $A_i^+$ etc.) while the latter shrink the intervals (in the discretuum, they send $A_i^+$ to $A_{i+1}^-$ etc.) 

We append two remarks:
\begin{itemize}
\item The left hand sides of (\ref{continuumLR}) and (\ref{continuumLL}) integrate conditional mutual informations over a kinematic space. These are the defining characteristics of expression~(\ref{crofton}). For this reason, we refer to the integrals in (\ref{continuumLR}) and (\ref{continuumLL}) as {\bf two-sided Crofton formulae}.
\item Inequality~(\ref{continuumLR})---and its three rewritings---is the $(m,n) = (\infty, \infty)$ toric inequality. {\bf It is a facet of the holographic entropy cone for infinitely many regions}.
\end{itemize}

\section{Canonical application: 2+1-dimensional two-sided black hole}
\label{sec:bhappl}

Following the same steps as in Section~\ref{sec:dihedral}, we now specialize to a holographic setup where the $A$-type intervals partition one boundary circle and the $B$-type intervals partition another boundary circle. The overall system consisting of the two circles is in a pure state. Holographically, this sets up a 2+1-dimensional two-sided black hole whose horizon area $S_{\rm BH}$ equals $S\big( \textrm{all~$A$-subsystems} \big)$.

We could directly take the coordinates $\phi^{A,B}_{L,R}$ to be the endpoints of intervals on the two circles.  Comparing with (\ref{continuum1}), we see that this would make every (infinitesimally sized) interval $A_i$ of equal coordinate size. However, to really mimic the setup of Section~\ref{sec:dihedral} and make contact with the differential entropy formula~(\ref{diffent}), we would like to allow for the intervals $A_i$ to come in different sizes.

\begin{figure}[t]
\centering
\includegraphics[width=0.9\textwidth]{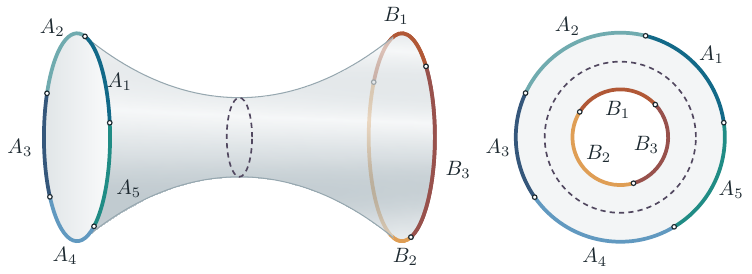}
\caption{A time reflection-symmetric slice of a 2+1-dimensional two-sided black hole and the $(m,n) = (5,3)$ division of its asymptotic boundaries. Note that the indices of regions $A_i$ and $B_j$ increase in the same rotational direction. The right panel shows a sideways projection.}
\label{Fig:3dbh}
\end{figure}

For that purpose, we set up a rigid coordinate $\theta^A$ on the $A$-circle, and $\theta^B$ on the $B$-circle. Without loss of generality, we let {\bf the coordinates increase in the same direction around the horizon}; see Figure~\ref{Fig:3dbh}. That is, we assume that the parameterization of the $A$-circle by $\theta^A$ and the parameterization of the $B$-circle by $\theta^B$ are homotopic. 

Intervals $A_i$ and $B_j$ can have arbitrary coordinate sizes with respect to $\theta^A$ and $\theta^B$. Similar to what we did in equation~(\ref{conds}), we let:
\begin{equation}
A_i^\pm \,\leftrightarrow\, (u^A, v^A) \qquad {\rm and} \qquad B_j^\pm \,\leftrightarrow\, (u^B, v^B)
\label{aipmintervals}
\end{equation}
We control the sizes of intervals $A_i^\pm$ and $B_j^\pm$ by introducing a functional dependence between $u^A$ and $v^A$ (and likewise between $u^B$ and $v^B$), just as we did in equation~(\ref{eq:tangency}). That is, when using $u^A$ as a free coordinate, we introduce a function $v^A(u^A)$ and declare that $A_i^\pm = (u^A, v^A(u^A))$. We can also use $v^A$ as a free coordinate and declare $A_i^\pm = (u^A(v^A), v^A)$ for some function $u^A(v^A)$. In either setup, we require 
\begin{equation}
u^A (u^A(v^A)) = v^A \qquad {\rm and} \qquad v^A (v^A(u^A)) = u^A 
\label{uuvvAB}
\end{equation}
as we did in equation~(\ref{uuvv}). These equations ensure that $A_i^+ \cup A_{i+(m+1)/2}^-$ cover the whole $A$-circle. 

With these preliminaries, we are ready to apply the $(m,n) = (\infty, \infty)$ inequality to the 2+1-dimensional two-sided black hole:
\begin{equation}
\frac{1}{2} \int_{S^1 \times S^1}  du^A\, dv^B \,
\left. \frac
{\partial^2 S\big( u^A,\, v^A; \,u^B,\,v^B\big)}
{\partial u^A\, \partial v^B} 
\right|_{\raisebox{1ex}{$\substack{\scriptstyle v^A = v^A(u^A) \\[-0.6ex] \\ \scriptstyle u^B = u^B(v^B)}$}}
\,\geq\, S_{\rm BH}
\label{continuumuv}
\end{equation}
This {\bf two-sided Crofton formula} treats $u^A$ and $v^B$ as variables of integration. We can also use $v^A$ and $u^B$ as variables of integration and the sign is the same. Alternatively, integrating over $u^A$ and $u^B$ yields:
\begin{equation}
- \frac{1}{2} \int_{S^1 \times S^1}  du^A\, du^B \,
\left. \frac
{\partial^2 S\big( u^A,\, v^A; \,u^B,\,v^B\big)}
{\partial u^A\, \partial u^B} 
\right|_{\raisebox{1ex}{$\substack{\scriptstyle v^A = v^A(u^A) \\[-0.6ex] \\ \scriptstyle v^B = v^B(u^B)}$}}
\,\geq\, S_{\rm BH}
\label{continuumuu}
\end{equation}
We have the same negative sign if we integrate over $v^A$ and $v^B$. 

Note that (\ref{continuumuv}) and (\ref{continuumuu}) take the same forms as (\ref{continuumLR}) and (\ref{continuumLL}). This is unsurprising because these integrals are reparameterization-invariant. Indeed, we can view (\ref{continuum1}) as defining uniformizing coordinates $\phi^A_{L, R}$---uniformizing in the sense that every $A_i$ is given equal coordinate size. Then the integrals (\ref{continuumLR}-\ref{continuumLL}) are equivalent to (\ref{continuumuv}-\ref{continuumuu}), only rewritten in terms of the uniformizing coordinates. 

\subsection{Phases}
\label{sec:phases}
In a 2+1-dimensional black hole spacetime, the Ryu-Takayanagi (RT) surface of a single interval on one asymptotic boundary can be in either of two phases:
\begin{itemize}
\item {\it cis}-phase: a single geodesic, which is homologous to the interval.
\item {\it trans}-phase: the union of the black hole horizon and the geodesic homologous to the complementary interval.
\end{itemize}
Denote with $l(u,v)$ the length of the geodesic, which is individually homologous to interval $(u,v)$. Then the entanglement entropy of an interval in each phase is:
\begin{align}
\textrm{{\it cis}-phase:}~~S & = l(u,v) \\
\textrm{{\it trans}-phase:}~~S & = l(v, u+2\pi) + S_{\rm BH}
\end{align}

\begin{figure}[t]
 \centering
 \includegraphics[width=0.32\textwidth]{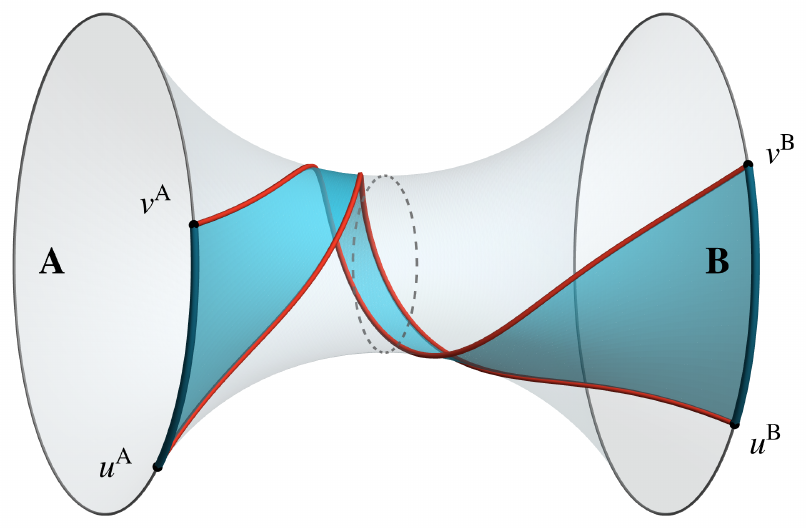}\hfill
 \includegraphics[width=0.32\textwidth]{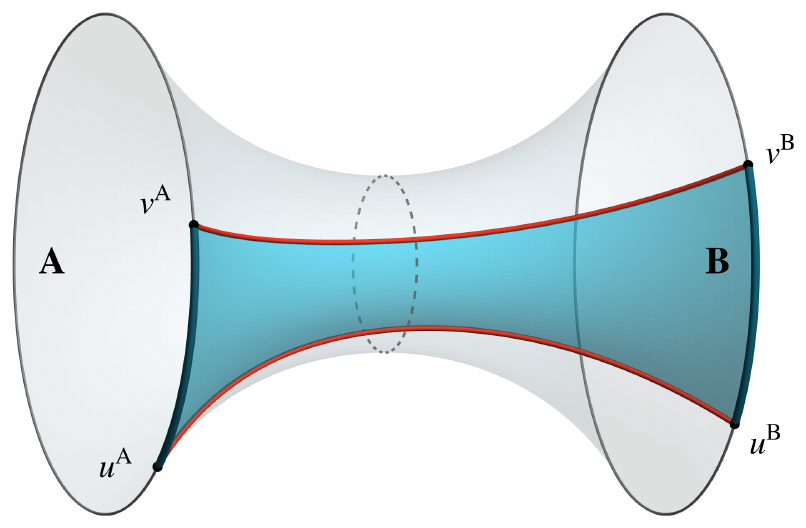}\hfill
 \includegraphics[width=0.32\textwidth]{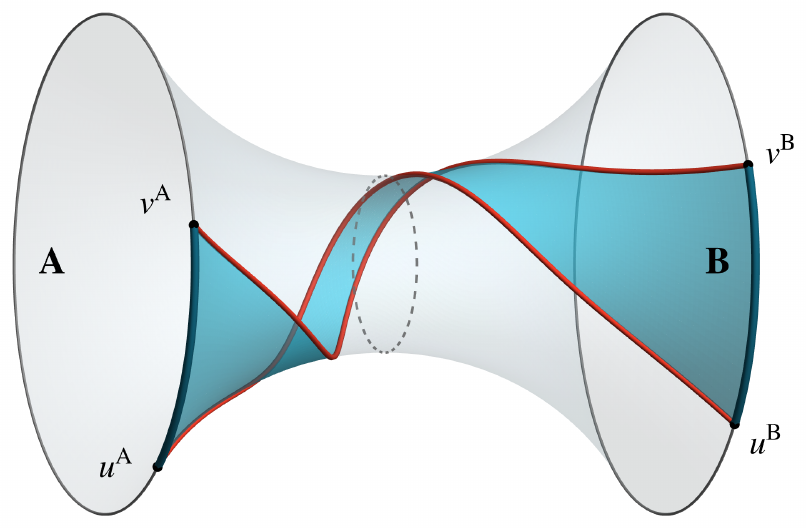}
 \caption{Connected (X) candidate RT surfaces with three consecutive parameters $\nu$ in equation~(\ref{sconnected}).} 
 \label{Fig:connected-windings}
\end{figure}

We are interested in systems $A_i^\pm B_j^- \equiv (u^A, v^A) \cup (u^B, v^B)$, which are unions of intervals on either side of the black hole. Their Ryu-Takayanagi surfaces can be in one of five phases; see Figure~\ref{Fig:phases}:
\begin{itemize}
\item {\it cis-cis} (CC): The union of two individual {\it cis}-phase RT surfaces:
\begin{equation}
S = l^A(u^A, v^A) + l^B(u^B, v^B)
\label{ciscis}
\end{equation}
In this phase the RT surface is the sum of separate terms, which are individually homologous to $(u^A, v^A)$ and to $(u^B, v^B)$. Therefore, by minimality, we have $S_{A_i^\pm B_j^-} = S_{A_i^\pm} + S_{B_j^-}$ and their mutual information vanishes: $I(A_i^\pm : B_j^-) = 0$.
\item {\it cis-trans} (CT) and {\it trans-cis} (TC): The union of two RT surfaces in the respective phases:
\begin{equation}
\!\!\!\!
S = l^A(u^A, v^A) + l^B(v^B, u^B + 2\pi) + S_{\rm BH}
\quad {\rm or} \quad
l^A(v^A, u^A + 2\pi) + S_{\rm BH} + l^B(u^B, v^B)
\label{cistrans}
\end{equation}
For the same reason as in the CC phase, $I(A_i^\pm : B_j^-) = 0$.
\item {\it trans-trans} (TT): The union of two geodesics, which subtend the complementary intervals on either side. Note that unlike the {\it trans}-phase in the single-sided setup, this phase does not include the black hole horizon.
\begin{equation}
S = l^A(v^A, u^A + 2\pi) + l^B(v^B, u^B + 2\pi)
\label{transtrans}
\end{equation}
Equation~(\ref{transtrans}) does split up into an $A$-dependent part and a $B$-dependent part, but they are not individually homologous to $A_i^\pm$ and $B_j^-$. Indeed, the entanglement wedge of $A_i^\pm B_j^-$ is connected, which implies $I(A_i^\pm : B_j^-) > 0$ \cite{Czech:2026tgj}.
\item Connected (X) phases: The union of a geodesic that connects $u^A$ with $u^B$ and a geodesic that connects $v^A$ with $v^B$. This characterization is not complete because we must also specify the mapping class. In layman's terms, if the locations of intervals $(u^A, v^A)$ and $(u^B, v^B)$ are not close to diametrical, the geodesics can make a partial revolution in either direction; see Figure~\ref{Fig:connected-windings}. Schematically, the form of the entropy is:
\begin{equation}
S = k(u^A, u^B + 2\pi \nu) + k(v^A, v^B + 2\pi \nu) 
\label{sconnected}
\end{equation}
Here $k(u^A, u^B)$ is the length of the geodesic in some fixed mapping class, which connects $u^A$ on the $A$-circle with $u^B$ on the $B$-circle; the parameter $\nu \in \mathbb{Z}$ extends this to other mapping classes. Formula~(\ref{sconnected}) is a bit of an overkill because in practice, for any given $(u^A, v^A) \cup (u^B, v^B)$, at most two choices of $\nu$ can realistically compete for dominance. However, it is awkward to characterize these two choices in general terms so we retain equation~(\ref{sconnected}).
The X phase also has $I(A_i^\pm : B_j^-) > 0$.
\end{itemize}

In equations~(\ref{ciscis}-\ref{transtrans}), we use different length functions $l^A$ and $l^B$ on the two sides of the black hole. This is because the $A$- and $B$-side need not be isometric and, even if they are, the parameterizations of the $A$ and $B$ asymptotic circles may be different. As we remarked above, the latter possibility is equivalent to allowing regions $A_i$ and $B_j$ to have different sizes. 

\subsection{Classification of edges}
\label{sec:EWN}
In Section~\ref{sec:toricks} we studied the edges in the graph representation of the toric inequalities. 
We found that the endpoints of left-moving edges represent regions:
\begin{equation}
\label{leftmoversendpoints}
A_{i+1}^- B_{j}^-
\quad {\rm and} \quad  
A_{i+(m+1)/2}^- B_{j+(n+1)/2}^- = \overline{A_{i}^+ B_j^+}~.
\end{equation}
That is, going from the bottom endpoint to the top endpoint of a left-moving edge entails the operations:
\begin{equation}
A_{i+1}^- B_{j}^- 
~\xrightarrow{ ~\overline{(\ldots) \,\cup\, A_i B_{j+(n-1)/2}} ~}~
\overline{A_{i}^+ B_j^+}
~\longrightarrow \ldots
\label{upward-edge-classification}
\end{equation}

As we presently explain, only restricted combinations of the five phases identified in the previous subsection can coexist as two endpoints of one edge. The write-up focuses on left-moving edges but the analysis for right-moving edges is identical.

\begin{figure}[t]
\includegraphics[width=0.99\textwidth]{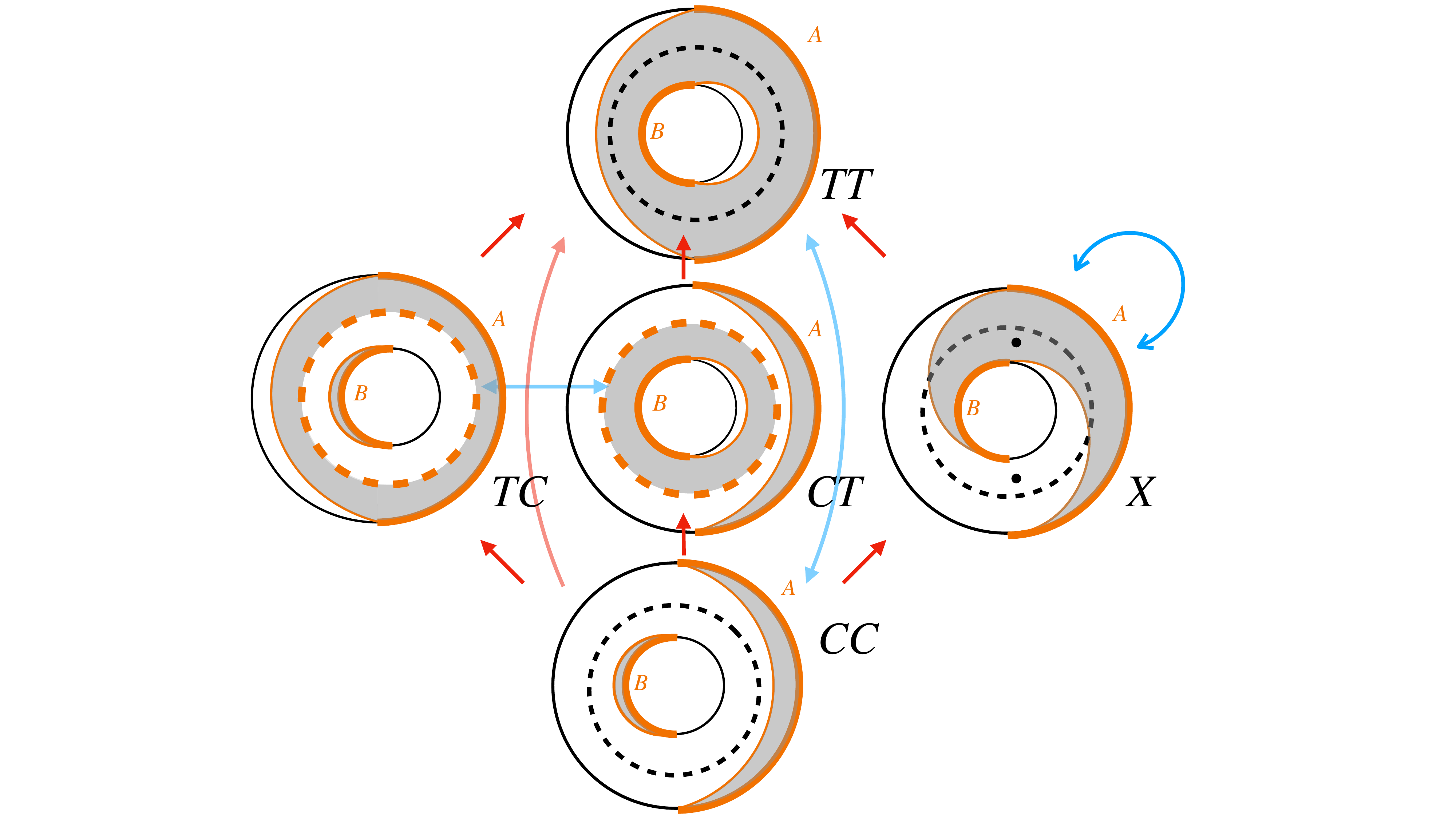}
\caption{Phases of Ryu-Takayanagi surfaces for a union of an $A$-side and a $B$-side interval. Blue arrows represent the action of complementation whereas the red arrows depict allowed phase transitions when the region is enlarged. We show sideways projections as in the right panel of Figure~\ref{Fig:3dbh}.}
\label{Fig:phases}
\end{figure} 

\paragraph{Edges without phase transitions}
To begin, suppose that adjoining $A_i B_{j+(n-1)/2}$ to $A_{i+1}^- B_{j}^-$ does not induce a phase transition, that is $A_{i+1}^- B_{j}^-$ and $A_{i}^+ B_j^+$ are in the same phase. In this circumstance, in assigning phases to endpoints of an edge, we have to account for the complementation $A_{i}^+ B_j^+ \to \overline{A_{i}^+ B_j^+}$. The effect of complementation is marked in Figure~\ref{Fig:phases} with blue arrows. For example, the blue arrow connecting the CC and TT phases says that if a region is in the CC phase then its complement must be in the TT phase. The behavior of the phases under complementation is automatic because we are studying global pure states.

This leaves three types of edges, which \emph{do not} represent phase transitions:
\begin{itemize}
\item CC-TT edges,
\item CT-TC edges,
\item X-X edges.
\end{itemize}
For these edges, the phases of the incident faces are also fixed. This is because the faces are related to the initial region ($A_{i+1}^- B_{j}^-$ in our example) by adjoining a single fundamental region ($A_i$ or $B_{j+(n-1)/2}$), up to complementation. If adding the pair $A_i B_{j+(n-1)/2}$ does not cause a phase transition, adding $A_i$ or $B_{j+(n-1)/2}$ alone will not do so, either. Figure~\ref{Fig:rule1 of faces} shows this in the case of CC-TT edges.

\paragraph{Classification of phase transitions}
Next, we consider edges, where going from $A_{i+1}^- B_{j}^-$ to $A_{i}^+ B_j^+$ does cause a phase transition. Because we are comparing a strictly smaller region to a strictly larger region ($A_{i+1}^- B_{j}^- \subset A_{i}^+ B_j^+$), the phase transitions are restricted by entanglement wedge nesting.\footnote{For the present purposes, we may take the `entanglement wedge' of a boundary region to mean the bulk submanifold bounded by the said boundary region and by its RT surface. For a proper definition that takes into account the time direction, see \cite{Czech:2012bh}.} In particular, the entanglement wedge of $A_{i+1}^- B_{j}^-$ (before the phase transition) must be a proper subset of the entanglement wedge of $A_{i}^+ B_j^+$ (after the phase transition). 

This requirement eliminates several putative transitions. For example, in going from $A_{i+1}^- B_{j}^-$ to $A_{i}^+ B_j^+$, it is not possible to transition from one connected phase to the other because neither entanglement wedge contains the other as a subset. In Figure~\ref{Fig:phases}, we marked with black dots two bulk locales which---if this forbidden phase transition were to occur---would be included in the smaller entanglement wedge (before the transition) but excluded from the larger one (after the transition), and vice versa.

The allowed transitions are marked in Figure~\ref{Fig:phases} with red arrows. These are directional arrows, which point from the phase of $A_{i+1}^- B_{j}^-$ toward the phase of $A_{i}^+ B_j^+$. 

\paragraph{Edges with phase transitions}
Under the assumption of a phase transition, the allowed assignments of phases at the two endpoints of an edge can be read off from Figure~\ref{Fig:phases} by following one red arrow and then the requisite blue arrow. The blue arrow accounts for complementation $A_{i}^+ B_j^+ \to \overline{A_{i}^+ B_j^+}$. Only four edges of this type are possible:
\begin{itemize}
\item CC-CC edges,
\item CC-X edges,
\item CC-TC and CC-CT edges.
\end{itemize}

In the former two types, the incident faces can be in either phase. That is because the phase transition from CC to TT may or may not be induced by the addition of $A_i$ only ($A_{i+1}^- B_{j}^- \to A_{i}^+ B_{j}^-$, one of the incident faces), and likewise for $B_{j+(n-1)/2}$ (the other incident face). The reasoning is the same for the CC-X edges.

On the other hand, CC-CT and CC-TC edges have a fixed phase structure on the incident faces. To see this, consider a CC-TC edge and suppose:
\begin{align}
CC\!: & ~~ S_{A_{i+1}^- B_{j}^-} = l^A({A_{i+1}^-}) + l^B({B_{j}^-}) \nonumber \\
CT\!: & ~~ \,\,\,S_{A_{i}^+ B_{j}^+} = l^A({A_{i}^+}) + l^B({B_{j+(n+1)/2}^-}) + S_{\rm BH}
\label{cctcdetail}
\end{align}
We wrote down the expression for the CT phase of $A_{i}^+ B_{j}^+$, which is equivalent to putting $\overline{A_{i}^+ B_{j}^+}$ in the TC phase. The two expressions in (\ref{cctcdetail}) are both sums of independent $A$- and $B$-pieces. Therefore, the underlying phase transition is entirely due to enlarging $B_{j}^- \to B_{j}^+$, independent of the $A$-side content of the region. For the incident faces, this implies:
\begin{align}
CC\!: & ~~ S_{A_{i}^+ B_{j}^-} = l^A({A_{i}^+}) + l^B({B_{j}^-}) \nonumber \\
CT\!: & ~~ S_{A_{i+1}^- B_{j}^+} = l^A({A_{i+1}^-}) + l^B({B_{j+(n+1)/2}^-}) + S_{\rm BH}
\label{cctcdetail2}
\end{align}
We remind the reader that the graph representation introduced in Section~\ref{sec:inequality} features $\overline{A_{i+1}^- B_{j}^+} = A_{i+(m+1)/2}^+ B_{j+(n+1)/2}^-$ (see Figure~\ref{Fig:four choices of edges} and equation~\ref{eq:choice1}), which is therefore in the TC phase. 

The analysis is identical for CC-CT edges and for right-movers.

\subsection{Integrand vanishes within each phase and on some phase transitions} 
\label{sec:localize}
Inspecting equations~(\ref{ciscis}-\ref{sconnected}), we see that the integrand in equation~(\ref{continuumuv})
\begin{equation}
\frac{1}{2}\left.\frac
{\partial^2 S\big( u^A,\, v^A; \,u^B,\,v^B\big)}
{\partial u^A\, \partial v^B} 
\right|_{\raisebox{1ex}{$\substack{\scriptstyle v^A = v^A(u^A) \\[-0.6ex] \\ \scriptstyle u^B = u^B(v^B)}$}}
\label{uvintegrand}
\end{equation}
vanishes within each phase. None of the entropies featured in equations~(\ref{ciscis}-\ref{sconnected}) contains a joint dependence on $u^A$ and $v^B$. This is because the homology condition precludes geodesics, which connect $u^A$ with $v^B$ from becoming part of the RT surface. This fact is crucial for the remainder of this paper.

If we work with the equivalent equation~(\ref{continuumuu}) then a similar conclusion applies, but only to the disconnected phases {\it cis}-{\it cis}, {\it cis}-{\it trans}, {\it trans}-{\it cis}, {\it trans}-{\it trans}. Feeding equation~(\ref{sconnected}) into
\begin{equation}
- \frac{1}{2}\left.\frac
{\partial^2 S\big( u^A,\, v^A; \,u^B,\,v^B\big)}
{\partial u^A\, \partial u^B} 
\right|_{\raisebox{1ex}{$\substack{\scriptstyle v^A = v^A(u^A) \\[-0.6ex] \\ \scriptstyle v^B = v^B(u^B)}$}}
\label{uuintegrand}
\end{equation}
does not automatically cause it to vanish. 

One may ask what causes expressions~(\ref{continuumuv}) and (\ref{continuumuu}) to differ in their sensitivity to the phase structure of the RT surfaces. They arose as limits of expressions~(\ref{discreteleft}) and (\ref{discreteright}), which are related to one another by a symmetry of the inequality. Looking at Figure~\ref{Fig:torus for EWN}, it is clear that a single reflection from the $D_m$ or $D_n$ subgroup of the symmetry group trades the left-moving edges in (\ref{discreteleft}) for the right-moving edges in (\ref{discreteright}).

In the continuum limit, applying one reflection to our geometric setup causes the coordinates $\theta^A$ and $\theta^B$ to run in opposite directions. To wit, a reflection on the $B$-circle exchanges $u^B \leftrightarrow v^B$ whereupon the modified equation~(\ref{sconnected}) causes (\ref{uvintegrand})---and not (\ref{uuintegrand})---to vanish. In summary, we broke the symmetry between the otherwise equivalent expressions~(\ref{continuumuv}) and (\ref{continuumuu}) when we let the coordinates $\theta^{A, B}$ run in the same direction around the black hole horizon---a choice we highlighted above equation~(\ref{aipmintervals}) and in Figure~\ref{Fig:3dbh}. Had we made the opposite choice, expression~(\ref{continuumuu}) would vanish in every phase.

From here on, we work exclusively with the Crofton integral~(\ref{continuumuv}). This choice, combined with the assumption that the parameterizations of the circles by $\theta^{A,B}$ are homotopic, has the benefit that the integrand vanishes within each phase.

\paragraph{Integrand vanishes on phase transitions involving CT, TC phases} For a similar reason, the locus of the phase transitions into / out of the CT and TC phases also gives a vanishing contribution to the integral. Indeed, the $(u^A, v^A)$-dependent part of the entropy has no dependence on $(u^B, v^B)$ and vice versa. At the discrete level, we can confirm the conclusion that CC-CT and CC-TC edges do not contribute by subtracting~(\ref{cctcdetail}) from (\ref{cctcdetail2}).

Observe that transitions among phases CC, CT and TC do not alter the property $I(A_i^\pm : B_j^-)=0$. Evidently, non-zero contributions to (\ref{continuumuv}) originate from the creation of mutual information between $A_i^\pm$ and $B_j^-$.

\paragraph{Integral and sum localize on mutual information-setting phase transitions} 
The above argument implies that all non-vanishing contributions to integral (\ref{continuumuv}) come from the locus of phase transitions into and out of phases TT and X. These phase transitions turn on non-zero values of the mutual information $I(A_i^\pm : B_j^-)$. They define a codimension-1 submanifold of kinematic space, so integral (\ref{continuumuv}) collapses to a one-dimensional integral. 

The same is true at the discrete level for the difference of sums in inequality~(\ref{eq:toric}):
\begin{equation}
\label{sumsumcmi}
\sum_{i=1}^m \sum_{j=1}^n \Big(S_{A_i^+ B_j^-} - S_{A_i^- B_j^-}\Big) 
= \frac{1}{2}\sum_{\textrm{left-moving edges}}{\rm CMI}_{\rm edge}
\end{equation}
Edges without phase transitions do not contribute to the sum on the right hand side, and neither do CC-CT and CC-TC edges. {\bf Quantity~(\ref{sumsumcmi}) receives contributions only from CC-CC and CC-X edges.} On those edges, the mutual information $I(A_i^\pm : B_j^-)$ changes from zero in the CC phase to a non-zero value in the TT / X phase. 

The remainder of the paper is devoted to unpacking the consequences of this fact. We close this section with an explicit example, which gives a taste of the kind of reasoning we shall encounter. The example was previously used in \cite{Czech:2023xed}, but here we evoke it to illustrate a broader set of conclusions.

\subsection{Preview: From toric inequalities to differential entropy}
\label{sec:differential entropy} 

Choose the partition of the $B$-circle so that one region, say $B_n$, is much larger than the other $B_j$, which are all small. The largeness of $B_n$ sets a preference for all regions $A_i^{\pm} B_j^-$ that contain $B_n$ to be in either the CT or the TT phase ({\it trans} on the $B$-side). Under additional assumptions, one can engineer that the CT phase and the connected (X) phase never materialize, so that the phase of $A_i^{\pm} B_j^-$ is decided solely by whether $B_n \subset A_i^{\pm} B_j^-$ (TT phase) or  $B_n \not\subset A_i^{\pm} B_j^-$ (CC phase). This is achieved, for example, \label{bnexampleconditions} if:
\begin{itemize}
\item Choose the $A$-partition so that the connected candidates satisfy $\big|l^A(A_i^\pm)-l^A(A_{i+(m\pm1)/2}^{\mp})\big|<S_{\rm BH}$. Then the CT candidate costs more than TT while TC costs more than CC. 
\item The two asymptotic boundaries are suitably far apart from one another, which eliminates the connected (X) phase. One way to ensure this is by setting up shockwaves \cite{Shenker:2013yza}. 
\end{itemize}
Once again, we are aiming for a setup in which all $B_n$-containing regions $A_i^\pm B_j^-$ are in the TT phase and all $A_i^\pm B_j^-$ that exclude $B_n$ are in the CC phase. The above are sufficient conditions for achieving this, but they are not necessary.

In this circumstance, the only edges in the graph are of CC-TT and CC-CC type. Among those, only CC-CC edges contribute on the right-hand side of (\ref{sumsumcmi}) because CC-TT edges do not involve phase transitions and have vanishing magnitude. In the nomenclature of equation~(\ref{eq:choice1}) and Figure~\ref{Fig:four choices of edges}, left-moving CC-CC edges separate faces
\be
\label{eq:choice1b}
X = A_{i+(m-1)/2}^+ B_{(n+1)/2}^-
\quad {\rm and} \quad
\overline{V} = A_i^+ B_1^-
\ee
and join endpoints:
\begin{equation}
\label{eq:choice1 vertexb}
\overline{X \cup V} = A_i^- B_{1}^- \quad {\rm and} \quad X \cap V = A_{i+(m+1)/2}^- B_{(n+1)/2}^-~.
\end{equation}
Using expressions~(\ref{ciscis}), the conditional mutual informations associated with these edges are:
\begin{align}
\mathrm{CMI}_{\rm edge} 
& = S_X+S_V-S_{X\cap V}-S_{X\cup V} \nonumber \\
& = \left(S_{A_i^+}-S_{A_i^-}\right)
+
\left(S_{A^+_{i+(m-1)/2}}-S_{A^-_{i+(m+1)/2}}\right) \nonumber \\
& = S\big(A_{i+(m-1)/2}\, |\, A_i^-\big)\, +\, S\big(A_{i+(m-1)/2}\, |\, A_{i+(m+1)/2}^-\big)
\label{eq:example-edge-cmi}
\end{align}
These are two copies of the discrete version of the differential entropy element, which in the continuum
limit become:
\begin{equation}
\mathrm{CMI}_{\rm edge}
\longrightarrow
dv^A\,\frac{\partial S(u^A,v^A)}{\partial v^A}
-
du^A\,\frac{\partial S(u^A,v^A)}{\partial u^A}.
\label{eq:edge-to-diffent}
\end{equation}
Inserting the factor of $\tfrac{1}{2}$ and integrating, we obtain:
\begin{equation}
\frac{1}{2}\sum_{\textrm{left-moving edges}}{\rm CMI}_{\rm edge}
\longrightarrow
\frac{1}{2}\oint
\left(
dv^A\,\frac{\partial S(u^A,v^A)}{\partial v^A}
-
du^A\,\frac{\partial S(u^A,v^A)}{\partial u^A}
\right)
= S_{\rm diff}
\label{eq:edge-sum-diffent}
\end{equation}
This is the length of a curve on the $A$-side of the geometry, which is the common envelope of Ryu-Takayanagi surfaces of regions $A_i^+$. Comparing with (\ref{discreteleft}), we see that in this setup the continuum version of the toric inequality demands:
\begin{equation}
S_{\rm diff}\geq S_{\rm BH}.
\label{eq:preview-diffent-bh}
\end{equation}

\paragraph{Salient points} The following aspects of this calculation will recur in the more general analysis of Section~\ref{sec:topcycles}:
\begin{itemize}
\item As we concluded in Section~\ref{sec:localize}, the calculation localizes on a codimension-1 locus on the  kinematic space. 
\item That locus is where the phase transition occurs, but it is not a phase boundary. Because of the way that complementation is woven into the structure of our kinematic space (viz. equation~\ref{upward}), the \emph{absence} of phase transitions leads to a checkerboard pattern of different phases (CC and TT in the present example) on alternating near-complementary regions. The phase transition locus is where the checkerboard pattern breaks down, that is where the following question has a negative answer:
\begin{itemize}
\item[] Is a pair of \emph{near-complementary} regions in the same phases as would a pair of \emph{exactly complementary} regions?
\end{itemize}
This question concerns \emph{pairs of complementary phases} rather than \emph{individual phases}. Indeed, since complementation has been modded out from the definition of the kinematic torus, all meaningful questions on it concern complementary pairs. In discrete settings, the negative answer to the highlighted question comes from CC-CC edges. 
\item Unlike a phase boundary in an ordinary sense, the above question does not divide kinematic space into phase domains; we do not get a phase diagram. Indeed, the locus on which integral~(\ref{continuumuv}) localizes need not enclose a domain on kinematic space. In particular, locus~(\ref{eq:choice1b}-\ref{eq:choice1 vertexb}) and the support of integral~(\ref{eq:edge-sum-diffent}) are nontrivially wrapped on the torus.
\end{itemize}

\section{CC/TT phase patterns: Two classes of constraints}
\label{sec:constraints}

With all the phases---CC, TT, CT, TC and X---turned on, we have a zoo of possibilities. We leave their full classification to future work. In the rest of this paper, we focus on a simpler but still non-trivial case: all phases either CC or TT. 

One realization of this setup is a long and wide wormhole. Connected (X) candidate RT surfaces stretch between the two asymptotic boundaries, so a long wormhole disfavors them relative to other phases. Because CT and TC candidate RT surfaces carry an additional horizon contribution, a large enough black hole that satisfies
\begin{equation}
 \begin{aligned}
S_{\rm BH} & >  \big|l^A(A_{i+(m-1)/2}^+)-l^A(A_i^-)\big|\\
S_{\rm BH} & >  \big|l^B(B_{j+(n-1)/2}^+)-l^B(B_j^-)\big|
 \end{aligned}
 \label{eq:cctt-sufficient-sector}
\end{equation}
eliminates these phases; viz. equations~\eqref{ciscis} and \eqref{cistrans}.

What CC/TT phase patterns can occur on the  kinematic space? As we presently explain, two classes of constraints severely limit the possible arrays of CC / TT phases. One type of constraint, which originates from entanglement wedge nesting, is local on the torus (kinematic space). The other constraint, which reflects the disconnected nature of the underlying RT surfaces (the sum of an $A$-side and a $B$-side component), is non-local on kinematic space. 

The analysis in this section is illustrated with concrete examples from the BTZ geometry in Appendix~\ref{App:BTZ}.


\subsection{Local constraints from entanglement wedge nesting}
\label{sec:phases_vertices}

Inclusion and disjointness relations between faces and vertices are encoded locally on the torus; viz. equation~(\ref{graphrules}). We begin by studying what these relations imply for the local structure of phases on kinematic space. 

The first lemma applies even in the presence of CT, TC, and X phases elsewhere on the kinematic torus.

\begin{lemma}
\label{lemma1}
Let $X$ and $Y$ be unions of two intervals, one from each asymptotic boundary.
\begin{itemize}
    \item[{\rm (i)}] If $X$ is in the CC phase then every $Y\subset X$ is also in the CC phase.
    \item[{\rm (ii)}] If $X$ is in the TT phase then every $Y\supset X$ is also in the TT phase.
    \item[{\rm (iii)}] If $X$ is in the CC phase then $\overline X$ is in the TT phase and vice versa.
\end{itemize}
\end{lemma}
Assertion~(i) follows from entanglement wedge nesting and from noting that (the equal time slice of) the entanglement wedge is strictly the smallest in the CC phase; viz. Figure~\ref{Fig:phases}. The logic that underlies point~(ii) is the same except that the entanglement wedge in the TT phase is strictly the largest. Point~(iii) was already noted in Figure~\ref{Fig:phases} but we list it here to collect in one place all facts, which are useful in the analysis of this Section.

Applied to the incident vertices and faces, Lemma~\ref{lemma1} gives the following restrictions:
\begin{lemma}
\label{lemma2}
Rigidity of phases over the discrete kinematic space:
\begin{itemize}
\item[{\rm (i)}]  If a vertex is in the TT phase then the faces to the left and right of it are also in the TT phase whereas the faces above and below it are in the CC phase.
\item[{\rm (ii)}]  If a face is in the CC phase then its left and right vertices are in the CC phase.
\item[{\rm (iii)}]  If a face is in the TT phase then its top and bottom vertices are in the CC phase.
\item[{\rm (iv)}]  If a vertex is in the TT phase then the four vertices connected to it by edges are all in the CC phase.
\end{itemize}
\end{lemma}
\noindent
Points (ii) and (iii) are contrapositives of (i) while (iv) is implied by (i) and (ii).

Item~(iv) reiterates a finding from Section~\ref{sec:EWN}: there are no TT-TT edges. Lemma~\ref{lemma2} also confirms our other observations about edges: faces incident to CC-CC edges are unrestricted whereas faces incident to CC-TT edges have a rigid form, which is shown in Figure~\ref{Fig:rule1 of faces}:
\begin{figure}[h!]
 \centering
\includegraphics[width=.87\textwidth]{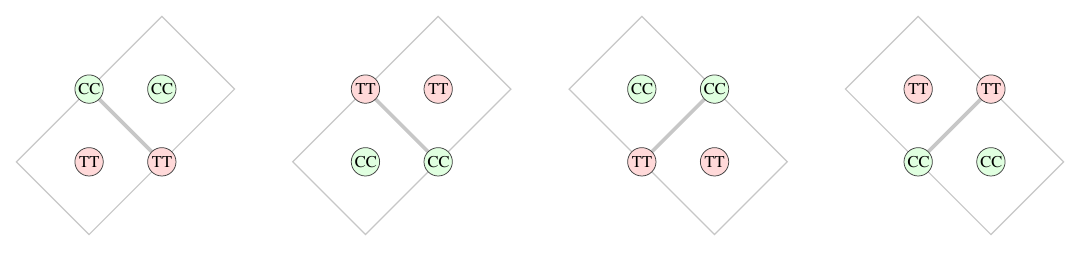}
     \caption{Faces adjacent to CC-TT edges have fixed phases.}
     \label{Fig:rule1 of faces}
\end{figure} 

Finally, we consider which objects---vertices and faces---have the flexibility to undergo isolated phase transitions without breaking local constraints from entanglement wedge nesting (EWN). The locally admissible isolated changes are the following \emph{fundamental moves}:

\begin{lemma}
\label{lemma3}
Isolated CC--TT changes consistent with the local EWN rules are:
\begin{itemize}
\item A single vertex can undergo a CC $\leftrightarrow$ TT phase transition only if the faces to the left and right of it are in the TT phase and the faces above and below it are in the CC phase. These conditions, in turn, also imply that the vertices connected to it must all be in the CC phase.
\item A single face can undergo a CC $\leftrightarrow$ TT phase transition only if all its incident vertices are in the CC phase. 
\end{itemize}
\end{lemma}

\begin{figure}[t!]
 \centering
     \includegraphics[width=0.9\textwidth]{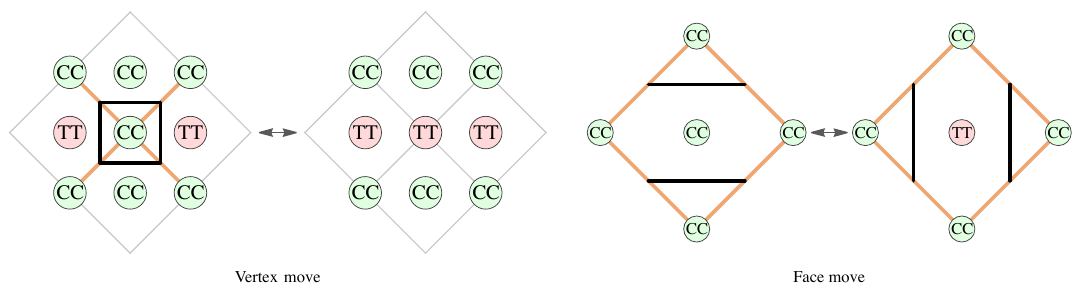}
     \caption{Locally admissible isolated CC--TT changes of a vertex and face; see Lemma~\ref{lemma3}. Orange edges represent non-zero conditional mutual informations; the thickened black lines are explained in Section~\ref{sec:lines}.
     These transitions may be obstructed by the non-local conditions, which are discussed in Section~\ref{sec:nac}.
     }
     \label{Fig:fundamentals}
\end{figure}

The moves are illustrated in Figure~\ref{Fig:fundamentals}. Any other, hypothetical isolated (single vertex or single face) CC $\leftrightarrow$ TT phase transitions are forbidden by Lemma~\ref{lemma2}. However, though these moves are allowed locally, they might be obstructed by global constraints.

\subsection{Global constraints from additivity}
\label{sec:nac}
Even if an assignment of phases to faces and vertices satisfies the local rules from Section~\ref{sec:phases_vertices}, it may still not be compatible with any one-sided lengths $l^A$ and $l^B$; viz. equations~(\ref{ciscis}) and (\ref{transtrans}). This subsection describes additional conditions, which are imposed by the schematic formula $S = l^A + l^B$. 

\begin{figure}[t]
\centering
\includegraphics[width=0.7\linewidth]{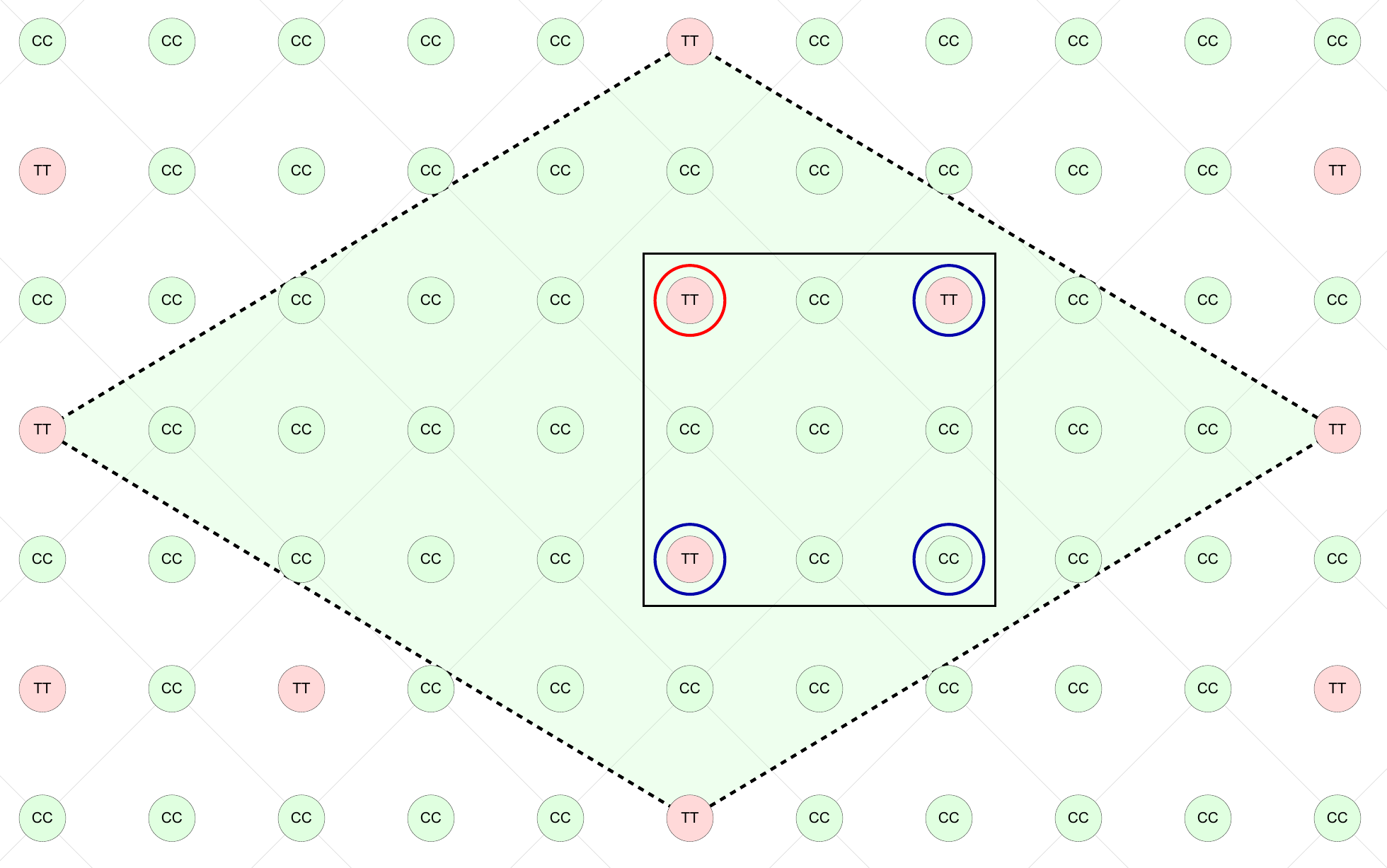}
\caption{A phase transition on the red-circled TT face is locally allowed but globally obstructed; see inequalities~(\ref{nonlocalexample1}-\ref{nonlocalexample3}) and (\ref{nonlocalexample4}). The labeling of faces and vertices with subsystems follows Figure~\ref{Fig:torus for EWN}. An explicit BTZ realization of this configuration is given in equation~(\ref{faceobstructrealization}) in Appendix~\ref{app:btz-moves}. 
}
\label{Fig:obstructface}
\end{figure}

We start with an example. In Figure~\ref{Fig:obstructface}, the red-circled face $A_2A_3A_4B_2$ is TT and its four incident vertices are CC. Lemma~\ref{lemma3} therefore permits the isolated local transition TT $\to$ CC. Nevertheless, the red face cannot flip without at least one of the three blue-circled faces also changing phase. To see why, compare their actual RT surfaces to the CC/TT alternatives:
\begin{align}
S_{A_2A_3A_4B_1}:\qquad
\xcancel{\textrm{(CC)}}~~~~l^A(A_2A_3A_4) + l^B(B_1) & > l^A({A_5A_1}) + l^B({B_2B_3})~~~~\textrm{(TT)}
\label{nonlocalexample1}\\
S_{A_3A_4A_5B_1}:\qquad
\textrm{(CC)}~~~~l^A(A_3A_4A_5) + l^B(B_1) & < l^A({A_1A_2}) + l^B({B_2B_3})~~~~\xcancel{\textrm{(TT)}}
\label{nonlocalexample2}\\
S_{A_3A_4A_5B_2}:\qquad
\xcancel{\textrm{(CC)}}~~~~l^A(A_3A_4A_5) + l^B(B_2) & > l^A({A_1A_2}) + l^B({B_3B_1})~~~~\textrm{(TT)}
\label{nonlocalexample3}
\end{align}
The combination (\ref{nonlocalexample1})\,$-$\,(\ref{nonlocalexample2})\,$+$\,(\ref{nonlocalexample3}) reads
\begin{equation}
l^A(A_2A_3A_4) + l^B(B_2) > l^A({A_5A_1}) + l^B({B_3B_1}),
\label{nonlocalexample4}
\end{equation}
which pegs $A_2 A_3 A_4 B_2$ to the TT phase.

We presently introduce a general device, which accounts for such obstructions.

\paragraph{Additivity constraints---the general form} 
Consider a closed rectangular shape on the torus, which is formed by the following four faces:
\begin{equation}
\!\!\!\!\!\!\!\!\!\!\!\!\!\!\!\!\!\!\!\!\!\!\!\!\!\!\!\!\!\!\!\!\!\!\!\textrm{Case (1):}\qquad
\begin{array}{ccc}
A_i^+ B_j^- & \textrm{---} & A_{k}^+ B_j^- \\
| & & | \\
A_i^+ B_{l}^- & \textrm{---} & A_{k}^+ B_{l}^-
\end{array}
\label{ffrectangle}
\end{equation}
Define the {\bf complement gaps}:
\begin{align}
x_i& =l^A\Big(A_i^+ \Big) - l^A\Big(\overline{A_i^+} \Big)
= l^A\big(A_i^+\big) - l^A\big(A_{i+(m+1)/2}^-\big)
\label{def:cga} \\
y_j& =l^B\Big(B_j^+ \Big) - l^B\Big(\overline{B_j^+} \Big)
= l^B\big(B_j^+\big) - l^B\big(B_{j+(n+1)/2}^-\big)
\label{def:cgb}
\end{align}
We remind the reader that the $l^A$ and $l^B$ are lengths of geodesics that are individually homologous to their argument intervals; they are not yet entropies but candidate entropies. In terms of the complement gaps, the phases of the faces on rectangle (\ref{ffrectangle}) are decided by the signs ($\gtrless 0$) of the following expressions:
\begin{equation}
\!\!\!\!\!\!\!\!\!\!\!\!\!\!\!\!\!\!\!\!\!\!\!\!\!\!\!\!\!\!\!\!\!\!\!\textrm{Case (1):}\qquad
\begin{array}{ccc}
x_i \!-\! y_{j + (n-1)/2}~~& \textrm{---} & ~~x_{k} \!-\! y_{j + (n-1)/2} \\
| & & | \\
x_i \!-\! y_{l + (n-1)/2}~~& \textrm{---} & ~~x_{k} \!-\! y_{l + (n-1)/2}
\end{array}
\label{ffrectanglexy}
\end{equation}
A positive sign sets the corresponding region in the TT phase and a negative sign in the CC phase. Because the sums on both diagonals are equal, the following arrangements are not possible:
\begin{equation}
\textrm{Cases (1), (2), (3) forbid:} \qquad
\begin{array}{ccc}
\textrm{(TT)}~~& \textrm{---} & ~~\textrm{(CC)} \\
| & & | \\
\textrm{(CC)}~~& \textrm{---} & ~~\textrm{(TT)}
\end{array}
\quad {\rm and} \quad
\begin{array}{ccc}
\textrm{(CC)}~~& \textrm{---} & ~~\textrm{(TT)} \\
| & & | \\
\textrm{(TT)}~~& \textrm{---} & ~~\textrm{(CC)}
\end{array}
\label{eq:forbid1}
\end{equation}

Equations~(\ref{ffrectangle}) and (\ref{ffrectanglexy}) define one type of rectangular constraint, which we dub Case (1). But similar logic applies to four other types of rectangles. We collect them all in the following list:
\begin{itemize}
\item[(1)] Four faces: arrangement~(\ref{ffrectangle}) and (\ref{ffrectanglexy}), forbidding~(\ref{eq:forbid1}).
\item[(2)] Four vertices: arrangement~(\ref{vvrectangle}), forbidding~(\ref{eq:forbid1}).
\item[(3)] Vertical pairs of faces and vertices: arrangement~(\ref{vfrectanglev}), forbidding~(\ref{eq:forbid1}).
\item[(4)] Horizontal pairs of faces and vertices: arrangement~(\ref{vfrectangleh}), forbidding~(\ref{eq:forbid2}).
\item[(5)] Diagonal pairs of faces and vertices: arrangement~(\ref{vfrectangled}), forbidding~(\ref{eq:forbid2}).
\end{itemize}
The second and the third cases refer to the following regions and complement gaps:
\begin{equation}
\textrm{Case (2):}\quad\,\,
\begin{array}{ccc}
A_i^- B_j^- & \textrm{---} & A_{k}^- B_j^- \\
| & & | \\
A_i^- B_{l}^- & \textrm{---} & A_{k}^- B_{l}^-
\end{array}
\quad\,\,
\begin{array}{ccc}
-\!x_{i+(m-1)/2} \!-\! y_{j + (n-1)/2}~& \textrm{---} & ~-\!x_{k+(m-1)/2} \!-\! y_{j + (n-1)/2} \\
| & & | \\
-\!x_{i+(m-1)/2} \!-\! y_{l + (n-1)/2}~& \textrm{---} & ~-\!x_{k+(m-1)/2} \!-\! y_{l + (n-1)/2}
\end{array}
\label{vvrectangle}
\end{equation}
\begin{equation}
\!\!\!\!\!\!\!\!\!\!
\textrm{Case (3):}\quad\,\,
\begin{array}{ccc}
A_i^+ B_j^- & \textrm{---} & A_k^- B_j^- \\
| & & | \\
A_i^+ B_l^- & \textrm{---} & A_k^- B_l^-
\end{array}
\quad\,\,
\begin{array}{ccc}
x_i \!-\! y_{j + (n-1)/2}~& \textrm{---} & ~-\!x_{k+(m-1)/2} \!-\! y_{j + (n-1)/2} \\
| & & | \\
x_i \!-\! y_{l + (n-1)/2}~& \textrm{---} & ~-\!x_{k+(m-1)/2} \!-\! y_{l + (n-1)/2}
\end{array}
\label{vfrectanglev}
\end{equation}
Both of them forbid phase structures~(\ref{eq:forbid1}).

The remaining two cases are different because the underlying complement gaps add up 
vertically, not diagonally. In particular, the rectangular arrays
\begin{equation}
\textrm{Case (4):}\quad\,\,
\begin{array}{ccc}
A_i^+ B_j^- & \textrm{---} & A_k^+ B_j^- \\
| & & | \\
A_{i+(m+1)/2}^- B_l^- & \textrm{---} & A_{k+(m+1)/2}^- B_l^-
\end{array}
\quad\,\,
\begin{array}{ccc}
\phantom{-\!}x_i \!-\! y_{j + (n-1)/2}~& \textrm{---} & ~~\phantom{-\!}x_k \!-\! y_{j + (n-1)/2} \\
| & & | \\
-\!x_i \!-\! y_{l + (n-1)/2}~& \textrm{---} & ~~-\!x_k \!-\! y_{l + (n-1)/2}
\end{array}
\label{vfrectangleh}
\end{equation}
\begin{equation}
\textrm{Case (5):}\quad\,\,
\begin{array}{ccc}
A_i^+ B_j^- & \textrm{---} & A_{k+(m+1)/2}^- B_j^- \\
| & & | \\
A_{i+(m+1)/2}^- B_l^- & \textrm{---} & A_k^+ B_l^-
\end{array}
\quad\,\,
\begin{array}{ccc}
\phantom{-\!}x_i \!-\! y_{j + (n-1)/2}~& \textrm{---} & ~~-\!x_k \!-\! y_{j + (n-1)/2} \\
| & & | \\
-\!x_i \!-\! y_{l + (n-1)/2}~& \textrm{---} & ~~\phantom{-\!}x_k \!-\! y_{l + (n-1)/2}
\end{array}
\label{vfrectangled}
\end{equation}
forbid the following combinations of phases:
\begin{equation}
\textrm{Cases (4), (5) forbid:} \qquad
\begin{array}{ccc}
\textrm{(CC)}~~& \textrm{---} & ~~\textrm{(TT)} \\
| & & | \\
\textrm{(CC)}~~& \textrm{---} & ~~\textrm{(TT)}
\end{array}
\quad {\rm and} \quad
\begin{array}{ccc}
\textrm{(TT)}~~& \textrm{---} & ~~\textrm{(CC)} \\
| & & | \\
\textrm{(TT)}~~& \textrm{---} & ~~\textrm{(CC)}
\end{array}
\label{eq:forbid2}
\end{equation}
Note that Case~(5) includes as a subcase the four terms around a single edge---the two endpoints of an edge and the two sides separated by it. In this special instance, conclusion~(\ref{eq:forbid2}) is implied by the consideration of wedge nesting; viz. Figure~\ref{Fig:rule1 of faces}. 

\begin{figure}[t]
 \centering
 \begin{minipage}[t]{.49\textwidth}
  \centering
  \includegraphics[width=\linewidth]{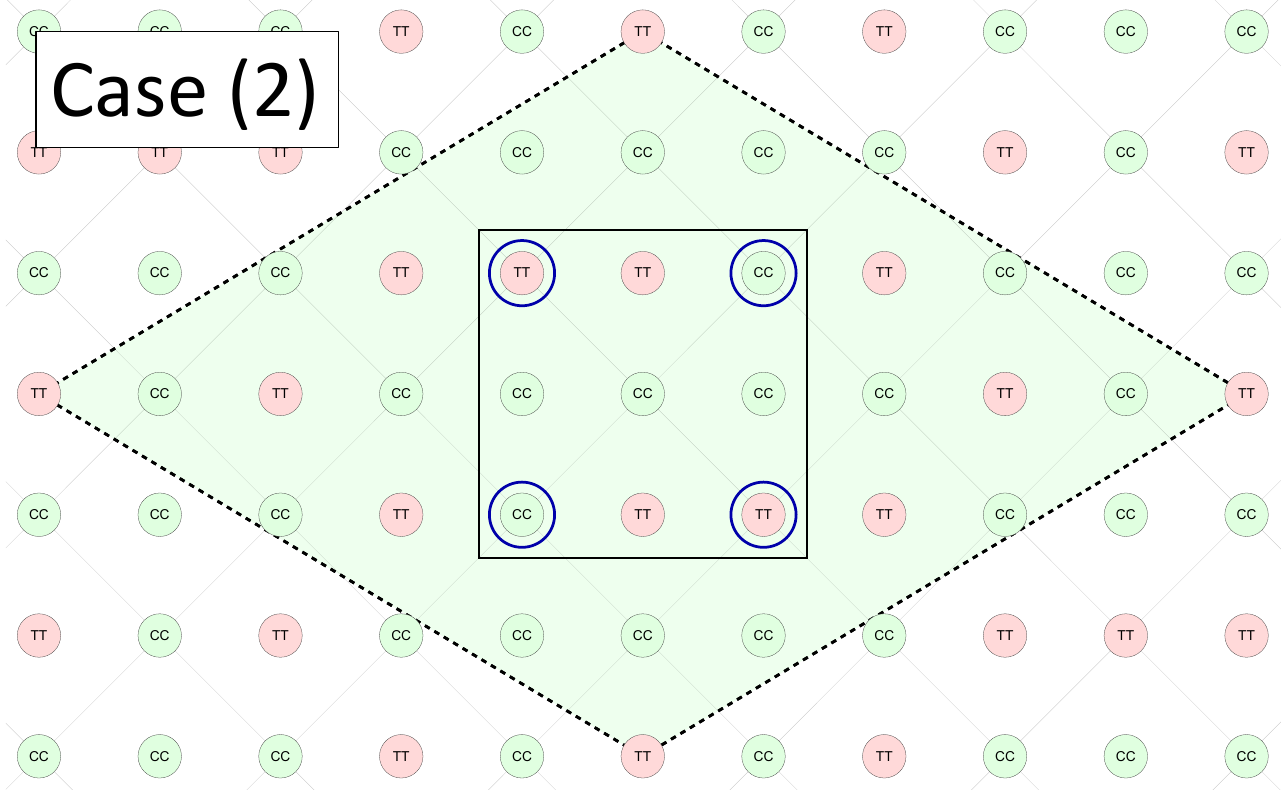}\\
  \vspace*{2mm}
  \includegraphics[width=\linewidth]{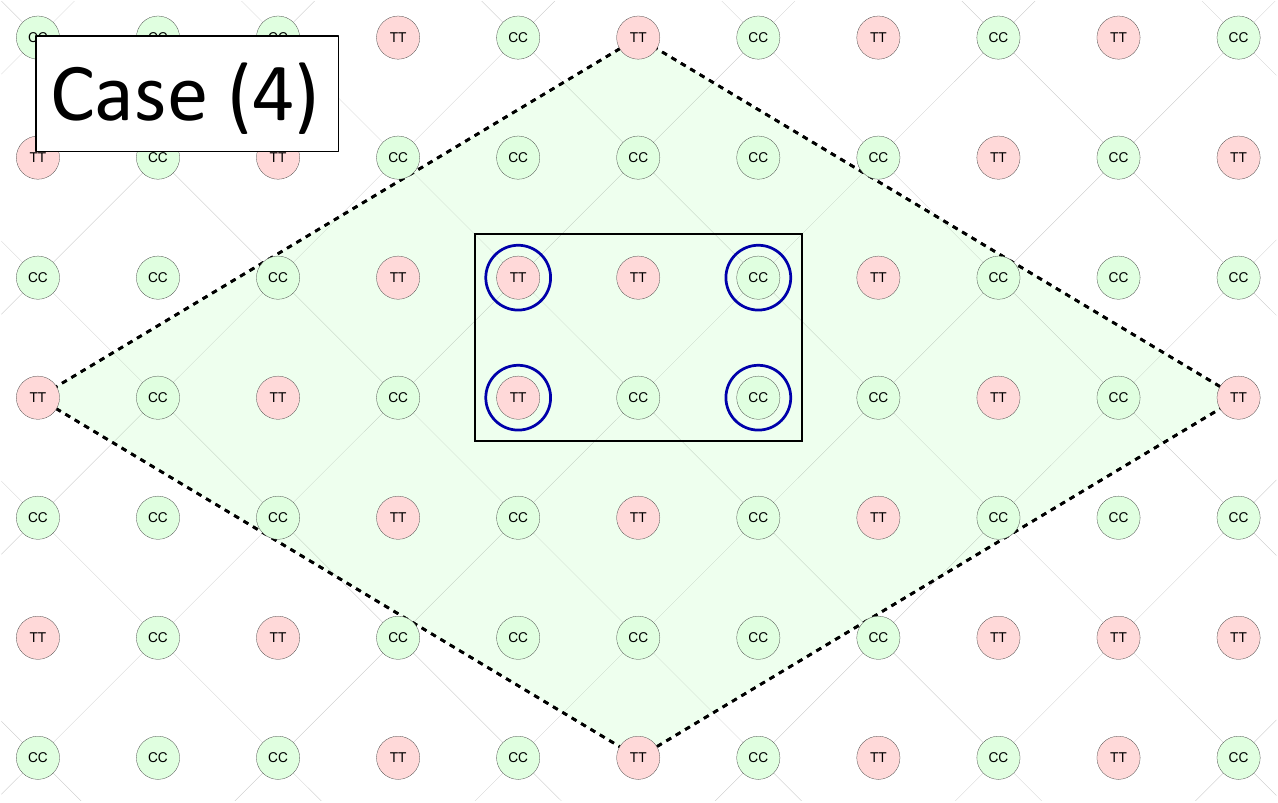}
  \par\smallskip
 \end{minipage}\hfill
 \begin{minipage}[t]{.49\textwidth}
  \centering
  \includegraphics[width=\linewidth]{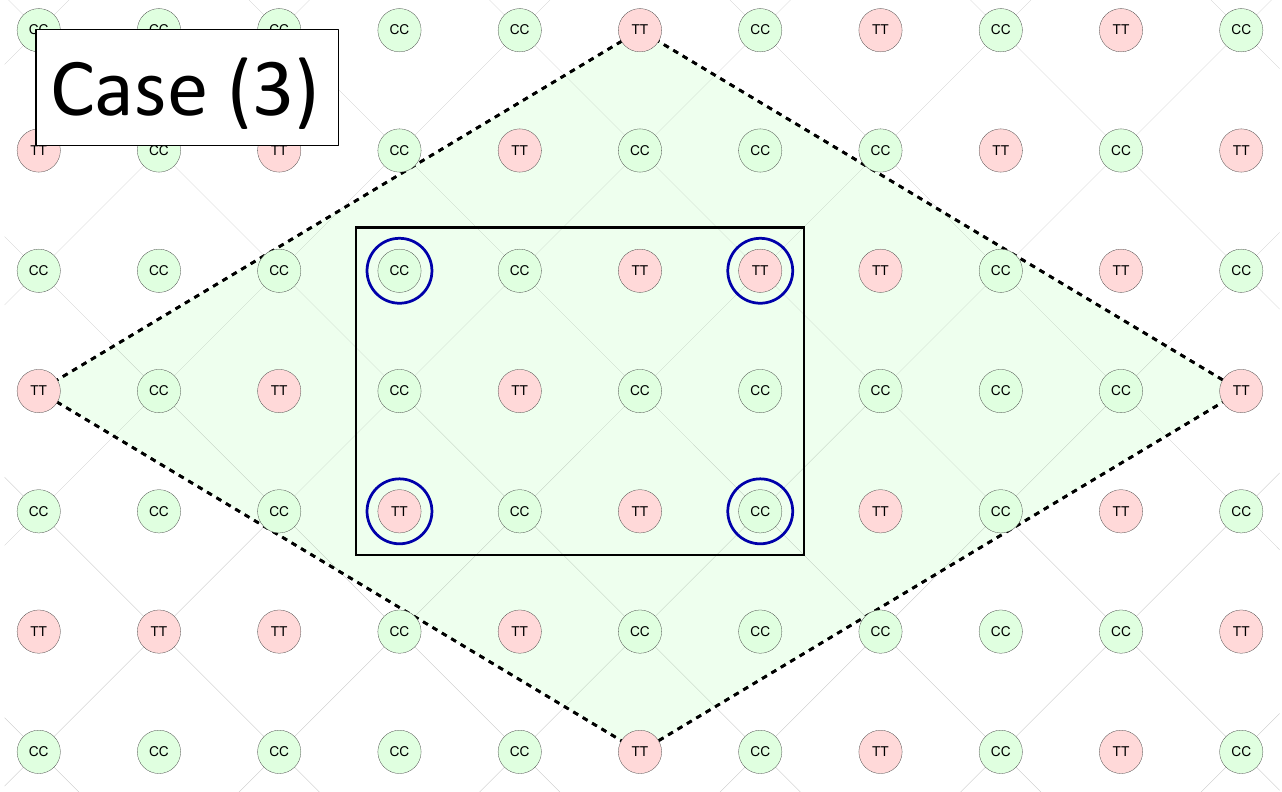}\\
  \vspace*{2mm}
  \includegraphics[width=\linewidth]{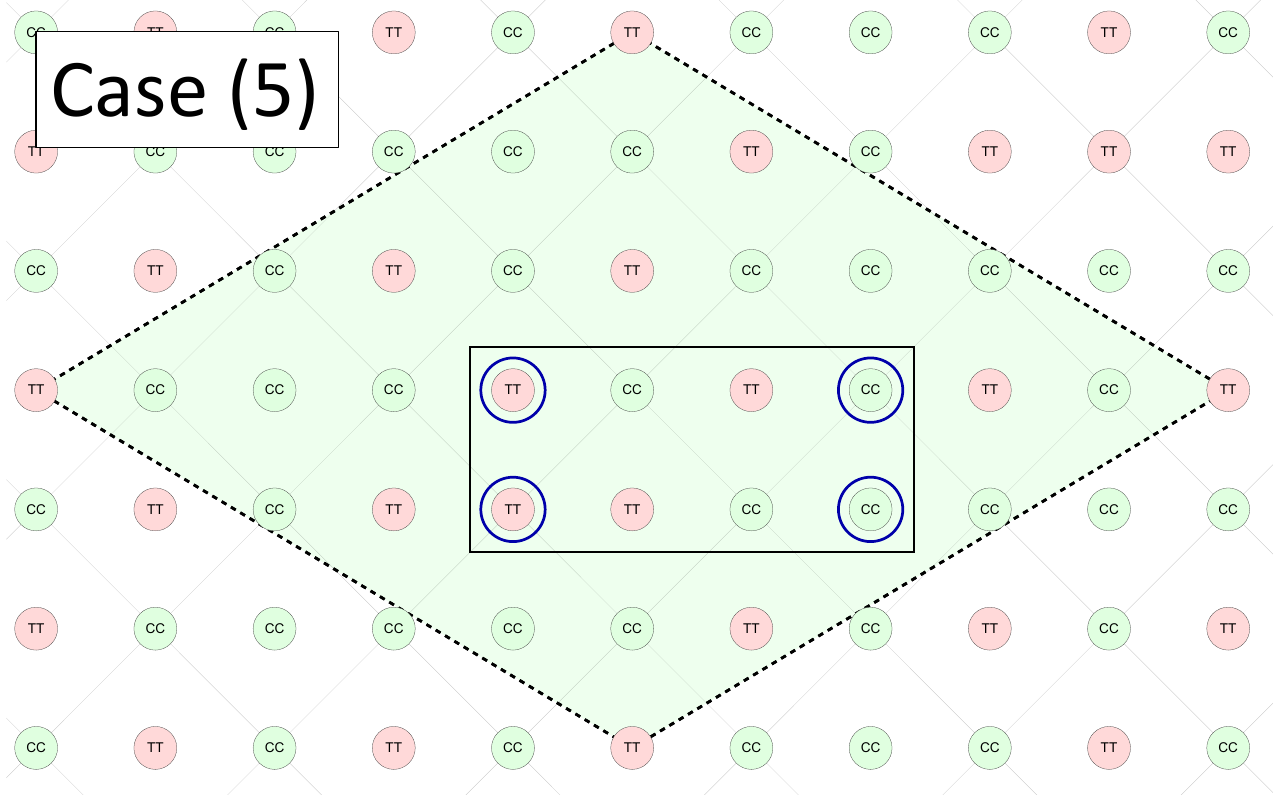}
  \par\smallskip
 \end{minipage}\hfill
 \caption{Globally forbidden phase patterns~(\ref{vvrectangle}-\ref{vfrectangled}); Case~(1) is covered in Figure~\ref{Fig:obstructface}.}
 \label{Fig:nac-mixed}
\end{figure}

The five types of rectangular constraints are illustrated in Figure~\ref{Fig:nac-mixed}.

\paragraph{Comments}
The constraints described above are not independent. Indeed, we are analyzing how the phases of $2mn$ subregions are decided by $m+n$ values of $x_i$ and $y_j$, so the number of independent constraints is $2mn - m - n$. This count does not incorporate the constraints from entanglement wedge nesting, which were discussed in Section~\ref{sec:phases_vertices}.

We subjoin the following comments:
\begin{itemize}
\item The additive form $S = l^A + l^B$ of the entropy does not introduce any further constraints beyond Cases~(1) through (5) above. One may construct more elaborate constraints by combining the rectangular ones described above, but violating them is always accompanied by a violation of (\ref{eq:forbid1}) or (\ref{eq:forbid2}) on some rectangle.  
\item We have discussed how the complement gaps $x_i$ and $y_j$ defined in (\ref{def:cga}-\ref{def:cgb}) constrain the phases. It is interesting to ask the converse question: if a putative phase assignment satisfies all rectangular constraints, does there necessarily exist a consistent set of complement gaps that realizes it? The next subsection explains that the answer is affirmative.
\end{itemize}

\begin{figure}[t]
 \centering
 \includegraphics[width=0.5\textwidth]{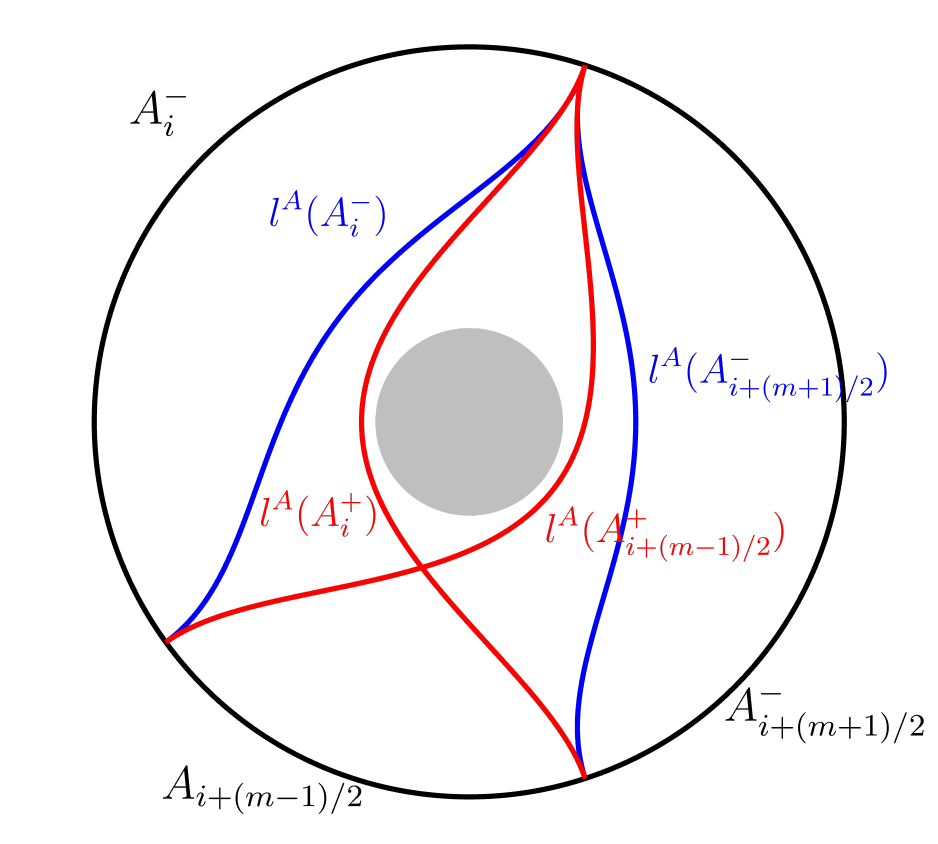}
 \caption{Geometric origin of~\eqref{eq:realizability-admissible-gaps}. Reconnecting the red geodesics and relaxing produces two new geodesics, which are in the same homology class as the blue pair. If (\ref{eq:gap-pair-uncrossing}) were nonpositive, the new geodesics would be strictly shorter than the blue geodesics.}
 \label{Fig:pairsum}
\end{figure}

\subsection{Realizability of phase patterns}
Consider an assignment of CC and TT phases to faces and vertices, which does not contain the forbidden arrangements~(\ref{eq:forbid1}) and (\ref{eq:forbid2}). We first show that any such phase assignment can arise from a consistent choice of complement gaps $x_i$ and $y_j$, which were defined in (\ref{def:cga}-\ref{def:cgb}). To be \emph{consistent}, the gaps must satisfy: 
\begin{equation}
 x_i+x_{i+(m-1)/2} > 0\qquad {\rm and} \qquad
 y_j+y_{j+(n-1)/2} > 0
 \qquad\text{for all }i,j.
 \label{eq:realizability-admissible-gaps}
\end{equation}

To see the necessity of (\ref{eq:realizability-admissible-gaps}), observe that the positive terms in expression
 \begin{equation}
 x_i+x_{i+(m-1)/2}
 = l^A\big(A_i^+\big) + l^A\big(A_{i+(m-1)/2}^+\big) - l^A\big(A_{i}^-\big) - l^A\big(A_{i+(m+1)/2}^-\big)
 \label{eq:gap-pair-uncrossing}
 \end{equation}
represent a pair of intersecting geodesics with the same endpoints as the negative terms. Cutting and rejoining them and then minimizing produces a new pair of geodesics homologous to $A_{i}^-$ and $A_{i+(m+1)/2}^-$, which---if (\ref{eq:gap-pair-uncrossing}) were nonpositive---would be shorter than $l^A\big(A_{i}^-\big)$ and $l^A\big(A_{i+(m+1)/2}^-\big)$. The argument is illustrated in Figure~\ref{Fig:pairsum}. 

\paragraph{Complement gaps to match a given phase pattern} 
Because (\ref{eq:forbid1}) and (\ref{eq:forbid2}) do not occur, the sets 
\begin{equation}
T_j = \{ A_i^+~|~ A_i^+ B_j^- \textrm{~is CC}\} \cup \{ A_i^-~|~ A_i^- B_j^- \textrm{~is CC}\}
\label{def:tj}
\end{equation}
are all comparable (nested in one another).\footnote{By exploiting the nesting property of sets $T_j$, one can recast the constraints on phases in an alternative way, in which the additivity constraints become local while the wedge nesting constraints become non-local. That alternative formulation can be useful for other purposes such as---for example---enumerating the allowed phase arrangements. The algebraic background relevant to such a formulation can be found in References~\cite{Ryser:1957matrices} and \cite{Kim:2013lonesum}.} If they were not, any choice of $A_i^\pm \in T_j \setminus T_l$ and $A_k^\pm \in T_l \setminus T_j$ would produce one of the forbidden rectangles from Section~\ref{sec:nac}. The nesting property of (\ref{def:tj}) implies that regions $A_i^\pm$ can be ordered so that, for all $j$, the first $|T_j|$ terms have $A_i^\pm B_j^-$ in the CC phase and the last $2m - |T_j|$ terms have $A_i^\pm B_j^-$ in the TT phase.

Set
\begin{equation}
x_i = \#\{ j~|~A_i^+ B_j^-\textrm{~is TT}\} + \#\{ j~|~A_{i+(m+1)/2}^- B_j^-\textrm{~is CC}\} - n + \epsilon
\label{eq:setxi}
\end{equation}
with $0 < \epsilon \ll 1$. Order the $2m$ values of $\pm x_i$ from smallest (first) to the largest ($(2m)^{\rm th}$). Under the mapping $x_i \to A_i^+$ and $-x_i \to A_{i+(m+1)/2}^-$, this ordered sequence induces an ordering of regions $A_i^\pm$. This ordering has the characteristic stipulated in the previous paragraph. Indeed, as a consequence of the nesting property of sets $T_j$, if $A_i^+ B_j^-$ / $A_{i+(m+1)/2}^- B_j^-$ is in the CC phase but $A_k^+ B_j^-$ / $A_{k+(m+1)/2}^- B_j^-$ is in the TT phase then $\pm x_i < \pm x_k$ (independent signs).

Set $y_{j+(n-1)/2}$ to any value between the $|T_j|^{\rm th}$ and the $(|T_j|+1)^{\rm th}$ term in the ordered sequence of $\pm x_i$s. If $|T_j|=2m$ set $y_{j+(n-1)/2} > \max |x_i|$ and if $|T_j|=0$ we set $y_{j+(n-1)/2} < - \max |x_i|$.

By construction, all $A_i^\pm B_j^-$ in the CC phase have $\pm x_i - y_{j+(n-1)/2} < 0$ and all those in the TT phase have  $\pm x_i - y_{j+(n-1)/2} > 0$. That is, we have found a tentative set of complement gaps, which reproduces the given phase pattern. It remains to verify (\ref{eq:realizability-admissible-gaps}).

For a contradiction, suppose $x_i+x_{i+(m-1)/2} \leq 0$. This means that 
\begin{align}
& \#\{ j~|~A_i^+ B_j^-\textrm{~is TT}\} + \#\{ j~|~A_{i+(m+1)/2}^- B_j^-\textrm{~is CC}\} \nonumber \\
+\, & \#\{ j~|~A_{i}^- B_j^-\textrm{~is CC}\} + \#\{ j~|~A_{i+(m-1)/2}^+ B_j^-\textrm{~is TT}\} \leq 2n - 1
\end{align}
These terms make two vertical files of faces and vertices on the torus. By the pigeonhole principle, there is at least one horizontal vertex-face pair with the vertex in the TT phase and the face in the CC phase. But that is forbidden by item~(ii) in Lemma~\ref{lemma2}.

We now turn to the consistency of the $y_j$. Indexing from smallest to largest, the first $m$ terms in the ordered sequence of $\pm x_i$ are negative and the next $m$ terms are positive. Therefore, it is possible to choose $y_{j+(n-1)/2}+y_{j-1} > 0$ unless $|T_j| + |T_{j+(n-1)/2}| \leq 2m -1$. Referring to (\ref{def:tj}), this would mean that two neighboring horizontal ranks on the torus---those labeled by $B_j^-$ and $B_{j+(n-1)/2}^-$---contain at most $2m-1$ vertices and faces in the CC phase. Again, by the pigeonhole principle, these two ranks would then contain at least one vertical vertex-face pair in the TT phase. But that is forbidden by item~(i) in Lemma~\ref{lemma2}. Cyclically shifting the subscript, this establishes $y_j+y_{j+(n-1)/2} > 0$ for all $j$.

N.B.: Observe that the rectangular conditions of Section~\ref{sec:nac} are enough to ensure that the phases originate from some set of lengths $l^A(A_i^\pm)$ and $l^B(B_j^\pm)$, related by the complement gaps (\ref{def:cga}-\ref{def:cgb}). On the other hand, the requirements of entanglement wedge nesting in Lemma~\ref{lemma2} guarantee (\ref{eq:realizability-admissible-gaps}). In effect, conditions~(\ref{eq:realizability-admissible-gaps}) manifest the demands of Section~\ref{sec:phases_vertices}.

\paragraph{Not every geometry can realize every phase structure} On the discrete $(m,n)$ toric kinematic space, set all faces in the TT phase. By Lemma~\ref{lemma2}(iii), this forces all vertices to be in the CC phase. This phase assignment satisfies all conditions from entanglement wedge nesting and additivity, which were laid out in Sections~\ref{sec:phases_vertices} and \ref{sec:nac}.

Consider a rotationally symmetric two-sided black hole whose two sides are isometric to one another. With these assumptions, the phase of $A_i^+ B_j^-$ depends solely on whether that region covers more or less than half of the combined circumferences of the asymptotic boundaries. Denoting the angular sizes of regions $A_i$ with $\theta_i$ and those of $B_j$ with $\phi_j$, setting all faces to the TT phase requires:
\begin{equation}
\sum_{k=0}^{(m-1)/2} \theta_{i+k} + \sum_{l=0}^{(n-3)/2} \phi_{j+l} 
\,\,>\,\, \sum_{k=(m+1)/2}^{m-1} \theta_{i+k} + \sum_{l=(n-1)/2}^{n-1} \phi_{j+l} 
\end{equation}
Summing this over all $i$ and $j$ gives:
\begin{equation}
2\pi n = \sum_{i=1}^m \sum_{j=1}^n \theta_i > \sum_{i=1}^m \sum_{j=1}^n \phi_j = 2\pi m
\label{cond:nonrotational}
\end{equation}
For $m \geq n$ this is a contradiction. This simple example shows that not all geometries can realize all phase patterns, which are allowed by the considerations in Sections~\ref{sec:phases_vertices} and \ref{sec:nac}. 

Conversely, a phase pattern can serve as a witness of a qualitative feature of the geometry. In this example, the `all faces TT' pattern signals the breaking of one of the two symmetries: the rotational symmetry and/or the $\mathbb{Z}_2$ involution that switches the two asymptotic sides.

\paragraph{Some geometry realizes every phase structure}
The construction around equation~(\ref{eq:setxi}) demonstrates that every allowed phase pattern arises from some set of complement gaps. On the other hand, the previous example shows that not every geometry can realize the requisite complement gaps. If so, can we be sure that every phase pattern allowed by Sections~\ref{sec:phases_vertices} and \ref{sec:nac} can be realized by at least one time reversal-symmetric geometry? In other words, might there be additional constraints on the complement gaps---beyond constraint~(\ref{eq:realizability-admissible-gaps})---which preclude some hypothetically feasible phase pattern?

Appendix~\ref{app:physical-realizability} constructs an explicit geometry, which realizes any phase pattern that satisfies the entanglement wedge nesting and additivity constraints. The construction was aided by ChatGPT 6 Pro and ChatGPT 6.2.

\section{Localization of sum / integral on kinematic space}
\label{sec:topcycles}

In Section~\ref{sec:localize}, we found that sum~(\ref{sumsumcmi}) localizes on CC-X and CC-CC edges. Those edges indicate phase transitions, which toggle between zero and non-zero values of conditional mutual information. The latter characterization extends to the Crofton integral~(\ref{continuumuv}). Crucially, the sum / integral localizes on what generically is a codimension-one locus. This section characterizes this locus in topological terms. We continue to assume that CT, TC and X phases do not materialize because the throat connecting the two asymptotic boundaries is long and wide.


\subsection{Sum / integral localizes on nonintersecting loops}
\label{sec:lines}

Working in discrete settings, we introduce an auxiliary graph $\Gamma$, which is designed to cross all CC-CC edges and no others. In the continuum limit, $\Gamma$ becomes the codimension-one locus, on which integral~(\ref{continuumuv}) localizes. 

We shall see that $\Gamma$ consists of non-intersecting loops. The later subsections characterize the wrapping numbers of the loops of $\Gamma$.

\begin{figure}[t]
\centering
\includegraphics[width=.98\textwidth]{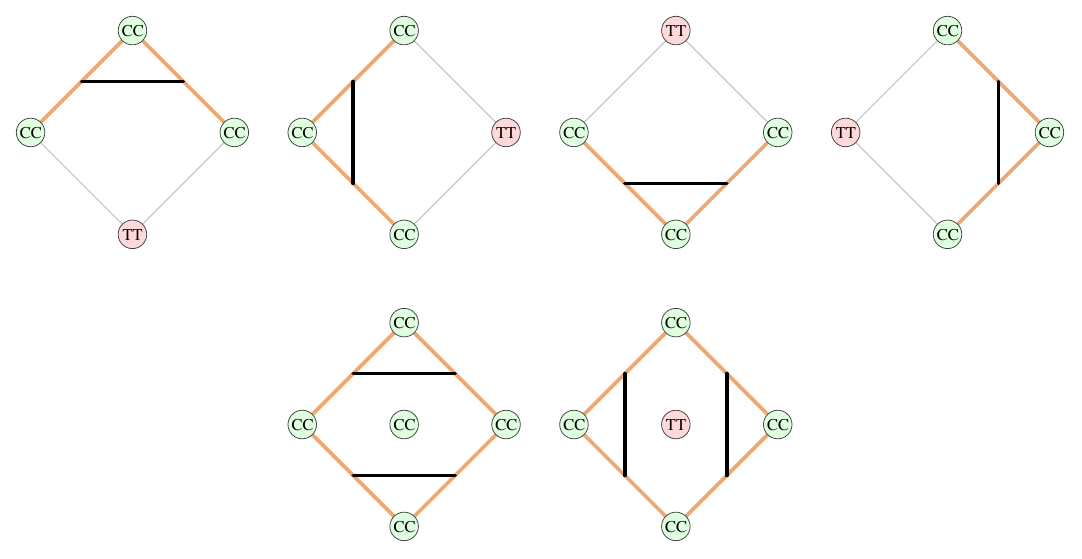}
\caption{Definition of graph $\Gamma$; CC-CC edges are highlighted in orange.}
\label{Fig:Rules}
\end{figure}

\paragraph{Definition} Construct $\Gamma$ according to the following rules (see Figure~\ref{Fig:Rules}):
\begin{enumerate}
\item If a face has four incident vertices in the CC phase, connect the midpoints of its edges with two vertical or horizontal segments; see the lower row in Figure~\ref{Fig:Rules}:
\begin{enumerate}
\item[a.] If the face is in the CC phase, draw a pair of horizontal lines.
\item[b.] If the face is in the TT phase, draw a pair of vertical lines.
\end{enumerate}
\item If a face has three incident vertices in the CC phase, connect the midpoints of the two CC-CC edges with a line segment; see the upper row in Figure~\ref{Fig:Rules}.
\item If a face has two incident vertices in the CC phase, do not draw anything in it.
\end{enumerate}
These instructions are exhaustive because every face has at least two vertices in the CC phase; this follows from the nonexistence of TT-TT edges.

When a face has two CC and two TT vertices, they alternate around its boundary so none of its edges is CC--CC. Therefore, $\Gamma$ crosses every CC--CC edge exactly once; it also crosses no other edges. At each crossed midpoint of an edge, the segments from the two incident faces join without an endpoint so $\Gamma$ consists of loops. The routing of $\Gamma$ is defined to be noncrossing. In summary, $\Gamma$ has the following characteristics:
\begin{itemize}
\item It crosses all CC-CC edges once and never crosses other edges.
\item It consists of nonintersecting loops.
\item All its vertical segments pass through TT faces and all its horizontal segments pass through CC faces. This follows from Lemma~\ref{lemma2}(i).
\end{itemize}
The first two points persist in the continuum. They characterize the locus where the Crofton integral localizes.


\subsection{Existence and winding of noncontractible loops}
\label{sec:loops}

There are $mn$ left-moving edges because each of the $mn$ vertices is incident to exactly two of them (and each edge has two endpoints). Because there are no TT-TT edges, every vertex in the TT phase contributes two left-moving CC-TT edges. Let $N_{\mathrm{TT}}$ count the vertices in the TT phase. Then  $\Gamma$ crosses $mn-2N_{\mathrm{TT}}$ left-moving edges. Crucially, this number is odd.

If we remove right-moving edges from Figure~\ref{Fig:torus for EWN}, the remaining graph---with only left-moving edges in it---consists of closed cycles. Consider a contractible loop in graph $\Gamma$. It bounds a disk and therefore crosses each cycle of left-moving edges an even number of times: every entry into the disk is accompanied by an exit. If all components of $\Gamma$ were contractible, the total number of left-moving edges crossed by $\Gamma$ would therefore be even. This shows that {\bf $\Gamma$ must contain at least one noncontractible loop.}

\paragraph{Allowed winding classes}
\label{sec:wrappers}
We now argue that the non-contractible loops must have wrapping numbers $(1,1)$ or $(1,-1)$ in the cycle basis defined in Figure~\ref{Fig:torus for EWN}. 

As a first step, we establish that there exists either a complete vertical chain of faces in the TT phase or a complete horizontal chain of faces in the CC phase. Consider 
\begin{equation}
\tilde{T}_j = \{ A_i^+~|~ A_i^+ B_j^- \textrm{~is CC}\} .
\label{def:tj2}
\end{equation}
If one of them contains $m$ elements, we have the desired horizontal chain. If none does, recall that sets $\tilde{T}_j$ are nested. (We showed this below equation~(\ref{def:tj}) for the sets $T_j$, but the property continues to hold after removing elements $A_i^-$ from $T_j$.) Therefore, any $A_{i^*}^+$ that is not part of the largest $\tilde{T}_j$ is also outside all the other $\tilde{T}_j$s. This means that every $A_{i^*}^+ B_j^-$ (for all $j$) is in the TT phase, giving the desired vertical chain.

Draw a straight line through the centers of the faces in the chain stipulated in the previous paragraph. Up to orientation reversal, the line has winding $(1, 1)$ or $(1,-1)$ in the convention of Figures~\ref{fig:torusscheme} and \ref{Fig:torus for EWN}. Observe that, by construction, graph $\Gamma$ never crosses that line. Indeed, $\Gamma$ could only cross the horizontal line in a vertical segment, but those only occur on faces in the TT phase. Likewise, the vertical line could only be crossed by $\Gamma$ in a horizontal segment, but those only occur on faces in the CC phase.

The only windings, which have zero intersection with cycle $(1, \pm 1)$ are multiples of $(1,\pm 1)$. But the winding $(a,b)$ of a loop in $\Gamma$ must have $a$ and $b$ coprime or else the loop would self-intersect. This leaves $(- 1, \mp 1)$, $(0,0)$ and $(1, \pm 1)$ as the only possibilities. Therefore, up to a meaningless orientation reversal, the noncontractible loop(s) of $\Gamma$ must have winding $(1,1)$ or $(1,-1)$.

Taking the continuum limit, we conclude that integral~(\ref{continuumuv}) localizes on nonintersecting loops, at least one of which has winding $(1, \pm 1)$. We saw one example of this finding in Section~\ref{sec:differential entropy}.

\subsection{Changes under phase transitions}
\label{sec:phasewraps}
Figure~\ref{Fig:fundamentals} shows the allowed CC\,$\leftrightarrow$\,TT phase transitions on the kinematic torus. A change in the phase of a vertex creates or annihilates a minimal contractible loop. In what follows we focus on the effect of phase transitions on the faces. By the second item in Lemma~\ref{lemma3}, such transitions always toggle between horizontal and vertical pairs of line segments in $\Gamma$.

\paragraph{Merging and splitting components}
Suppose the two rerouted segments of $\Gamma$ belong to distinct loops. The effect of the rerouting is to add or subtract their winding numbers. Given the conclusions of Section~\ref{sec:loops}, the only possibilities are: 
\begin{align}
(0,0) + (0,0)&\;\leftrightarrow\;(0,0)
\nonumber
\\
(1,\pm 1) + (0,0)&\;\leftrightarrow\;(1,\pm 1)
\label{transwith0} \\
(1,\pm 1) - (1,\pm 1)&\;\leftrightarrow\;(0,0)
\nonumber
\end{align}
These rules are isomorphic to addition (mod 2). In particular, the noncontractible loops of $\Gamma$ can only be created or destroyed in pairs. {\bf If $\Gamma$ contains more than one noncontractible loop, their number must be odd.} We showcase an example with three $(1,-1)$ loops in Figure~\ref{Fig:btz-loop-examples} in Appendix~\ref{App:BTZ}.

Transitions~(\ref{transwith0}) do not change the winding class of the noncontractible loop(s): they cannot transform $(1,1)$ to $(1,-1)$.


\begin{figure}[t]
\centering
\includegraphics[width=0.98\textwidth]{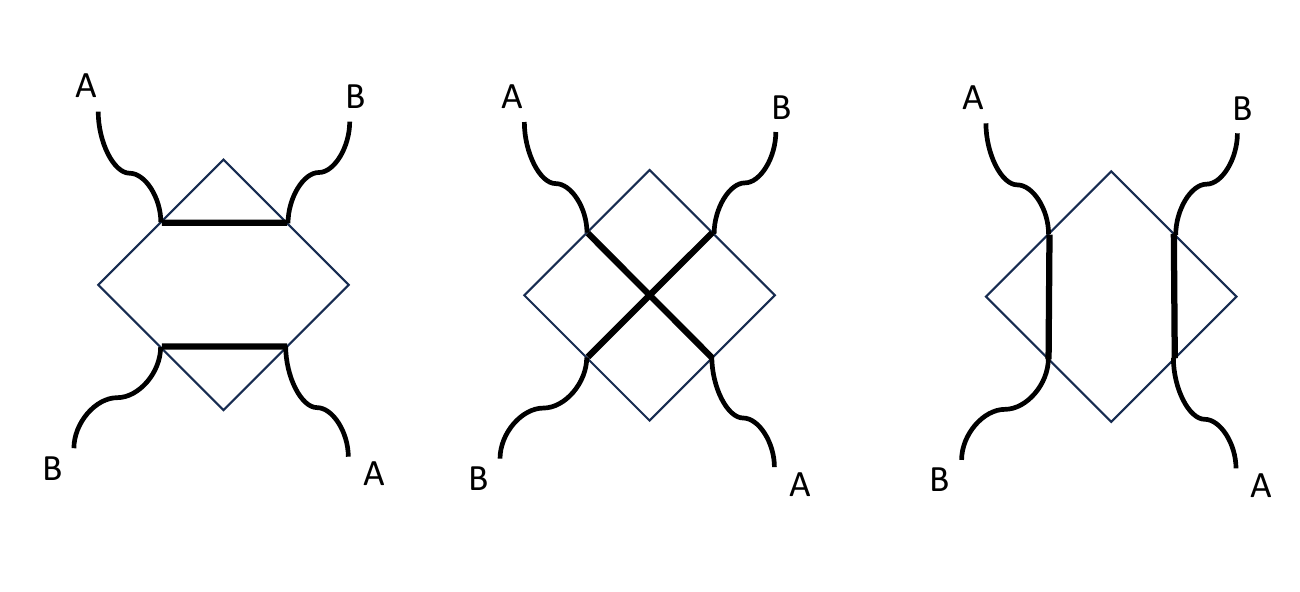}
\caption{A face move that cuts and reconnects a single loop of $\Gamma$. Strands with matching letters join up outside the picture. The loop can only avoid self-intersections on a non-simply connected manifold (such as the torus). The middle panel shows two virtual loops that intersect once; the physical loops of $\Gamma$ before and after the phase transition arise from the two distinct ways of uncrossing these virtual loops.}
\label{Fig:flip of a face term 2}
\end{figure}

\paragraph{Changing the winding class}
Now suppose the two rerouted segments of $\Gamma$ belong to the same loop; viz. Figure~\ref{Fig:flip of a face term 2}. Replacing either arrangement in $\Gamma$ by the virtual crossing in the middle panel produces two distinct virtual loops with a single intersection point; call their homology classes $u$ and $v$. With suitable choices of orientation, the physical loops have homology
\begin{equation}
 w_{\mathrm{before}}=u+v
 \qquad {\rm and} \qquad
 w_{\mathrm{after}}=u-v.
\label{beforeafter}
\end{equation}
Thus, the intersection number of the loops of $\Gamma$ before and after the transition is:
\begin{equation}
 \bigl|\det(w_{\mathrm{before}},w_{\mathrm{after}})\bigr|
 =2\,|\!\det(u,v)|=2.
\label{eq:face-reconnection-intersection}
\end{equation}
In particular, the loops before and after the transition must have distinct and non-zero winding numbers.

The windings found in Section~\ref{sec:loops} allow only one possibility: a transition between unoriented classes $(1,1)$ and $(1,-1)$. Indeed, this pair satisfies~(\ref{eq:face-reconnection-intersection}). Note that the transition in Figure~\ref{Fig:flip of a face term 2} can only proceed if $\Gamma$ contains exactly one noncontractible loop. (If $\Gamma$ contained more, the additional loops unaffected by the transition would intersect the new, rerouted loop.) 
A BTZ example is shown in Figure~\ref{Fig:windingchange} in Appendix~\ref{App:BTZ}.


\section{Loops and differential entropy}
\label{sec:loopsdiffent}
In the previous section, we constructed graph $\Gamma$ so that sum~(\ref{sumsumcmi}) localizes on left-moving edges intersected by $\Gamma$. The edges contribute conditional mutual informations, which are nonvanishing only when both endpoints of the edge are in the CC phase. Let us evaluate these conditional mutual informations using expressions~(\ref{ciscis}) and (\ref{transtrans}).

For definiteness, consider the edge parameterized like in~(\ref{eq:choice1}) and (\ref{eq:choice1 vertex}) but relabeled using $i=i_{\mathrm{old}}+(m+1)/2$ and $j=j_{\mathrm{old}}+(n+1)/2$.
Four cases are distinguished, depending on the phases of the faces on both sides of the edge. We mark them according to the direction of $\Gamma$ to the left / right of the edge: 
\begin{itemize}
\item Horizontal / Horizontal:
\begin{align}
{\rm CMI}_{\rm edge} & = 
S(A_i^+) - S(A_i^-) + S(A_{i+(m-1)/2}^+) - S(A_{i+(m+1)/2}^-)
\nonumber \\
& = S\big(A_{i+(m-1)/2}\, |\, A_i^-\big)\, +\, S\big(A_{i+(m-1)/2}\, |\, A_{i+(m+1)/2}^-\big)
\label{case:hh}
\end{align}
This is the same calculation as in equation~(\ref{eq:example-edge-cmi}).
\item Horizontal / Vertical:
\begin{align}
{\rm CMI}_{\rm edge}
& = S(A_{i+(m-1)/2}^+) - S(A_i^-) + S(B_{j+(n-1)/2}^+) - S(B_j^-)
\label{case:hv}
\end{align}
\item Vertical / Horizontal:
\begin{align}
{\rm CMI}_{\rm edge}
& = S(A_i^+) - S(A_{i+(m+1)/2}^-) + S(B_{j-1}^+) - S(B_{j+(n-1)/2}^-)
\label{case:vh}
\end{align}
\item Vertical / Vertical:
\begin{align}
{\rm CMI}_{\rm edge} 
& = S(B_{j-1}^+) - S(B_j^-) + S(B_{j+(n-1)/2}^+) - S(B_{j+(n-1)/2}^-)
\nonumber \\
& = S\big(B_{j-1}\, |\, B_j^-\big)\, +\, S\big(B_{j-1}\, |\, B_{j+(n-1)/2}^-\big)
\label{case:vv}
\end{align}
\end{itemize}

\paragraph{Properties} Expressions~(\ref{case:hh}-\ref{case:vv}) have several remarkable properties:
\begin{itemize}
\item Horizontal / Horizontal sections of a loop evaluate to two copies of (the discrete version of) the integrand of the differential entropy formula, as in equations~(\ref{eq:example-edge-cmi}-\ref{eq:edge-to-diffent}). This differential entropy computes the length of the common envelope of RT surfaces of regions $A_i^+$.
\item Vertical / Vertical sections of a loop evaluate to two copies of (the discrete version of) the integrand of  differential entropy, which computes the length of the common envelope of RT surfaces of regions $B_j^+$.
\item {\bf Periscopic property:} Suppose a loop makes a periscope-like pattern, going rightward-upward-rightward. Note that the locations where the loop inflects rightward $\to$ upward and upward $\to$ rightward necessarily fall on left-moving edges, whose contributions are given by (\ref{case:hv}) and (\ref{case:vh}). When we add the two expressions, the $A$-part of the resulting sum is the same as in the Horizontal / Horizontal case, schematically: 
\begin{equation}
(\ref{case:hv}) + (\ref{case:vh}) = (\ref{case:hh}) + \textrm{$B$-side terms}
\end{equation}
Thus, we again obtain two copies of (the discrete version of) the differential entropy integrand, which is relevant to computing the length of the common envelope of RT surfaces of $A_i^+$.
\item Likewise, suppose a loop makes a periscope-like pattern upward-rightward-upward. Again, such inflections happen at left-moving edges and formulas~(\ref{case:vh}) and (\ref{case:hv}) apply. We find:
\begin{equation}
(\ref{case:vh}) + (\ref{case:hv}) = (\ref{case:vv}) + \textrm{$A$-side terms}
\end{equation}
\end{itemize}
These properties reveal a remarkable simplicity of sum~(\ref{sumsumcmi}) and integral~(\ref{continuumuv}). 

\subsection{Noncontractible loops}
\label{sec:noncontractible-diffent}

Section~\ref{sec:topcycles} established that \(\Gamma\) contains an odd number of noncontractible loops, all in the same unoriented winding class \((1,\pm1)\). We now show that each noncontractible loop contributes a copy of the differential entropy formula~(\ref{diffent}), plus additional terms from detours.


\paragraph{Shortest noncontractible loops} 
Here $\sum_{\textrm{loop}}$ runs over the left-moving edges crossed by the specified component of $\Gamma$.
Working in the discretuum, suppose a noncontractible loop never backtracks. This means that it passes exactly $2m$ faces in the horizontal direction or $2n$ faces in the vertical direction. The properties listed above immediately imply that sum~(\ref{sumsumcmi}) \emph{restricted to this loop} evaluates to:
\begin{equation}
\frac{1}{2}\sum_{\textrm{loop}}{\rm CMI}_{\rm edge} = 
\begin{cases}
\displaystyle \sum\nolimits_{i=1}^m S(A_i | A_{i+1}^-) & \text{for winding class } (1,-1), \\[6pt]
\displaystyle \sum\nolimits_{j=1}^n S(B_j | B_{j+1}^-) & \text{for winding class } (1,1).
\end{cases}
\label{pqcontinuumsimple}
\end{equation}
In the continuum, this approaches
\begin{equation}
\oint dv^A\,\frac{\partial S(u^A,v^A)}{\partial v^A} =  S_{\rm diff}^A \quad {\rm or} \quad \oint dv^B\,\frac{\partial S(u^B,v^B)}{\partial v^B}
=  S_{\rm diff}^B\,,
\label{eq:edge-sum-diffent2}
\end{equation}
where $S_{\rm diff}^{A,B}$ is the length of the common envelope of RT surfaces of regions $A_i^+$ and $B_j^+$. 

In the case where all regions $A_i^\pm B_j^-$ are either in the CC or in the TT phase, equation~(\ref{eq:edge-sum-diffent2}) `explains' inequality~(\ref{eq:toric}). This is because graph $\Gamma$ contains at least one noncontractible loop and $S_{\rm diff}^{A,B} \geq S_{\rm BH} \equiv S_{A_1 \ldots A_m}$.

\begin{figure}[t]
 \centering
     \includegraphics[width=0.70\textwidth]{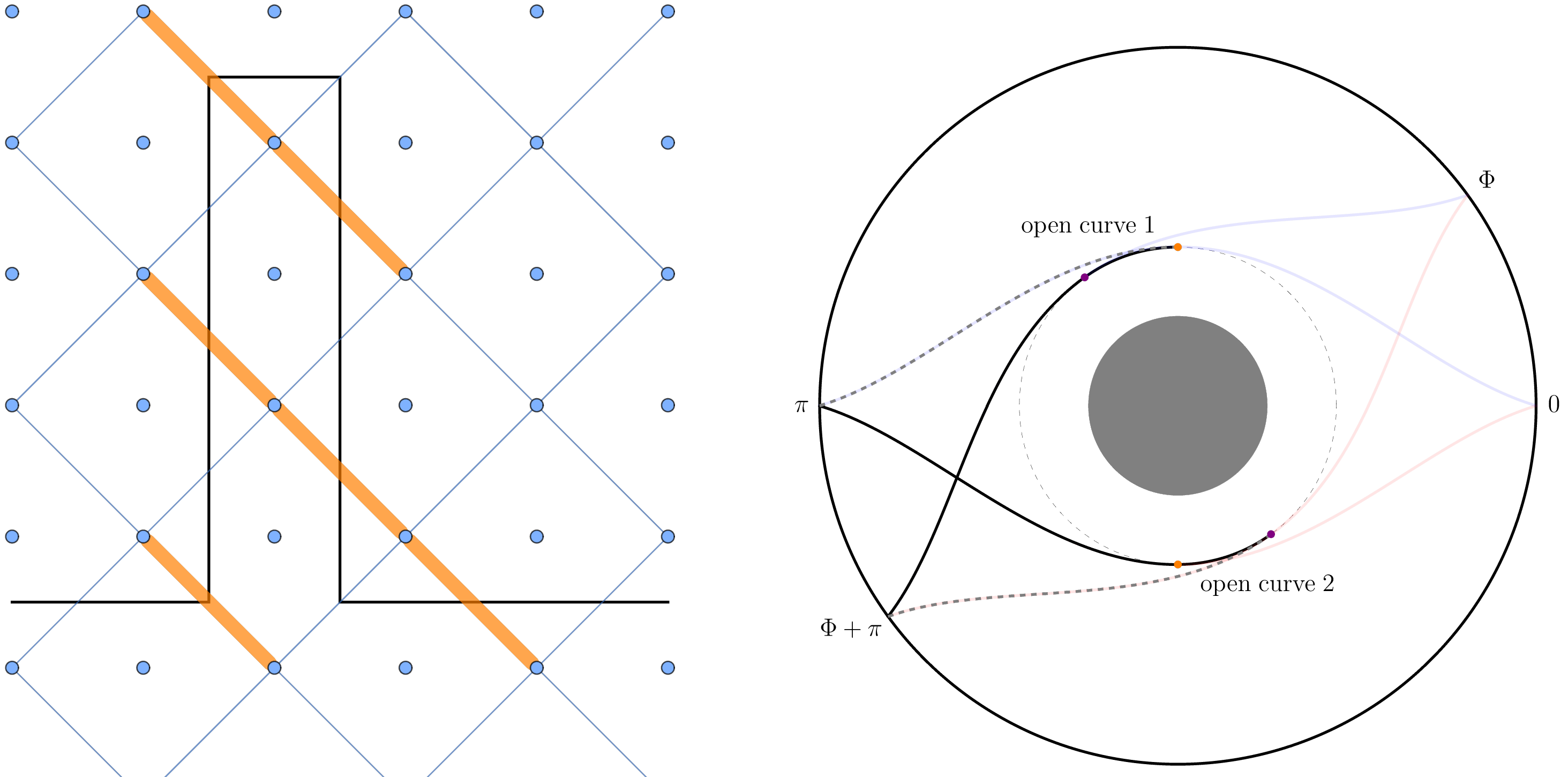}
    \caption{Left: A vertical detour with $K=2$ off a loop with winding \((1,-1)\). Right: The corresponding signed length combination in the bulk from equation~\eqref{finalcontractible}. The segment marked in dashed black is subtracted so the quantity is finite.}
     \label{Fig:geometric picture of open curves}
\end{figure}

\paragraph{Noncontractible loops with detours} We continue to work with a loop in the $(1, \pm 1)$ winding class. However, we now lift the assumption that it passes exactly $2m$ faces in the horizontal direction or $2n$ faces in the vertical direction. This allows the loop to backtrack in the vertical / horizontal direction. 

A simple example is shown in the left panel of Figure~\ref{Fig:geometric picture of open curves}. It depicts an otherwise straight $(1,-1)$ loop, which makes one vertical detour across $2K$ faces, reaching up to the $K^{\rm th}$ left-moving edge above, then returns back down at the first opportunity. (The figure displays the instance $K=2$.) The contribution to this loop from $A$-side quantities again produces $S_{\rm diff}^A$, but the detour introduces additional $B$-side terms. Assuming the initial $(1,-1)$ loop crosses the same edges as in example~(\ref{eq:choice1b}-\ref{eq:choice1 vertexb}), the additional contribution evaluates to:
\begin{align}
+ \,\frac{1}{2}\, \sum_{k=1}^K & \,
\Big(S\big(B_{k+(n-1)/2}\, |\, B_k^-\big)\, +\, S\big(B_{k+(n-1)/2}\, |\, B_{k+(n+1)/2}^-\big)\Big)
\nonumber \\
+ \,\frac{1}{2}\, \sum_{k=1}^{K-1} & \, 
\Big(S\big(B_k\, |\, B_{k+(n+1)/2}^-\big)\,\, +\, S\big(B_k\, |\, B_{k+1}^-\big)\Big)
\label{extraBterms} \\
+\,\,\frac{1}{2} \Big( S(B_K^+) - S(B_{K+(n+1)/2}^-) & \Big)
\,\,\,\,+\,\,\frac{1}{2} \Big( S(B_{(n+1)/2}^+) - S(B_1^-) \Big) 
\nonumber
\end{align}
This expression can be read off from equations~(\ref{case:hh}-\ref{case:vv}) or, equivalently, by applying $K$ vertex moves at $A_{i+1}^- B_{k+(n+1)/2}^-$ and $K$ face moves at $A_{i+(m+1)/2}^+ B_k^-$, viz. Figure~\ref{Fig:fundamentals}. The two sums in (\ref{extraBterms}) arise from left-moving edges crossed by the vertical segments of the detour. They comprise discrete differential entropy elements. The third line in (\ref{extraBterms}) arises from the edges where the loop changes direction---from `corners.' 

Note that expression~(\ref{extraBterms}) does not depend on the horizontal placement of the detour along the $(1,-1)$ cycle. It also does not depend on the width of the detour: in Figure~\ref{Fig:geometric picture of open curves}, had the loop returned down not \emph{at the first opportunity} but further to the right, equation~(\ref{extraBterms}) would remain valid.

\begin{figure}[t]
 \centering
 \begin{minipage}[t]{.416\textwidth}
  \centering
  \raisebox{-5mm}{\includegraphics[width=0.96\linewidth]{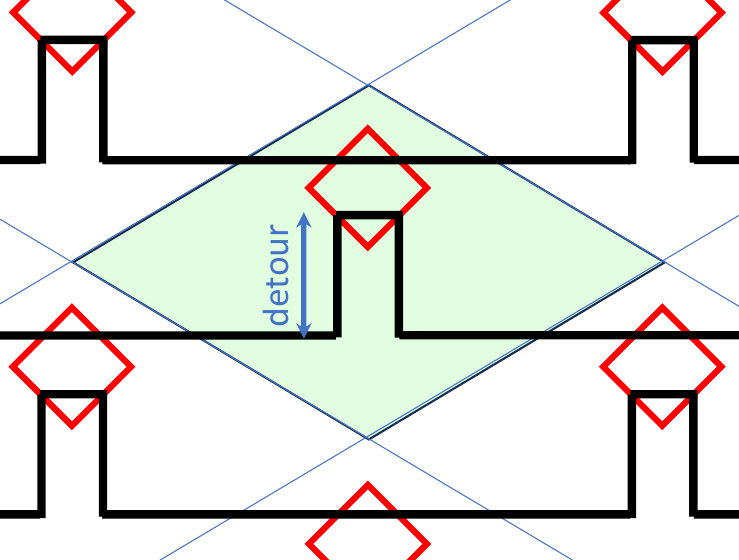}}\\
  \vspace*{2mm}
  \includegraphics[width=.61\linewidth]{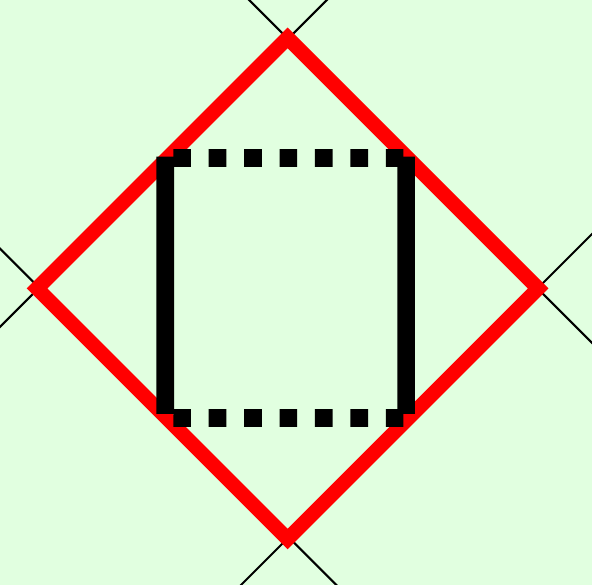}\\
   \vspace*{2mm}
  \includegraphics[width=0.96\linewidth]{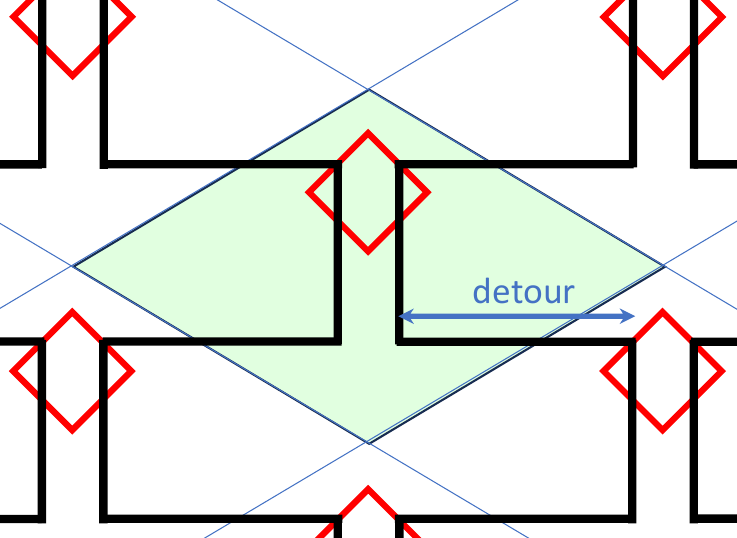}
  \par\smallskip
 \end{minipage}
 \begin{minipage}[t]{.255\textwidth}
  \centering
  \includegraphics[width=\linewidth]{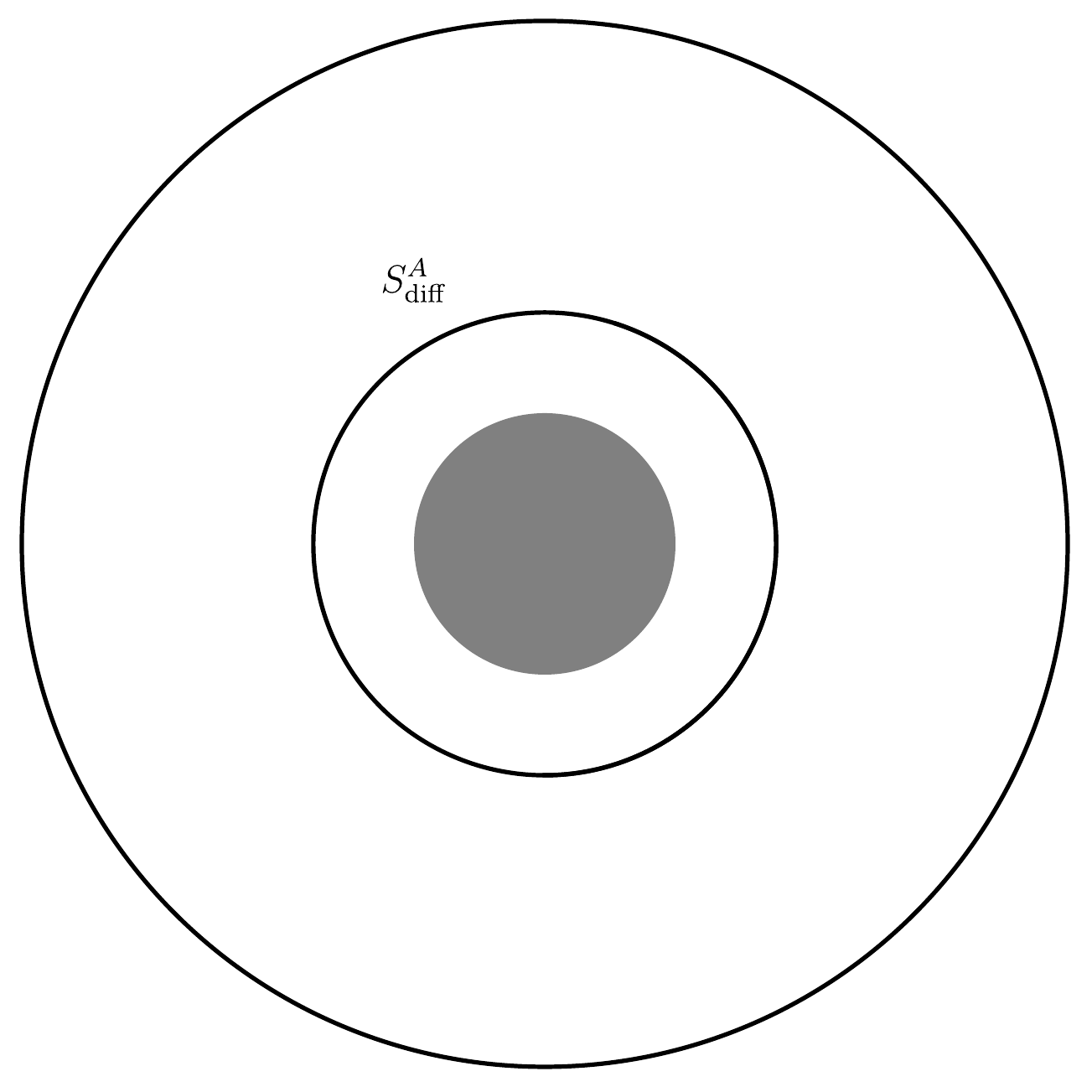}\\
  \vspace*{5.5mm}
  \includegraphics[width=\linewidth]{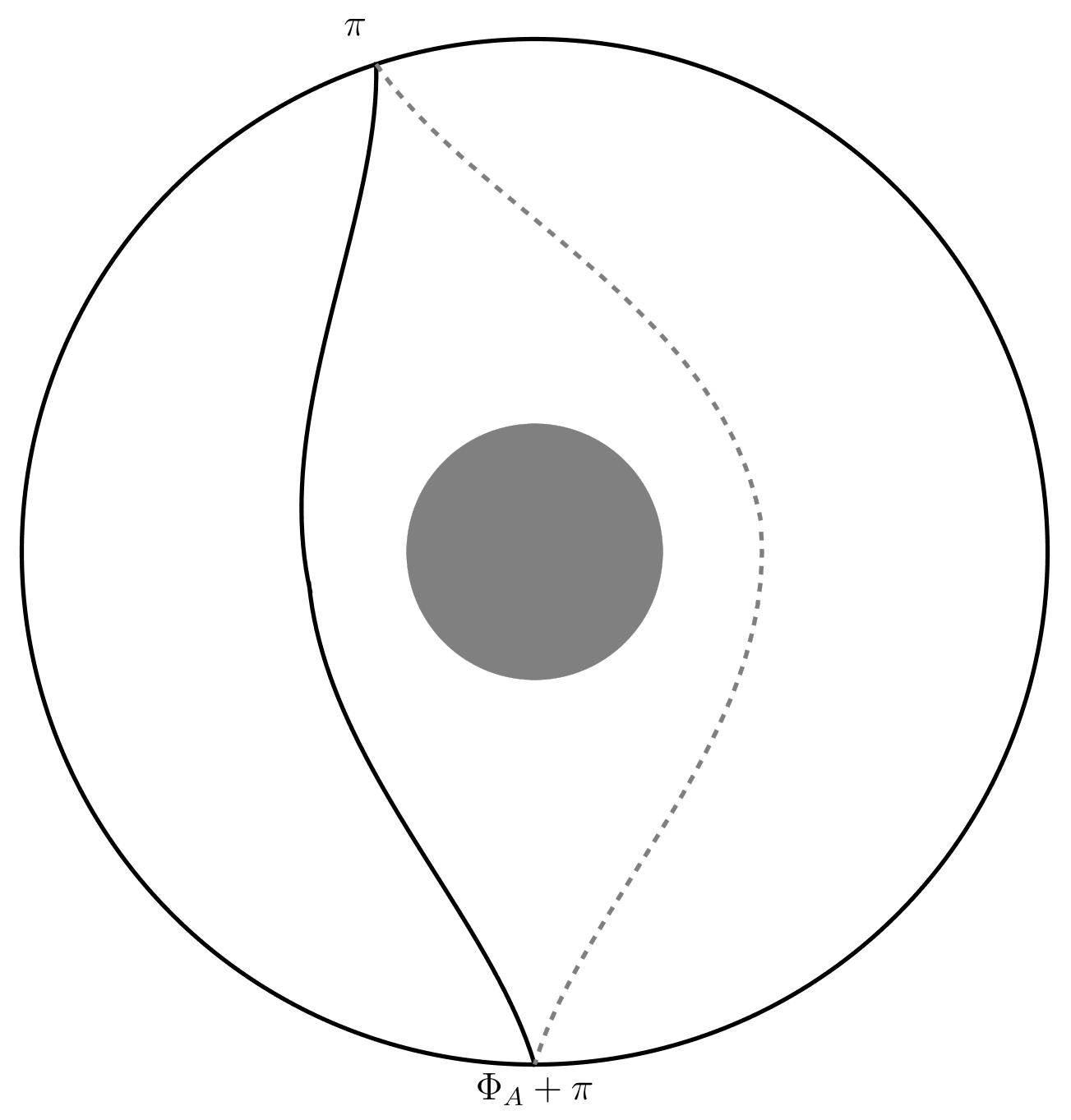}\\
   \vspace*{4mm}
  \includegraphics[width=\linewidth]{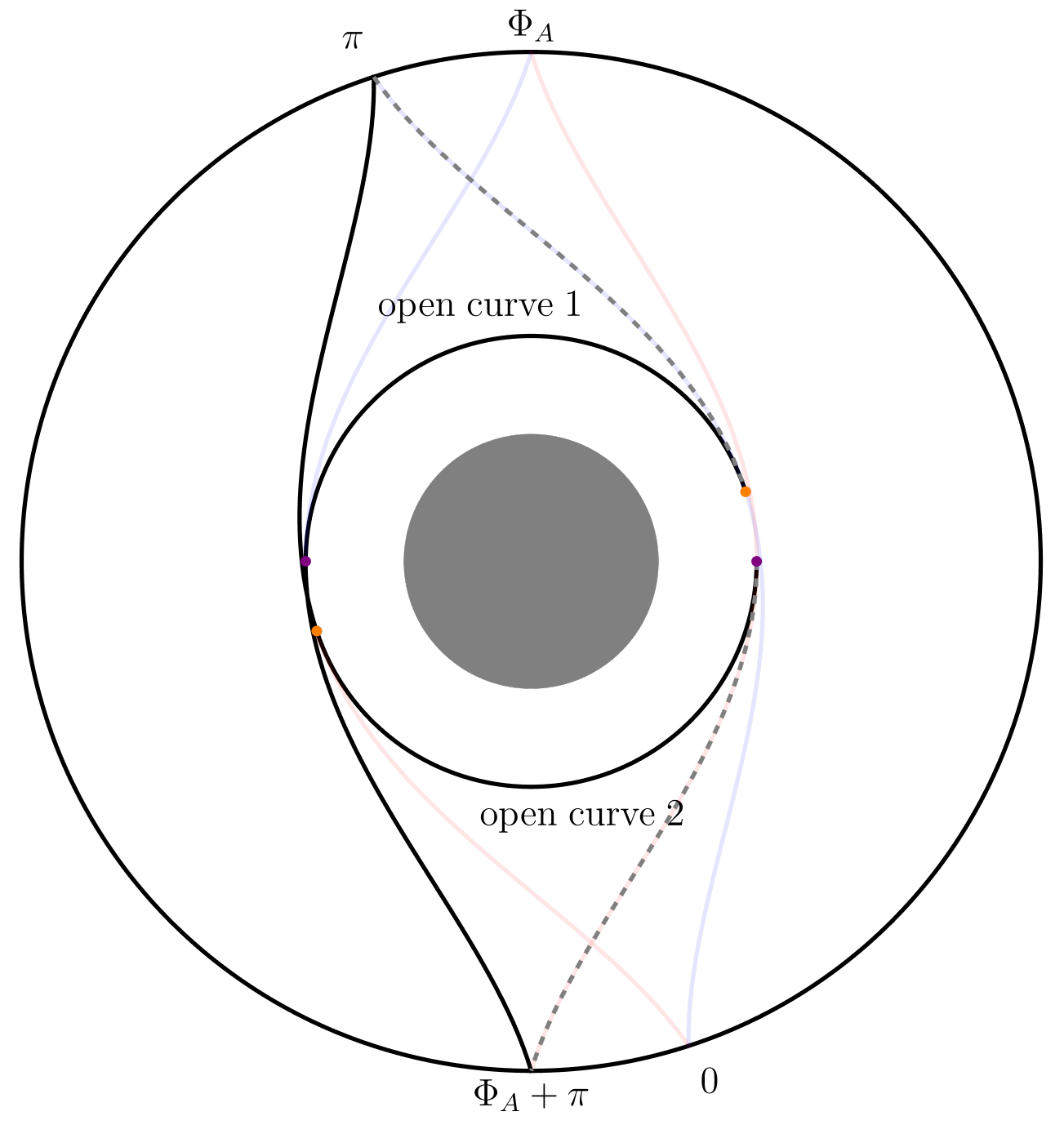}
  \par\smallskip
 \end{minipage}
 \begin{minipage}[t]{.281\textwidth}
  \centering
  \includegraphics[width=\linewidth]{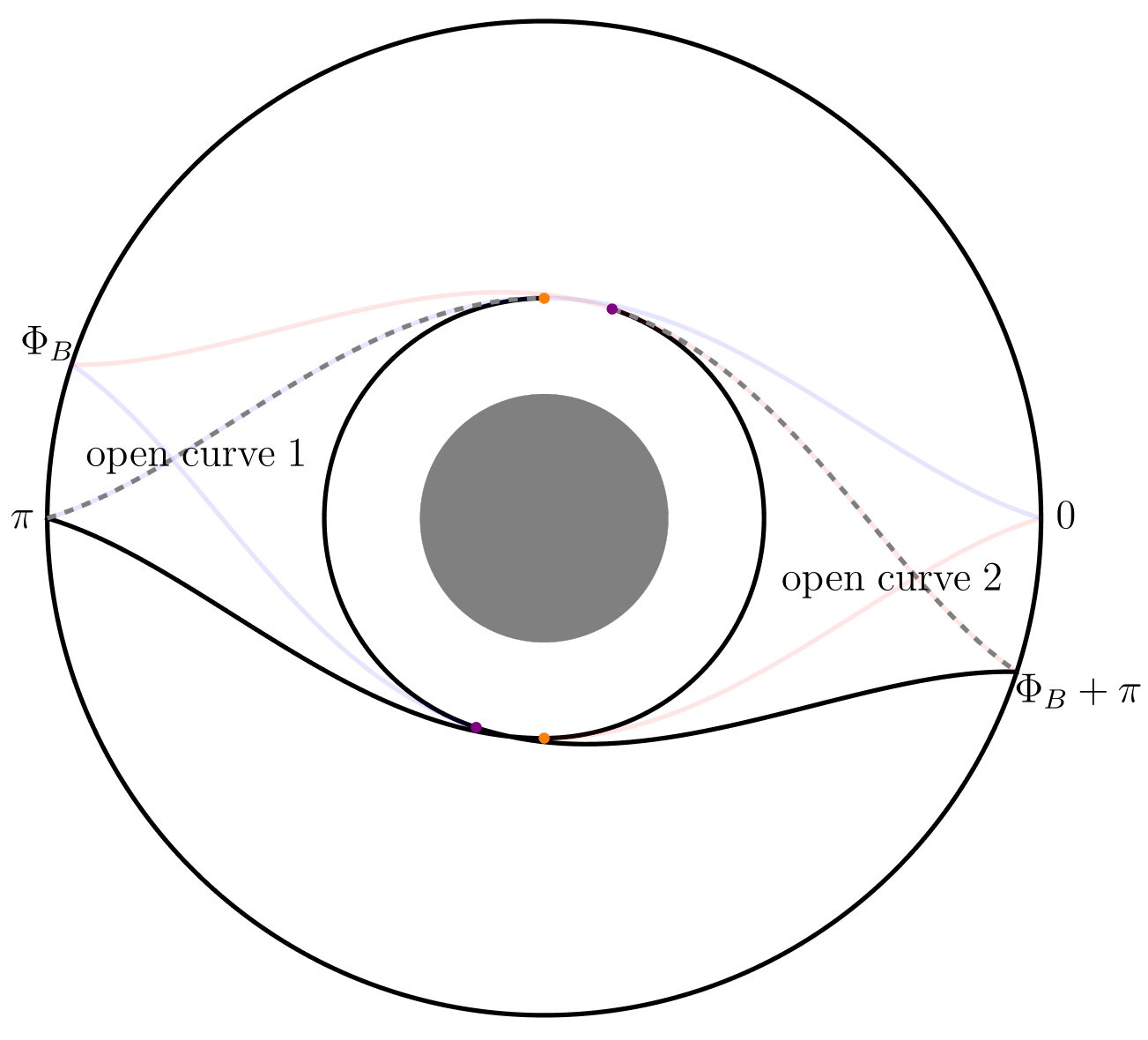}\\
  \vspace*{6.2mm}\hspace*{-1mm}
    \includegraphics[width=\linewidth]{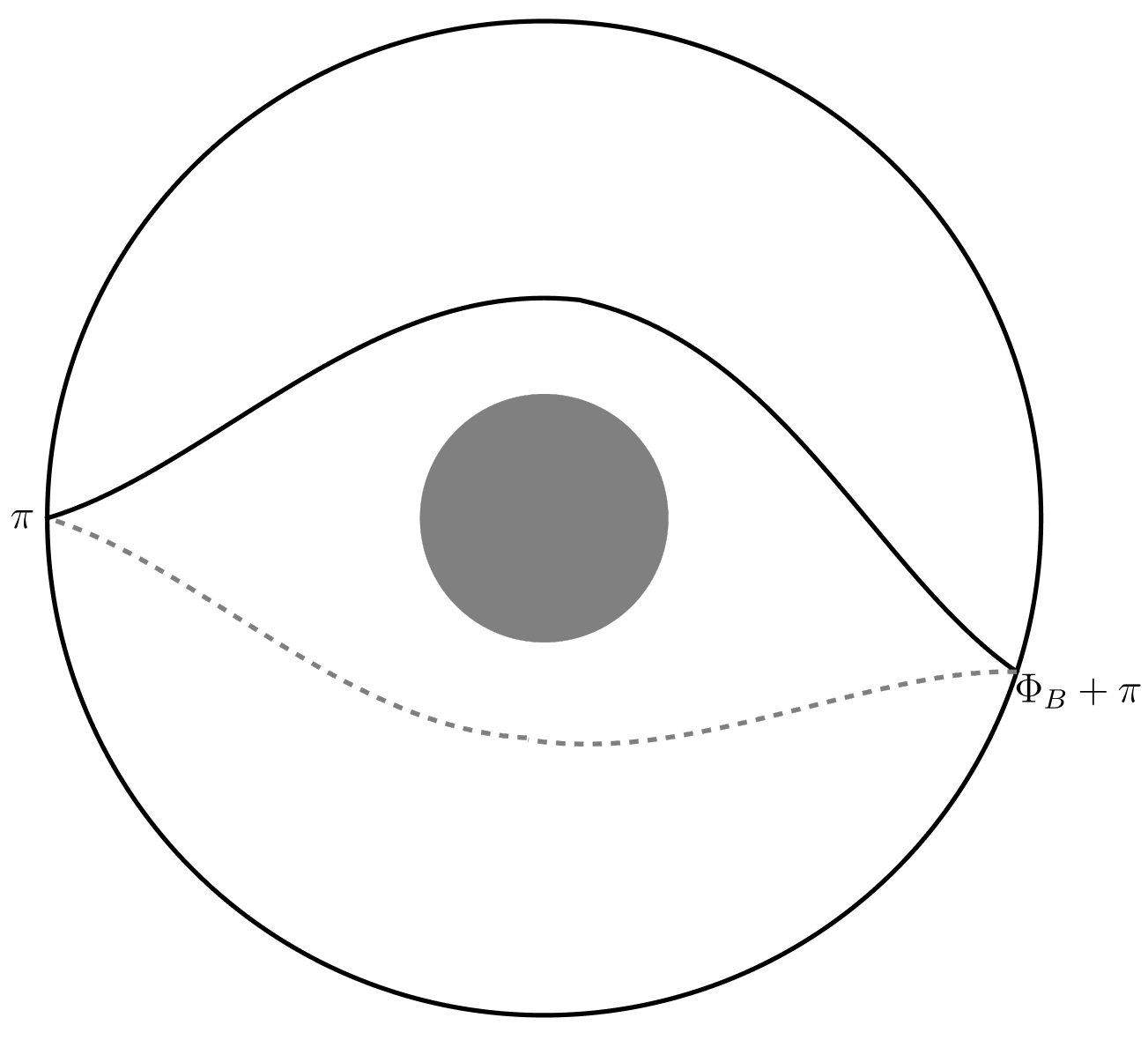}\\
  \vspace*{6.5mm}\hspace*{-3.4mm}  
  \includegraphics[width=.9\linewidth]{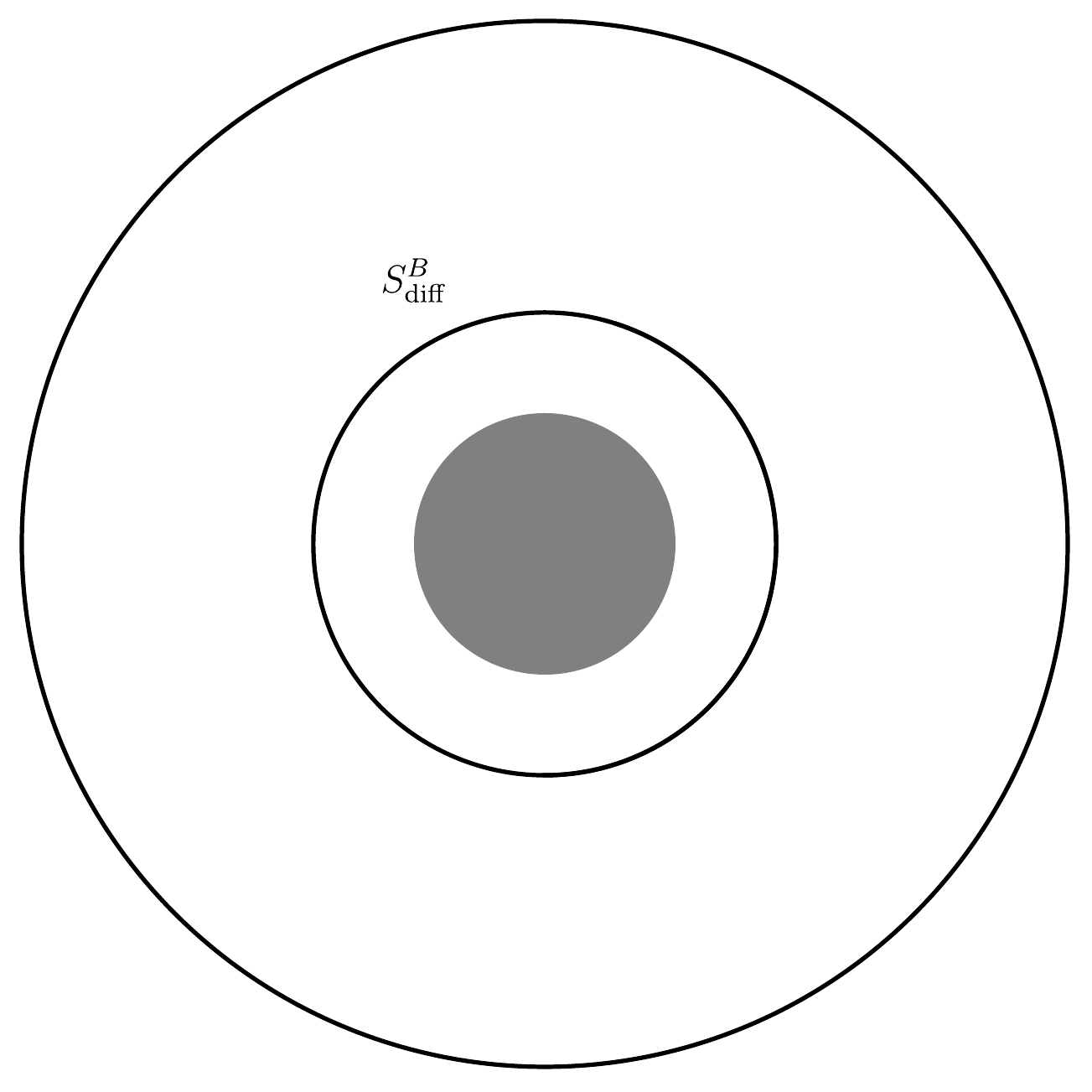}
  \par\smallskip
 \end{minipage}
 \caption{A phase transition, which changes the homology class of the noncontractible loop in $\Gamma$ from $(1, -1)$ to $(1,1)$. Prior to the transition, $\frac{1}{2}\sum_{\textrm{loop}}{\rm CMI}_{\rm edge}$ evaluates to $S_{\rm diff}^A$ (from wrapping the $(1,-1)$ cycle) plus an instance of (\ref{finalcontractible}) from the maximally long detour on the $B$-side. The phase transition adds a difference of \emph{cis}- and \emph{trans}-geodesics on both sides. After the transition, $\frac{1}{2}\sum_{\textrm{loop}}{\rm CMI}_{\rm edge}$ evaluates to an instance of (\ref{finalcontractible}) from the maximally long detour on the $A$-side plus $S_{\rm diff}^B$ (from wrapping the $(1,1)$ cycle). Positive contributions to the Crofton integral are shown in continuous black and negative contributions---in dashed black.}
 \label{fig:topchange}
\end{figure}

\paragraph{Detours in the continuum limit}
Let us send $m, n \to \infty$, holding $2\pi K/n \equiv \Phi$ finite so that the vertical detour in the loop of $\Gamma$ persists in the continuum. The two sums in (\ref{extraBterms}) become differential entropy-type integrals, which compute the sum of two open curves on the $B$-side of the geometry, up to boundary terms \cite{Czech:2014ppa}. The two open curves reside diametrically from one another because the sums involve conditional entropies of $B$-regions indexed by $k$ and ${k+(n-1)/2}$. The calculation is detailed in Appendix~\ref{app:continuumloop}.

After combining the correct boundary terms with the corner terms in (\ref{extraBterms}), we find the combination of lengths displayed by the black arcs in the right panel of Figure~\ref{Fig:geometric picture of open curves}; see equation~(\ref{finalcontractible}). Although the object reaches the boundary at two points, it is manifestly finite because each boundary point is reached by segments with opposite signs.

\paragraph{Homology-changing phase transition}
Consider $\Gamma$ with a unique $(1,-1)$ loop, which contains a maximally long detour. A detour is maximally long if the tip of the detour passes through the same face (call it $F$) as another stretch of the same loop; see the left panels in Figure~\ref{fig:topchange}. As explained in Section~\ref{sec:phasewraps}, a phase transition on $F$ will reroute the loop and change its winding class to $(1,1)$.

Figure~\ref{fig:topchange} shows how this phase transition affects sum~(\ref{sumsumcmi}) and integral~(\ref{continuumuv}). Prior to the transition, the quantity evaluates to $S_{\rm diff}^A$ (from the $(1,-1)$ loop) plus a longer version of Figure~\ref{Fig:geometric picture of open curves} (from the detour). That longer version contains an almost-complete curve around the black hole on the $B$-side, except for one small left-out and one double-counted sliver. The transition adds the difference of a \emph{cis}- and a \emph{trans}-geodesic on each side. On the $B$-side, this adds and cancels just the right ingredients to produce a complete copy of $S_{\rm diff}^B$. On the $A$-side, this produces the shape associated with a maximally long detour. This is the geometric way in which the $(1,-1) \to (1,1)$ topological transition operates.


\subsection{Contractible loops} 
Finally, we consider contractible loops. A minimal contractible loop consists of a single CC vertex surrounded by CC vertices; see the left panel of Figure~\ref{Fig:fundamentals}. If the central vertex $A_i^- B_j^-$ were in the TT phase, the sum over the four edges incident to it would be zero. Thus, the loop evaluates to the difference between the TT phase and CC phase candidates for $A_i^- B_j^-$:
\begin{align}
	\frac{1}{2} \sum_{\rm minimal\; loop} {\rm CMI}_{\rm edge} 
& = 
l^A(A_{i+(m-1)/2}^+) - l^A(A_i^-) + l^B(B_{j+(n-1)/2}^+) - l^B(B_j^-)
\nonumber \\
& = x_{i+(m-1)/2} + y_{j + (n-1)/2}
\label{eq:minimal}
\end{align}
In the second line, we used the complement gaps (\ref{def:cga}-\ref{def:cgb}). The bulk picture of this quantity is essentially the same as that shown in the middle row of Figure~\ref{fig:topchange}. Both transitions trade \emph{cis}- and \emph{trans}-geodesics anchored on endpoints of $A_i^\pm$ and $B_j^-$; the only difference is in the $\pm$ sign.

\begin{figure}[t]
 \centering
 \begin{minipage}[t]{0.3\textwidth}
  \centering
  \includegraphics[width=\linewidth]{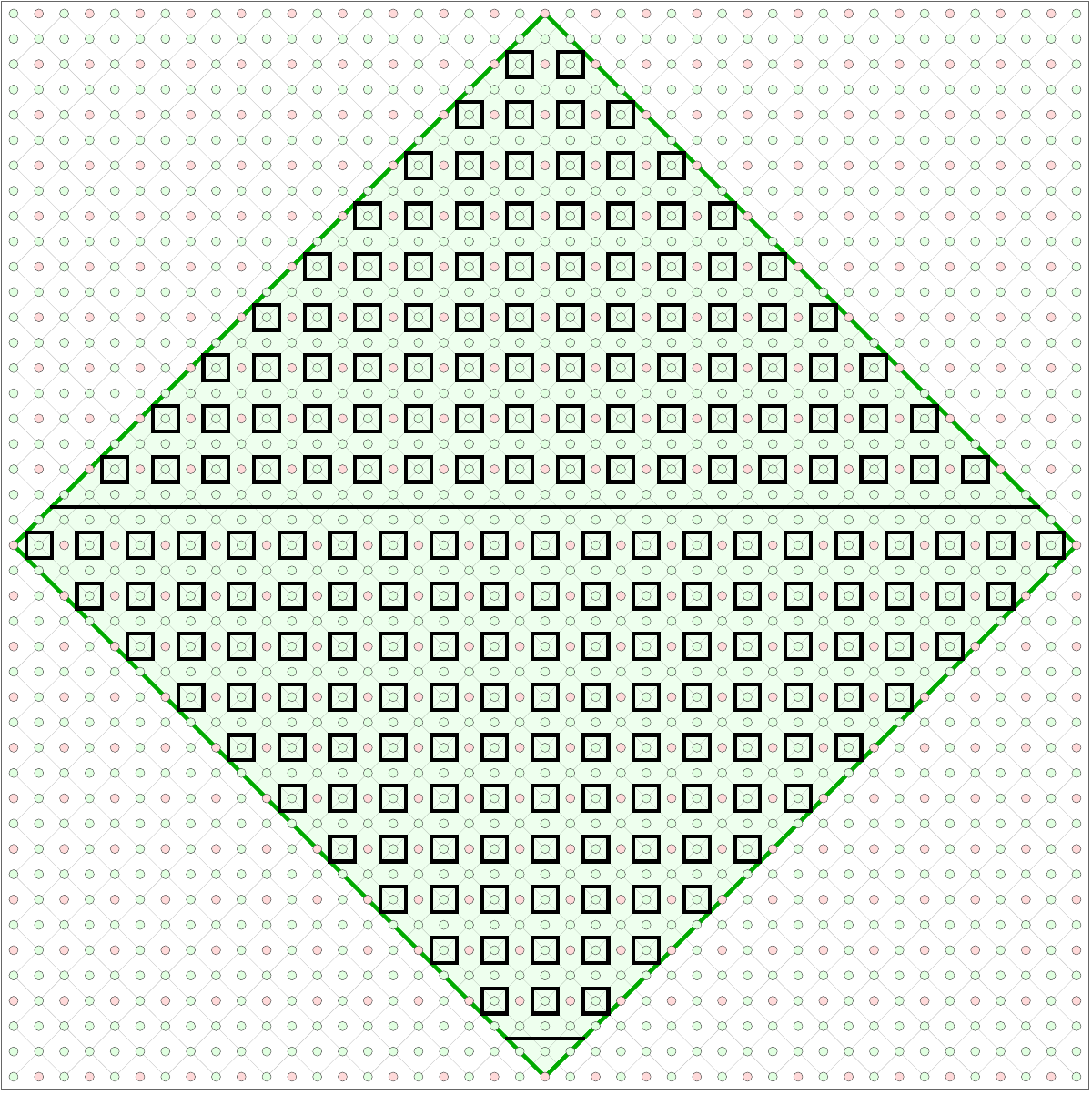}
 \end{minipage}\hfill
 \begin{minipage}[t]{0.3\textwidth}
  \centering
  \includegraphics[width=\linewidth]{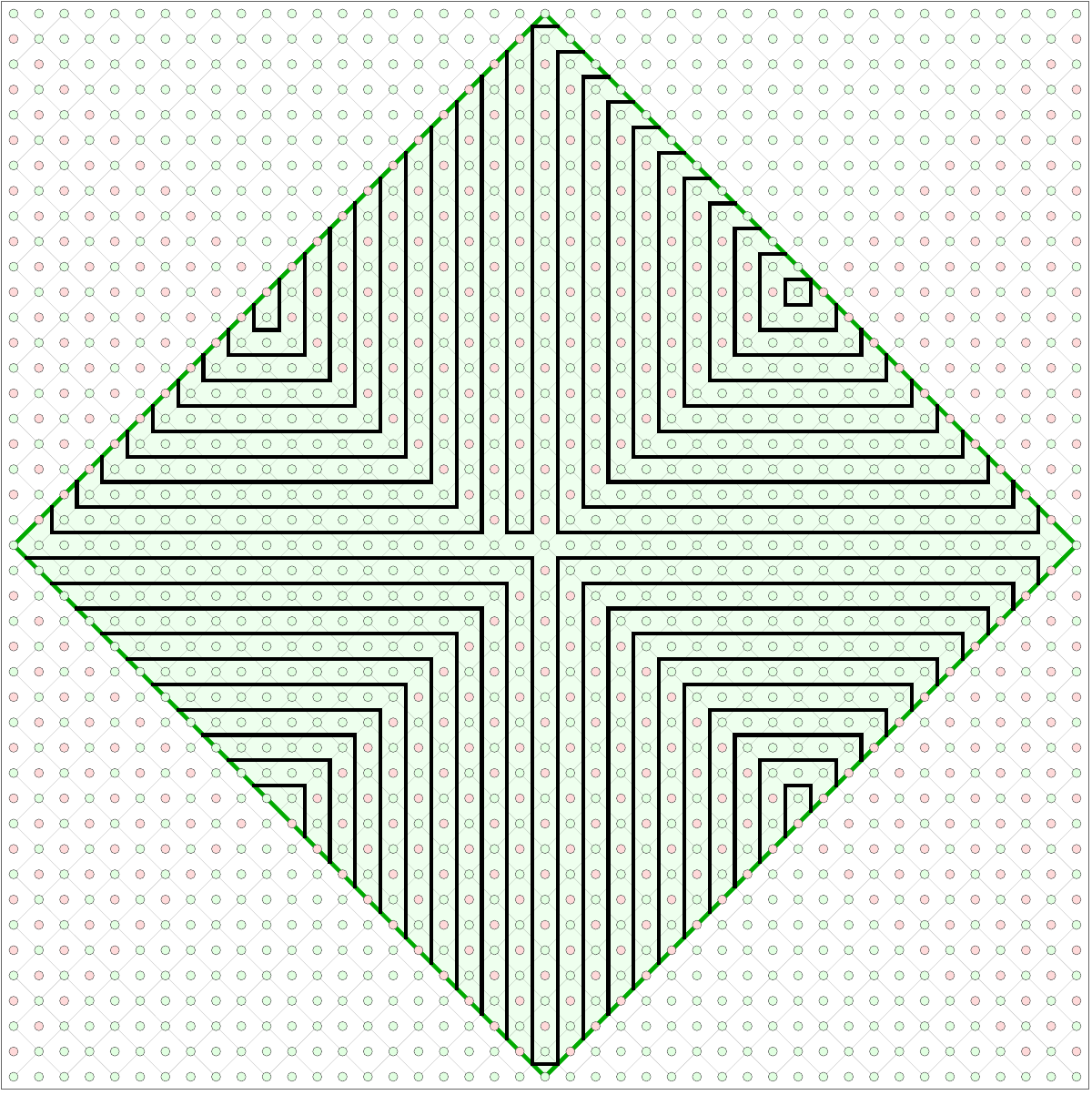}
 \end{minipage}\hfill
 \begin{minipage}[t]{0.3\textwidth}
  \centering
  \includegraphics[width=\linewidth]{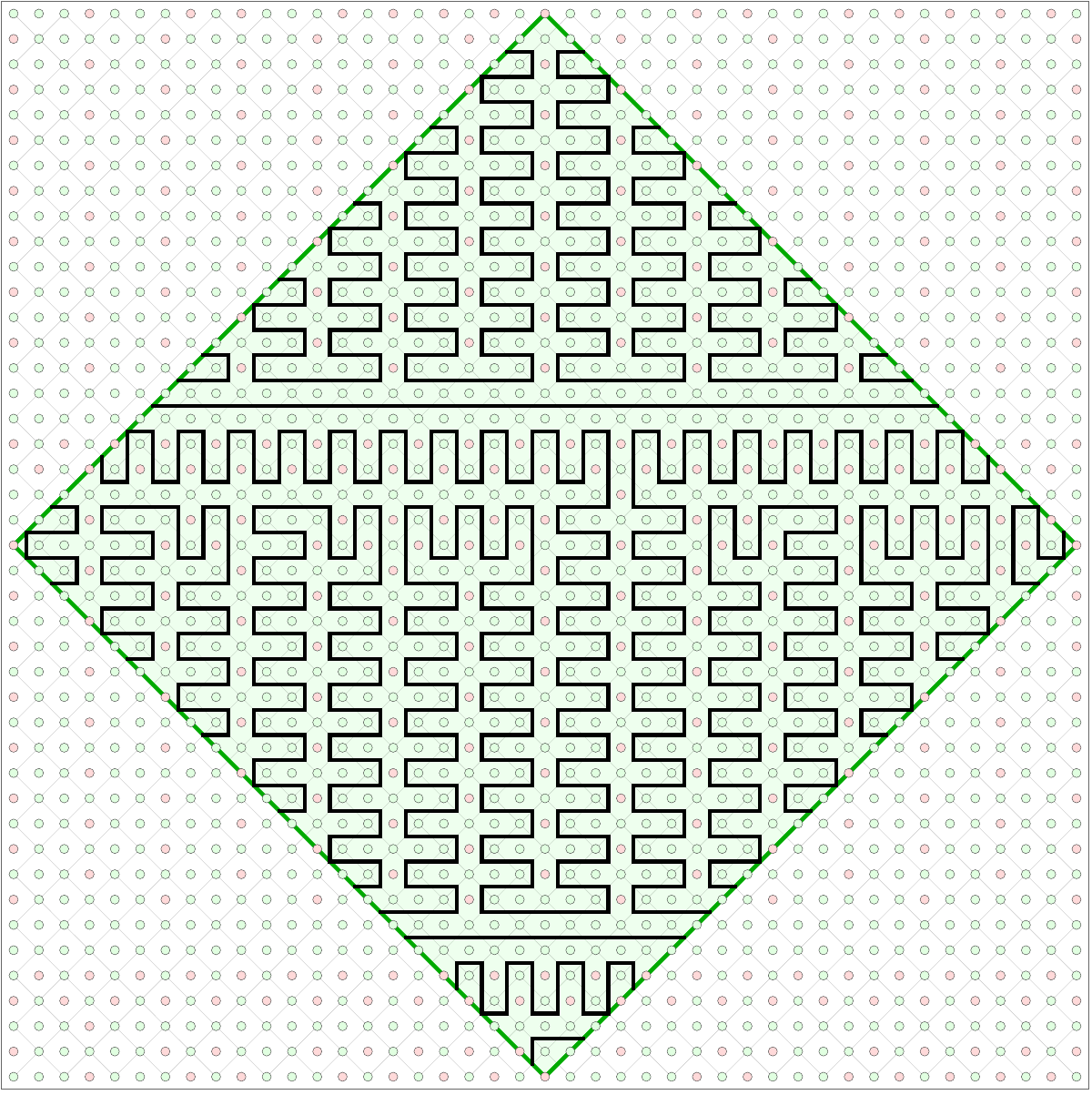}
 \end{minipage}
 \caption{Three examples of graph $\Gamma$, which densely packs the kinematic torus: A dense gas of minimal loops (left), two large families of concentric loops (middle), a single meandering loop (right). All these configurations can be realized in the non-rotating BTZ black hole.
 }
 \label{Fig:contractibleexamples}
\end{figure}

The contribution of a non-minimal contractible loop can be obtained by dressing (\ref{eq:minimal}) with detours. We leave the details as an exercise for the interested reader. Figure~\ref{Fig:contractibleexamples} displays some examples, which arise in the non-rotating BTZ black hole at $m=n=21$. A common feature of these illustrations is that graph $\Gamma$ is packed densely on the toric kinematic space. In such cases, the continuum limit of sum~(\ref{sumsumcmi}) is subtle. 


\section{Discussion}
\label{Discussion}
We concentrate on future directions and applications. A customary digest of results is included in Section~\ref{sec:overview}.

\paragraph{Kinematic spaces with other topologies} The initial impetus to construct the toric kinematic space came from the family of toric holographic entropy inequalities~(\ref{eq:toric}), which are naturally associated with square tilings of the torus \cite{Czech:2023xed}. The same Reference formulated another family of inequalities, which are associated in an analogous way with tilings of the real projective plane $\mathbb{RP}^2$:
\begin{equation}
	\frac{1}{2} \sum_{i,j=1}^{m} \left( S_{A_{i}^{(j)} B_{i+j-1}^{(m-j)}} +  S_{A_{i}^{(j)} B_{i+j}^{(m-j)}}  \right) 
	\geq \sum_{i,j=1}^{m} S_{A_{i}^{(j-1)} B_{i+j-1}^{(m-j)}} + S_{A_{1} \dots A_{m}}
\label{eq:rp2}
\end{equation}
This inequality pertains to pure states on $2m$ regions labeled $A_1$, $A_2\ldots A_m$ and $B_1$, $B_2\ldots B_m$, where $m$ has either parity and all subscripts are understood cyclically ($i \equiv i + m$). The notation~$A_{i}^{(j)}$ (and likewise for $B_{i}^{(j)}$) stands for
\begin{equation}
A_{i}^{(j)} = A_i A_{i+1} \ldots A_{i+j-1}
\end{equation}
so that $A_i^{((m\pm 1)/2)} = A_i^\pm$.

Displayed in a way analogous to Figure~\ref{Fig:torus for EWN}, inequality~(\ref{eq:rp2}) produces a tiling of the projective plane. The edges of the tiling are conditional mutual informations in precisely the same way as in equation~(\ref{cmiedge}). The continuum limit of the sums in (\ref{eq:rp2}) becomes the Riemann sum of an integral of a two-form, which is an infinitesimal instance of conditional mutual information. In short, inequalities~(\ref{eq:rp2}) define yet another type of kinematic space, with an altogether different topology.  

It is obviously interesting to study this species of kinematic space in equal detail. We also wonder whether other kinematic spaces---with different topologies and a different class of applicable states---might also exist. For example, while both (\ref{eq:toric}) and (\ref{eq:rp2}) apply to pure states on a union of $A_i$s and $B_j$s, might there exist kinematic spaces suited to studying higher genus ${\rm AdS}_{3}$ wormholes~\cite{Maxfield:2014kra}, multi-boundary wormholes~\cite{Balasubramanian:2014hda} or non-orientable geometries like the $\mathbb{RP}^{2}$ geon~\cite{Wei:2024kkp}? A promising start, still hard-wired for two-sided states, is a special inequality found in \cite{HernandezCuenca:2019wgh} whose associated tiling lives on the sphere with four cross-caps \cite{Czech:2023xed}. However, at the time of writing its parametric extension to a greater number of constituent regions (let alone a continuum limit) remains unknown. 

\paragraph{Topological properties of phase transitions} The one-sided Crofton form~(\ref{crofton}) generally includes both smooth contributions within each Ryu-Takayanagi phase and singular contributions at RT transitions~\cite{Asplund:2016koz}. The two-sided Crofton form considered here is different in this regard: it is only nonvanishing---and gets a delta-function singularity---on loci of phase transitions.

As we repeatedly emphasized in this manuscript, these loci of phase transitions are \emph{not phase boundaries} and do not circumscribe phase domains. This is because our kinematic space is not quite a manifold of subregions but of bidivisions. The loci of phase transitions indicate where the usual pairing of complementary phases breaks down. Because of this feature, phase transitions can trace topologically nontrivial curves on kinematic space. 

To our knowledge, this strategy for characterizing phase transitions is novel. It will be interesting to deploy it for a more complete characterization of phase structures of two-sided asymptotically AdS$_3$ black holes---a task this paper leaves unfinished because we have limited our attention to the CC/TT sector. Moreover, some phase patterns are entirely inconsistent with certain classes of geometries; we saw a rudimentary example of this (\ref{cond:nonrotational}), where a reflection- and rotation-symmetric black hole could not realize an otherwise consistent phase pattern. To what extent can one use topological properties of phase transitions to discriminate between classes of holographic geometries? 

The methodology developed in this paper can be applicable to other, nonholographic systems. Two prior instances known to us, which concern $\mathbb{Z}_2$ topological states of matter and occupied / unoccupied sites in percolation theory, were discussed in \cite{Shiozaki:2015Mobius, Morin-Duchesne:2022raf}.

\paragraph{The Crofton integral counts links between the two black hole exteriors}
The one-sided Crofton form~(\ref{crofton}) can be thought of as a density of geodesics; its integrals count intersections of geodesics with test curves \cite{Czech:2015qta}. In the cases we considered, the two-sided Crofton integral~(\ref{continuumLR}) has a more subtle interpretation. The two-form vanishes not only within each Ryu-Takayanagi phase, but also on phase transitions, which leave a vanishing mutual information between $A_i^\pm$ and $B_j^-$. Nonzero contributions come from those phase transitions, which create / destroy such mutual information. Thus, in lieu of counting geodesics \emph{per se}, integral~(\ref{continuumLR}) counts links between $A_i^\pm$ and $B_j^-$ in the form of connected entanglement wedges.

Focusing on the CC/TT sector, we identified the geometric meaning of this count in Section~\ref{sec:loopsdiffent}. As in the one-sided story of Reference~\cite{Czech:2015qta}, it involves the evaluation of differential entropy, albeit with novel twists. In the future, we hope to develop a similar, geometric understanding of integral (\ref{continuumLR}) in cases, which involve the connected (X) phase.

\paragraph{Modular Berry connection} Kinematic space v1.0 also serves as the parameter space for the modular Berry problem. In this application, one uses variations in modular instead of dynamical Hamiltonians to construct a holonomy analogous to the Berry phase \cite{Czech:2017zfq, Czech:2019vih}. It would be interesting to extend that interpretation to the toric kinematic space. At first sight, this may appear unlikely because the Berry problem requires adiabatic transformations yet our Crofton form is only nonvanishing on phase transitions. An instance that evades this obstacle is the connected (X) phase in the right-going parameterization~(\ref{continuumuu}). As noted in the main text, that two-form does not vanish in the X phase so it may be interpretable as a modular Berry curvature. We leave an exploration of this possibility to future work.

If a modular Berry interpretation applies to the toric kinematic space, it would be a new channel for studying modular Hamiltonians of disjoint regions---a subject with precious few explicit results~\cite{Casini:2009sr,Arias:2018tmw}. In nonholographic settings, modular Berry transport of disjoint regions was previously studied in \cite{Chen:2022nwf} in the vacuum of the 1+1-dimensional massless free fermion theory. For a nonholographic application of the toric kinematic space, the finite temperature modular Hamiltonians obtained in~\cite{Blanco:2019xwi} may be a promising starting point.

\paragraph{Geodesic operators} As discussed in \cite{Czech:2017zfq}, a test object which `feels' the modular Berry holonomy is a bulk geodesic operator \cite{Hijano:2015zsa}, which is holographically dual to OPE block operators \cite{Czech:2016xec}. Moreover, such geodesic operators obey the wave equation on kinematic space \cite{Czech:2016xec, deBoer:2015kda}. Should we expect that a family of doubly geodesic operators obey some wave equation on the torus endowed with some metric? For bulk operators smeared on geodesics in a single homotopy class, the answer is certainly no. But a sum of smearings over all geodesics with common endpoints may well give rise to a similar relationship.

\paragraph{An operational interpretation} Reference~\cite{Czech:2014tva} interpreted differential entropy as the cost of a constrained version of the state merging protocol \cite{Horodecki:2005vvo}---essentially a quantum version of streaming. Sum~(\ref{sumsumcmi}) and integral~(\ref{continuumuv}) would benefit from a similar, operational interpretation. Its contituents---conditional mutual informations---have well-known operational meanings, which involve state redistribution~\cite{Devetak:2008oqm} and approximate recovery~\cite{Fawzi:2015eym}. It would be interesting to assemble them into a meaningful larger protocol.

\paragraph{The holographic entropy cone}
Inequality~(\ref{continuumLR})---that is, bound~(\ref{continuumuv}) on the Crofton integral---is a facet of the holographic entropy cone on $N = \infty$ regions. The $m \to \infty$ limit of inequality~(\ref{eq:rp2}) also defines an $N=\infty$ facet. At present, constructing kinematic spaces of other topologies is the only viable way to generate other facets of the infinite-party cone.

Inequalities~(\ref{eq:toric}) and (\ref{eq:rp2}) were proven using so-called contraction maps \cite{Bao:2015bfa}, which use diagrammatic techniques that are strikingly similar to those in the present paper \cite{Czech:2023xed}. In particular, the key to the proof is a graph $\Gamma(x)$, which behaves in much the same way as the $\Gamma$ considered in Section~\ref{sec:topcycles}. Both Gammas consist of nonintersecting loops, at least one of which wraps a nontrivial cycle. Whereas here the wrapping of $\Gamma$ determines which exterior contains the differential entropy a closed curve, in \cite{Czech:2023xed} the wrapping of $\Gamma(x)$ decides whether a certain bulk region should be part of a candidate entanglement wedge of ${A_1 A_2 \ldots A_m}$ or ${B_1 B_2 \ldots B_n}$. Despite much thought, we have not found a direct link between these two constructions. Yet both of them encode the distinction between the $A$-side and the $B$-side of a two-sided black hole in homological terms on the kinematic torus. It would be interesting to explore this further, perhaps with an eye toward an operational interpretation of contraction maps.

\paragraph{A classical code}
Consider a two-sided asymptotically AdS$_3$ black hole with a long and wide throat, so our CC/TT sector analysis applies. Then any division of the asymptotic boundaries into odd numbers of parties comes with one topologically protected classical bit of information: whether graph $\Gamma$ wraps the $(1,-1)$ or the $(1,1)$ cycle on the kinematic torus. In fact, in the continuum limit, we may identify the `parties' with coordinate intervals $(f(\theta), f(\theta + d\theta))$ induced by a pair of diffeomorphisms $f_{A,B}: S^1 \to S^1$, one on each side. 

A similarity with the toric code \cite{Kitaev:1997wr} suggests a code interpretation. One may imagine encoding a classical bit of information on an inert two-sided black hole using two circle diffeomorphisms, interpreted as defining  infinitely many `parties' that control infinitesimal segments of the global state. As discussed in Section~\ref{sec:loopsdiffent}, how control over the global state is distributed among the parties implicitly defines a bulk curve. The curve always contains a closed loop on one side of the horizon; the choice of side can encode one classical bit. This bit is best protected if the loops of $\Gamma$ make no detours; in the bulk, this means no additional open curve segments. As discussed in Section~\ref{sec:noncontractible-diffent}, every open segment makes a topology-changing transition (a flip in the encoded bit) more likely. A thus encoded classical bit can be operated upon: the parties can use state merging \cite{Horodecki:2005vvo} to transfer to one another control over parts of the state, which modifies the bulk curve. 

\section*{Acknowledgments}
We thank Pawe{\l} Caputa, Yichen Feng, Guglielmo Grimaldi, Matthew Headrick, Ling-Yan Hung, Dimitrios Patramanis, Huajia Wang, Yixu Wang, Minjun Xie, Zixia Wei, Xianlai Wu and Nicolò Zenoni for helpful discussions. ChatGPT 6 Pro and ChatGPT 6.2 aided the preparation of Appendix~\ref{App:BTZ} and at the proofreading stage. Figure~\ref{Fig:tn} was taken from \cite{Czech:2015qta} with authors' permission. BCh would like to thank the organizers of the workshops `Non-perturbative Methods in QFT' (2025) by IAS Kyushu University, `Advanced School on Complexity, Integrability, and Quantum Chaos' (2025) by Faculty of Physics, University of Warsaw, `Thermal CFTs and Black Holes' (2026) at Kolymvari by University of Crete and `Quantum Information in Quantum Gravity' (2026) by Tsinghua University. BC and DZ thank the co-organizers and the institutions that supported the workshop Holographic Duality and Models of Quantum Computation (2024) held at Tsinghua Southeast Asia on Bali, Indonesia. BC further thanks the organizers of the workshops `Discussions on Quantum Spacetime' held at LMSI (Mumbai, India, 2025) and `Quantum Gravity, Chaos, and Observers for Black Holes and Cosmology' held at the Aspen Center for Physics (2026), as well as APCTP Pohang for hospitality. BC and RE thank the organizers of `Quantum Gravity, Holography and Quantum Information' (IIP–Natal, 2025). RE thanks the Institute of Cosmos Sciences of the University of Barcelona (ICCUB) for hospitality and the organizers of `Quantum Connections: Linking Information, Gravity, and Many-Body Physics' (Jeju, 2025), `Holo-Asia 2026' (Jeju), the Amsterdam String Summer Workshop 2026, and `Symmetries and Entanglement in Holography' (SIMIS, 2026). RE acknowledges support from a Shuimu Scholarship under the Shuimu Tsinghua Scholar Program. The work of BCh was supported by NSFC Grant NSFC12175238 whereas the work of BCz, RE and DZh was supported by NSFC Grants NSFC12042505 and NSFC12342501.

\appendix

\section{Examples of BTZ  kinematic spaces}
\label{App:BTZ}
This appendix uses exact formulas for geodesic lengths in the BTZ spacetime to test phase configurations of Ryu-Takayanagi surfaces. We showcase the various scenarios discussed in Section~\ref{sec:constraints}. 

The BTZ metric has the form \cite{Banados:1992wn}:
\begin{align}
    ds^{2} &= - (r^{2} - R^{2}) dt^{2} + \frac{dr^{2}}{r^{2} - R^{2} }  + r^{2} d\theta^{2}  \label{btzmetric}\\
    \theta \sim \theta &+ 2\pi \qquad R^{2} = 8G_{N}M_{\rm BTZ}  \qquad \beta = \frac{2\pi }{R} \nonumber
\end{align}
Unlike in the main text, we avoid clutter by setting the AdS radius to unity; this dresses all entropic quantities with explicit factors of $(4 G_N)^{-1}$. Quantity $R$ is the horizon radius while $M_{\rm BTZ}$ is the mass of the black hole. The formula for the geodesic distance is
\begin{equation}
    \cosh d = T_{1} T'_{1} + T_{2} T'_{2} - X_{1} X'_{1} - X_{2} X'_{2}
    \label{eq:genlength}
\end{equation}
in the embedding coordinates:
\begin{align}
    T_{1} &= \frac{1}{R} \sqrt{r^{2} - R^{2}} \sinh R t \nonumber \\
    T_{2} &= \frac{r}{R} \cosh R \theta  \\
    X_{1} &= \pm \frac{1}{R} \sqrt{r^{2} - R^{2}} \cosh R t \nonumber \\
    X_{2} &= \frac{r}{R} \sinh R \theta \nonumber
\end{align}
The sign distinguishes the two exteriors of the black hole, which in the main text are referred to as the $A$-side and the $B$-side.

We consider the Cauchy slice at $t=0$ and place all endpoints at a uniform radial cutoff $r=r_c \gg R$. From (\ref{eq:genlength}), a geodesic with endpoints at $\theta_{1, 2}$ has length:
\begin{align}
    l_{r_c}(\theta_{1},\theta_{2}) 
    = \arccosh \left[1+\frac{2r_c^2}{R^2}\sinh^{2}\frac{R(\theta_{2}-\theta_{1})}{2}\right] 
    \qquad & ~~\textrm{(same side)} 
    \label{llength}
    \\
    k_{r_c}(\theta_{1},\theta_{2}) 
    = \arccosh \left[-1+\frac{2r_c^2}{R^2}\cosh^{2}\frac{R(\theta_{2}-\theta_{1})}{2}\right]
    \qquad & ~~\textrm{(different sides)}
    \label{klength}
\end{align}
All quantities we consider are UV-finite, assembled from differences of quantities (\ref{llength}) and (\ref{klength}) from which the cutoff $r_c$ cancels out.  Therefore, we may as well remove the cutoff at this stage and work with renormalized lengths:
\begin{align}
    l(\theta_1,\theta_2)
    &\equiv\lim_{r_c\to\infty}\left[l_{r_c}(\theta_1,\theta_2)-2\log\frac{2r_c}{R}\right]
      =2\log\sinh\frac{R|\theta_2-\theta_1|}{2}, \label{BTZgeodesiclength}\\
    k(\theta_1,\theta_2)
    &\equiv\lim_{r_c\to\infty}\left[k_{r_c}(\theta_1,\theta_2)-2\log\frac{2r_c}{R}\right]
      =2\log\cosh\frac{R(\theta_2-\theta_1)}{2}.
\end{align}
Because the two black hole exteriors are related by a symmetry, here a single length function $l(\theta_1, \theta_2)$ works as $l^A$ and $l^B$.

We are interested in boundary regions $(u_A,v_A)_A \cup (u_B,v_B)_B$, that is unions of single intervals from opposite sides. We take their angular endpoint coordinates to satisfy $u_A<v_A<u_A+2\pi$ and $u_B<v_B<u_B+2\pi$. The five possible phases of their Ryu-Takayanagi surfaces are described in Section~\ref{sec:phases}. Using that nomenclature, we find for the candidate entropies:
\begin{align}
(4G_N)  S_{CC} &=  l(u_{A},v_{A})+l(u_{B},v_{B}) \notag \\
                    &= 2 \log \sinh \frac{R (v_A-u_A)}{2} + 2 \log \sinh \frac{R (v_B-u_B)}{2 } \displaybreak[1]\\
(4G_N)  S_{TT} &= l(v_{A},u_{A}+2\pi) + l(v_{B},u_{B}+2\pi) \notag \\
                    &= 2 \log \sinh \frac{R (u_A-v_A + 2\pi)}{2} + 2 \log \sinh \frac{R (u_B-v_B + 2 \pi)}{2 }\displaybreak[1]\\
(4G_N)  S_{CT} &= l(u_{A},v_{A}) + l(v_{B},u_{B}+2\pi)+2\pi R \notag \\
                    &= 2 \log \sinh \frac{R (v_A-u_A)}{2} + 2 \log \sinh \frac{R (u_B-v_B+2 \pi)}{2 } + 2 \pi R \displaybreak[1]\\
(4G_N)  S_{TC} &= l(v_{A},u_{A}+2\pi) + l(u_{B},v_{B})+2\pi R \notag \\
                    &= 2 \log \sinh \frac{R (u_A-v_A + 2 \pi )}{2} + 2 \log \sinh \frac{R (v_B-u_B )}{2 } + 2 \pi R \displaybreak[1]\\
(4G_N)  S_{X} &= \min_{\nu\in \{0, \pm 1 \} }\big(k(u_A,u_B-2\pi\nu)+k(v_A,v_B-2\pi\nu)\big) \notag \\
                    &= \min_{\nu \in \{0, \pm 1 \} } \left(  2 \log \cosh \frac{R (u_A-u_B + 2 \pi \nu )}{2} + 2 \log \cosh \frac{R (v_A-v_B + 2 \pi \nu)}{2 }  \right).
\end{align}
In the X phase, the two cross-boundary geodesics must share the same $\nu$. 

\paragraph{Notation and conventions}
We express the angular sizes of regions $A_i$ and $B_j$ as fractions of the full circle $a_i$ and $b_j$; that is $\sum_i a_i = \sum_j b_j = 1$. In this notation, the decision between the CC and the TT phase is determined by whether the sum of the fractional sizes of the constituent intervals is smaller or greater than unity.

Our examples are set on the discrete kinematic torus with $(m,n) = (5,3)$. We take the horizon radius $R = 1/2$ and assume that the left endpoints of $A_1$ and $B_1$ are perfectly aligned ($u^A_1 = u^B_1 = 0$). The indices of $A_i$ and $B_j$ increase homotopically; see Figure~\ref{Fig:3dbh}. In all examples we have verified that the CT, TC and X phases are subdominant. 

\subsection*{BTZ examples of isolated phase transitions and additivity obstructions}
\label{app:btz-moves}
We illustrate the phase changes shown in Figure~\ref{Fig:fundamentals}, then showcase how they may be obstructed by the additivity constraints from Section~\ref{sec:nac}. We also give one example with multiple noncontractible loops.


\paragraph{An isolated phase transition on a vertex}
Take
\[
(a_1,\dots,a_5)=(0.25,\,0.10,\,0.07,\,0.20-t,\,0.38+t),\qquad
(b_1,b_2,b_3)=(0.30,\, 0.34,\,0.36),
\]
with $0\le t\le 0.02$.  We have
\[
a_5+a_1+b_3=0.99+t
\]
so at $t=0.01$ vertex $A_5 A_1 B_3$ undergoes the transition CC\,$\to$\,TT. All other vertices and faces remain unchanged over $0\le t\le 0.02$. The four faces incident to $A_5A_1B_3$ satisfy the conditions of Lemma~\ref{lemma3}. This example realizes an isolated vertex move from the left panel of Figure~\ref{Fig:fundamentals}. Below we display graphs $\Gamma$ before and after the transition:
\begin{figure}[H]
\centering
\includegraphics[width=0.49\linewidth]{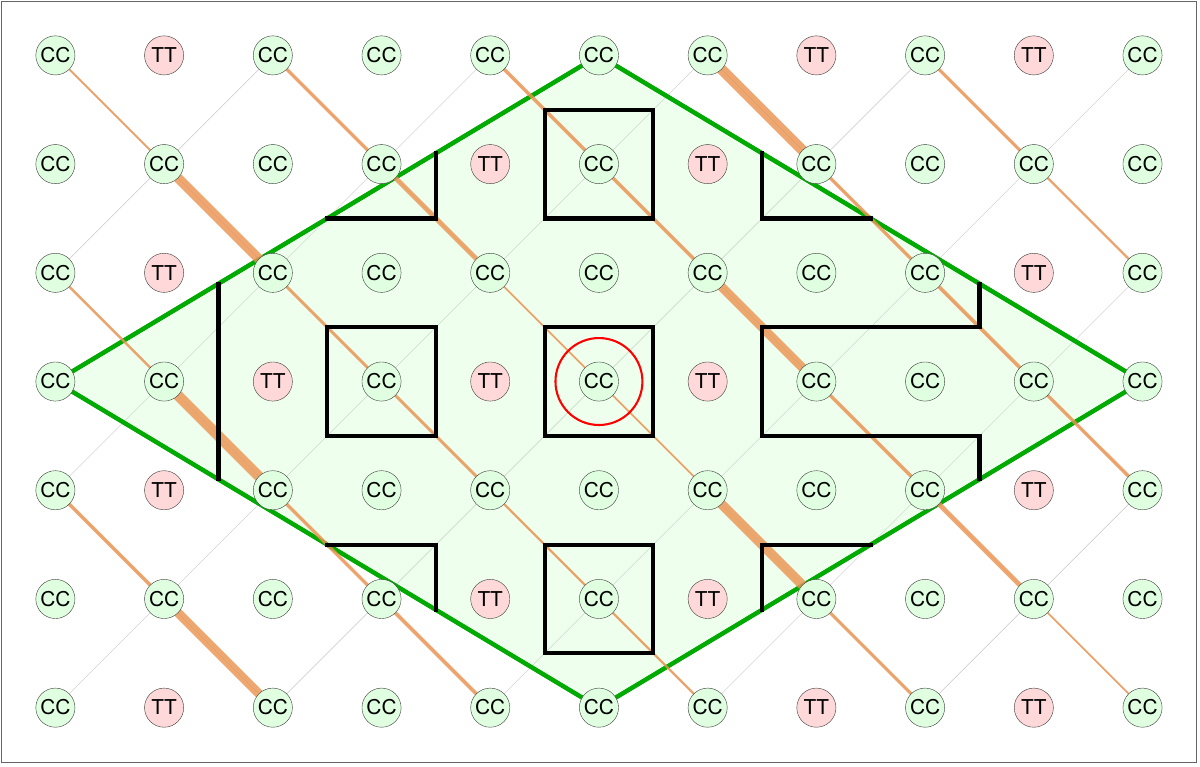}\hfill
\includegraphics[width=0.49\linewidth]{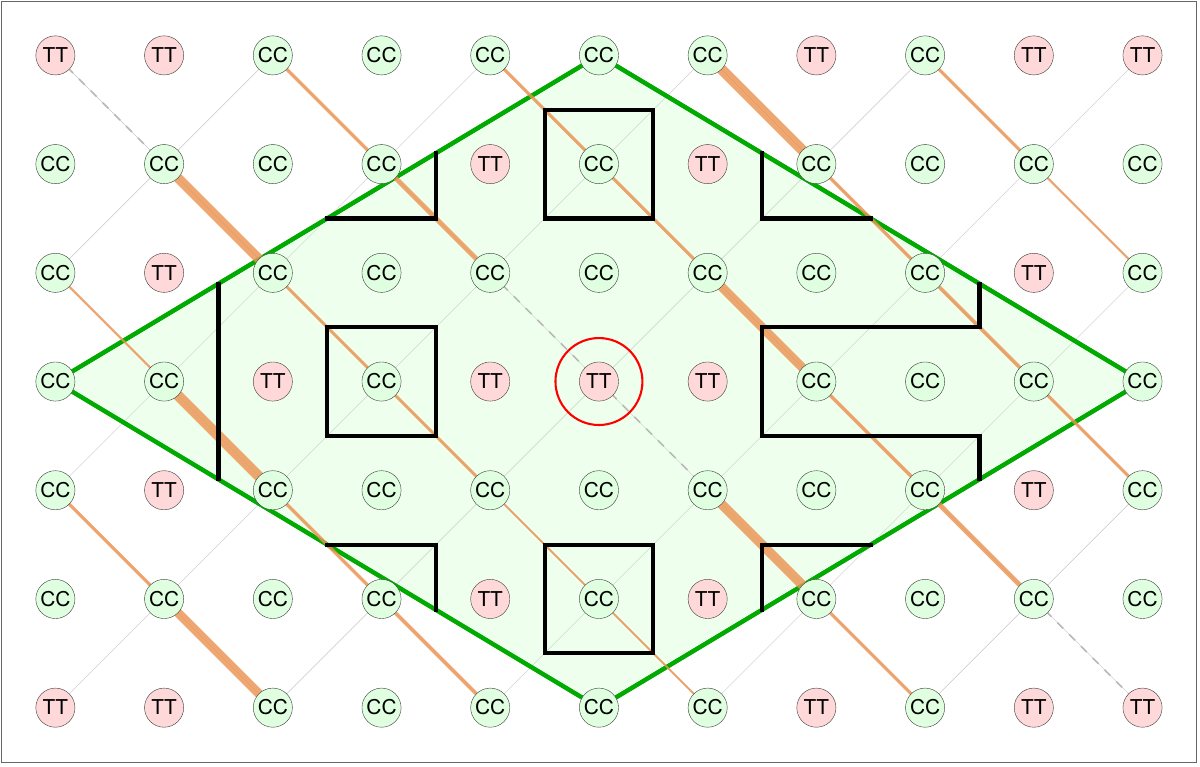}
\caption{Graphs $\Gamma$ before (left) and after (right) the red-circled vertex changes phase from CC to TT. All other phases remain unchanged. Edge thickness represents the magnitude of the underlying conditional mutual information.}
\label{Fig:allowvertex}
\end{figure}

\paragraph{An isolated phase transition on a face}
Take
\[
(a_1,\dots,a_5)=(0.21,\,0.15,\,0.11,\,0.19,\,0.34),\qquad
(b_1,b_2,b_3)=(0.33-t,\,0.38,\,0.29+t),
\]
with $0\le t\le 0.02$.  We have $a_5+a_1+a_2+b_3=0.99+t$
so at $t=0.01$ face $A_5 A_1 A_2 B_3$ undergoes the transition CC\,$\to$\,TT. All other vertices and faces remain unchanged over $0\le t\le 0.02$. The four vertices incident to $A_5A_1A_2 B_3$ satisfy the conditions of Lemma~\ref{lemma3}. This example realizes an isolated face move from the right panel of Figure~\ref{Fig:fundamentals}. Below we display graphs $\Gamma$ before and after the transition:
\begin{figure}[H]
\centering
\includegraphics[width=0.49\linewidth]{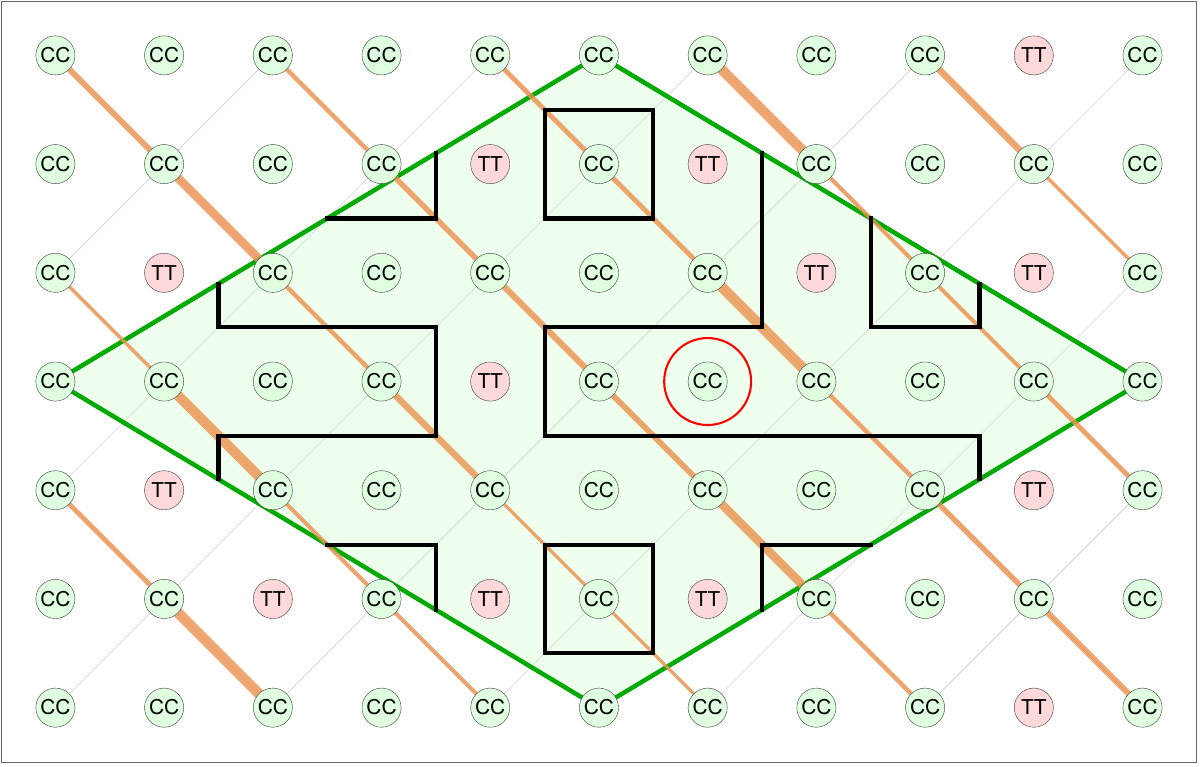}\hfill
\includegraphics[width=0.49\linewidth]{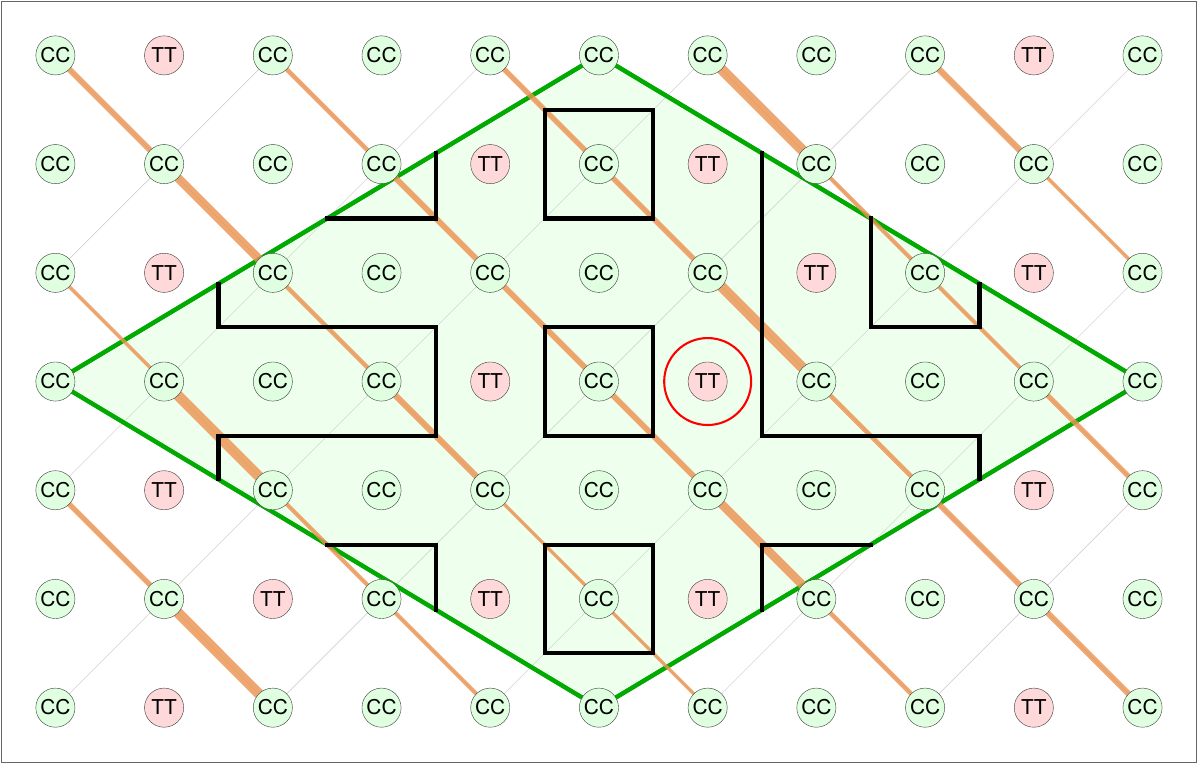}
\caption{Graphs $\Gamma$ before (left) and after (right) the red-circled face changes phase from CC to TT. All other phases remain unchanged. Edge thickness represents the magnitude of the underlying conditional mutual information.}
\label{Fig:allowface}
\end{figure}

\paragraph{Phase transitions obstructed by additivity}
Take
\[
(a_1,\dots,a_5)=(0.10,\,0.20,\,0.32,\,0.18,\,0.20),\qquad
(b_1,b_2,b_3)=(0.32,\,0.43,\,0.25).
\]
Vertex $A_3A_4B_1$ satisfies the entanglement wedge nesting preconditions from Lemma~\ref{lemma3}: $A_2 A_3 A_4 B_1$ and $A_3 A_4 A_5 B_1$ are in the TT phase whereas $A_5 A_1 A_2 B_2$ and $A_5 A_1 A_2 B_3$ are in the CC phase. Nevertheless, an isolated phase transition on $A_3A_4B_1$ is not possible due to Case~(3) obstruction on $A_3 A_4 B_2$, $A_1A_2 A_3B_1$ and $A_1A_2 A_3B_2$; see equation~(\ref{vfrectanglev}) and Figure~\ref{Fig:obstructvertex}:
\begin{figure}[H]
\centering
\includegraphics[width=0.49\linewidth]{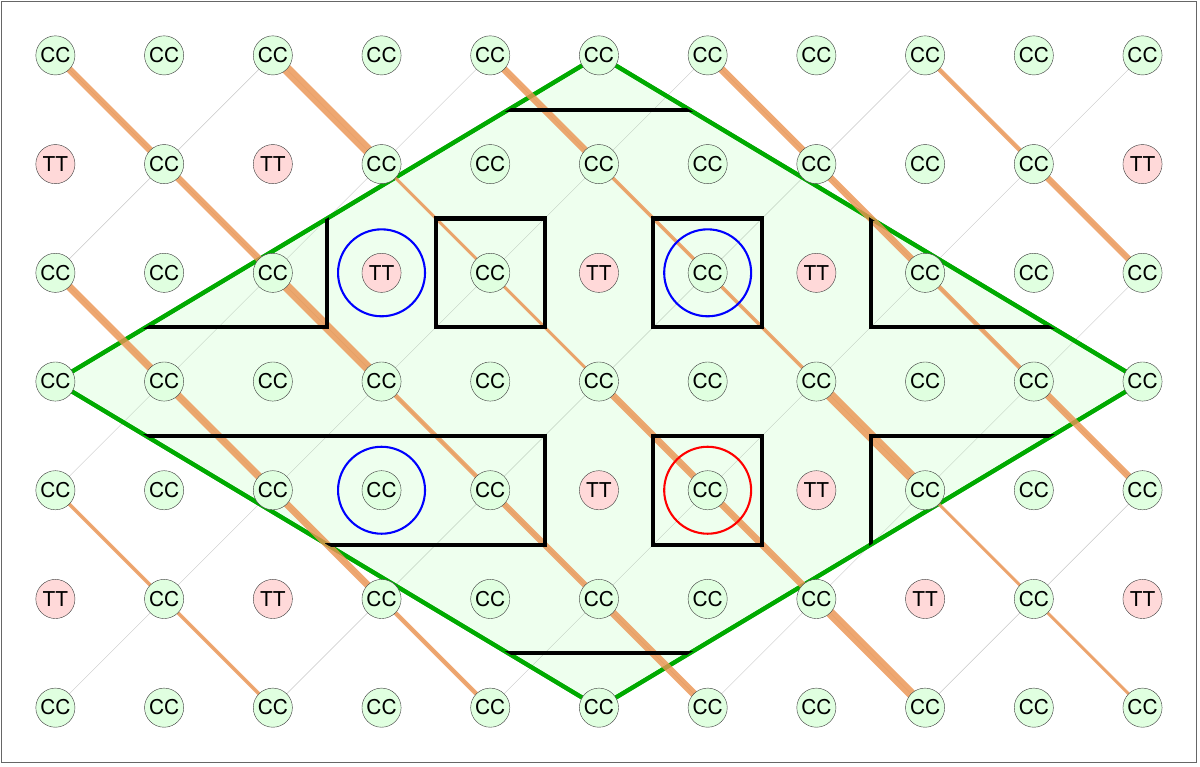}
\caption{The red-circled vertex is prevented from a phase transition by a Case~(3) obstruction (equation~\ref{vfrectanglev}) from the blue-circled vertices.}
\label{Fig:obstructvertex}
\end{figure}

\noindent
For an example of an obstructed transition on a face, take Figure~\ref{Fig:obstructface}. This is realized by angular widths:
\begin{equation}
(a_1,\dots,a_5)=(0.10,\,0.25,\,0.20,\,0.30,\,0.15),\qquad
(b_1,b_2,b_3)=(0.29,\,0.41,\,0.30).
\label{faceobstructrealization}
\end{equation} 

\paragraph{Three parallel $(1,-1)$ loops}
Take equal partitions on both boundaries:
\[
(a_1,\ldots,a_5)
=
\left(
\frac15,\frac15,\frac15,\frac15,\frac15
\right),
\qquad
(b_1,b_2,b_3)
=
\left(
\frac13,\frac13,\frac13
\right).
\]
All vertices and faces are in the CC phase.  It therefore produces three parallel noncontractible components, each with unoriented winding class $(1,-1)$; see Figure~\ref{Fig:btz-loop-examples}:
\begin{figure}[H]
\centering
\includegraphics[width=0.49\linewidth]{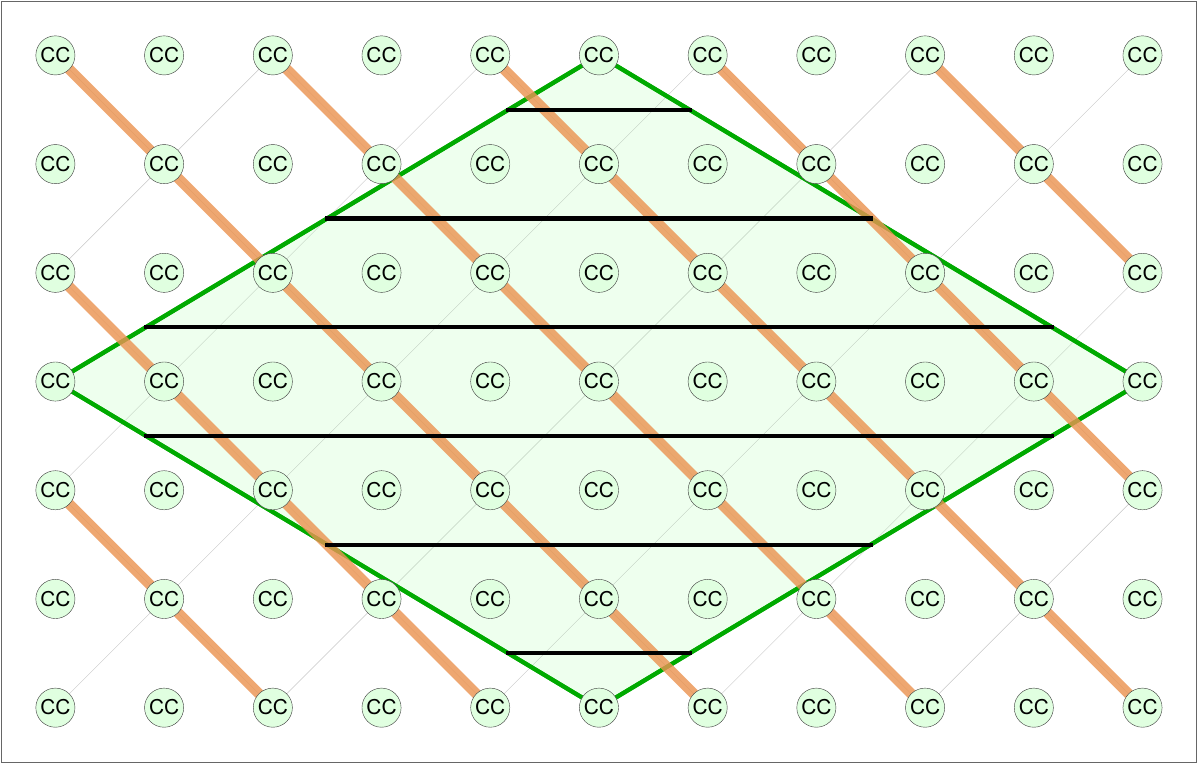}
\caption{A BTZ configuration whose graph $\Gamma$ consists of three parallel $(1,-1)$ loops.}
\label{Fig:btz-loop-examples}
\end{figure}

\begin{figure}[H]
\centering
\includegraphics[width=0.49\linewidth]{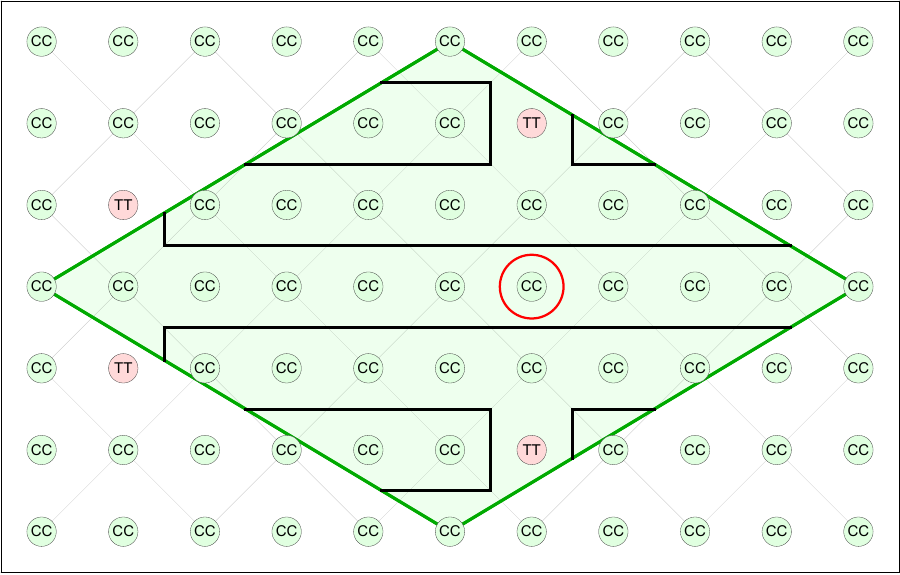}\hfill
\includegraphics[width=0.49\linewidth]{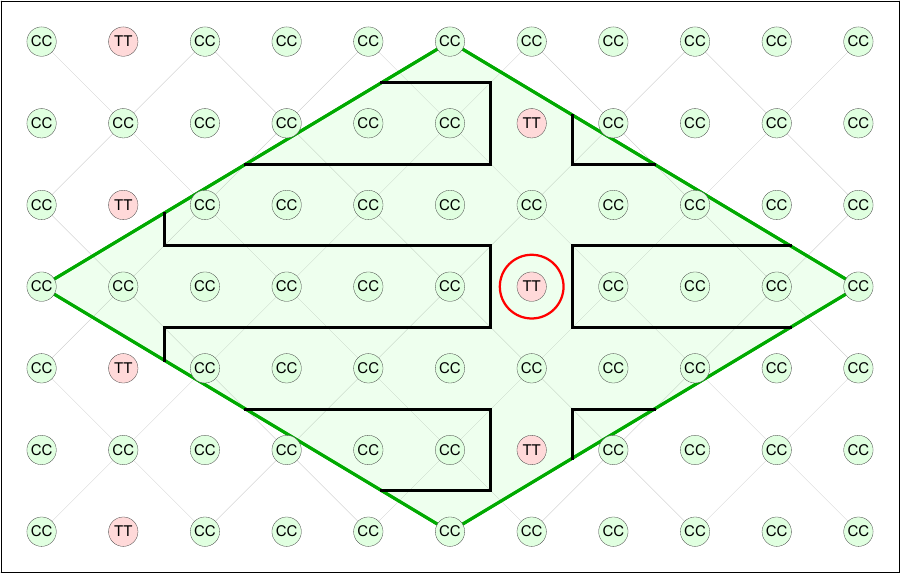}
\caption{A phase transition on a face, which changes the winding of the noncontractible loop.}
\label{Fig:windingchange}
\end{figure}

\paragraph{A face flip that switches the noncontractible loop} Finally, consider
\[
(a_1,\dots,a_5)=(0.20,\,0.30,\,0.10,\,0.20,\,0.20),\qquad
(b_1,b_2,b_3)=(0.35,\,0.35-t,\,0.30+t).
\]
The configurations at $t = \pm 0.01$ are shown in Figure~\ref{Fig:windingchange}. They differ in only one face flip (at $A_5A_1A_2B_3$), which reroutes the noncontractible $\Gamma$-loop from $(1,-1)$ winding to $(1,1)$. As discussed in Section~\ref{sec:phasewraps}, both configurations contain a single noncontractible loop.

\section{Geometric realization of prescribed complement gaps}
\label{app:physical-realizability}
This Appendix constructs a 2+1-dimensional asymptotically AdS$_3$ two-sided black hole spacetime with time reversal symmetry whose asymptotic boundaries are partitioned into $m$ regions $A_i$ and $n$ regions $B_j$ and realize a prescribed phase pattern. The phase pattern comprises only CC and TT phases and is assumed consistent with the entanglement wedge and additivity constraints, which were discussed in Sections~\ref{sec:phases_vertices} and \ref{sec:nac}.

Here, we specify the phase pattern by a set of complement gaps $x_i$ and $y_j$
\begin{align}
x_i& =l^A\Big(A_i^+ \Big) - l^A\Big(\overline{A_i^+} \Big)
= l^A\big(A_i^+\big) - l^A\big(A_{i+(m+1)/2}^-\big)
\label{def:cga-app} \\
y_j& =l^B\Big(B_j^+ \Big) - l^B\Big(\overline{B_j^+} \Big)
= l^B\big(B_j^+\big) - l^B\big(B_{j+(n+1)/2}^-\big)
\label{def:cgb-app}
\end{align}
which satisfy conditions~(\ref{eq:realizability-admissible-gaps}). In the construction below, we shall rescale the $x_i$ and $y_j$ but preserve the signs of all combinations $x_i \pm y_j$, which determine the phases. 

The construction was developed with the aid of ChatGPT 6 Pro and ChatGPT 6.2 in November and December 2026. The following text was written by us, the human authors.

\paragraph{Hot BTZ realizes a single side} A key fact is that the high temperature BTZ black hole can realize every consistent set of complement gaps on one side. With this observation, the task reduces to gluing the $A$-side and the $B$-side BTZ exteriors in a way that satisfies the null energy condition (NEC) and does not contaminate the phase pattern with CT, TC and X phases. 

Let $S_x = \sum_i x_i$ and $S_y = \sum_j y_j$. Take two BTZ exteriors~(\ref{btzmetric}) with prospective horizon radii $R_A = \lambda S_x / 2\pi$ and $R_B = \lambda S_y / 2\pi$. Here $\lambda$ is a common numerical factor, which will be set to a large but finite value later. Partition the asymptotic boundaries on each side into consecutive regions $A_i$ and $B_j$ whose angular widths satisfy
\begin{equation}
a_i = \frac{x_i + x_{i + (m+1)/2}}{2 S_x} 
\qquad {\rm and} \qquad 
b_j = \frac{y_j + y_{j + (n+1)/2}}{2 S_y} 
\label{setslengths}
\end{equation}
As in Appendix~\ref{App:BTZ}, these sizes are fractions of the circumference of the asymptotic circles and add up to $\sum_i a_i = \sum_j b_j = 1$. All quantities~(\ref{setslengths}) are positive by (\ref{eq:realizability-admissible-gaps}). By expanding equation~(\ref{BTZgeodesiclength}) in the large BTZ radius limit 
\begin{equation}
    l(a) = 2\log\sinh\frac{R_A\cdot 2\pi a}{2} 
    ~~\longrightarrow~~ 
    \lambda S_x a - 2 \log 2 + \mathcal{O}(e^{-\lambda S_x a}),
    \label{eq:linearscaling}
\end{equation}
we find the complement gaps
\begin{equation}
\tilde{x}_i = 
l\Big(\sum\nolimits_{k=0}^{(m-1)/2} a_{i+k}\Big) 
- l\Big(\sum\nolimits_{k=(m+1)/2}^{m-1} a_{i+k}\Big)
    ~~\longrightarrow~~ 
\lambda x_i + \mathcal{O}(e^{-\lambda S_x \min_i a_i})
\label{eq:choicecomplements}
\end{equation}
and likewise for $\tilde{y}_j \to \lambda y_j$. For sufficiently large $\lambda$, we get the same phase pattern as that prescribed by the original $x_i$ and $y_j$.

\paragraph{Smooth gluing} We replace the near-horizon region of each exterior (which has $L_{\rm AdS} = 1$) by a common BTZ core with curvature radius $L_0>1$ and horizon radius $R_0$, which is chosen from the interval
\begin{equation}
\lambda \min\big\{\max_i |x_i|,\, \max_j |y_j|\big\} < 2 \pi R_0 < 2\pi \min\{R_A, R_B\} = \lambda \min\{S_x, S_y\}.
\label{eq:horizonchoice}
\end{equation}
We require that the margins on both sides scale with $\lambda$. The interval in (\ref{eq:horizonchoice}) is nonempty because
\begin{equation}
\pm x_i = \pm S_x \sum\nolimits_{k=0}^{(m-1)/2} a_{i+k}
\mp S_x \sum\nolimits_{k=(m+1)/2}^{m-1} a_{i+k} \leq S_x \sum\nolimits_{k=0}^{m-1} a_{i+k} = S_x
\end{equation}
so $\max_i |x_i| < S_x$ and $\max_j |y_j| < S_y$.

The geometry we seek is:
\begin{equation}
 ds^2=-F_A(r)dt^2+\frac{dr^2}{F_A(r)}+r^2d\theta^2
 \qquad {\rm with}~~\theta\equiv\theta+2\pi,
 \label{eq:metric}
\end{equation}
with an identical-looking expression on the $B$-side. The function $F_A(r)$ is a smoothed version of:
\begin{equation}
 \tilde{F}_A(r)=
 \begin{cases}
 (r^2-R_0^2)/L_0^2 & {\rm for}~~R_0\leq r\leq r_{\mathrm{j}A}\\
 \phantom{(}r^2-R_A^2 & {\rm for}~~r\geq r_{\mathrm{j}A}.
 \end{cases}
 \label{eq:sew}
\end{equation}
Continuity sets the value of the junction radius:
\begin{equation}
 r_{\mathrm{j}A}^2=R_A^2+\frac{R_A^2-R_0^2}{L_0^2-1}
 \label{eq:junction}
\end{equation}
It is possible to smoothen $\tilde{F}_A(r)$ in an arbitrarily narrow neighborhood of the junction $r_{\mathrm{j}A}$ in such a way that the resulting function $F_A(r)$ is everywhere convex \emph{as a function of $r^2$}. Since $F_A(r)$ and $F_B(r)$ reproduce a common BTZ metric near $r=R_0$, the standard Kruskal extension smoothly joins both exteriors and defines smooth common interiors.

Note that $r_{\mathrm{j}A}$ approaches $R_A$ as $L_0$ increases. Thus, with $L_0$ sufficiently large, metric~(\ref{eq:metric}) retains an arbitrarily deep portion of the original one-sided exteriors. This ensures that the \emph{cis}- and \emph{trans}-geodesics considered in (\ref{eq:choicecomplements}) are unaffected by the gluing and that no new geodesics compete with them for dominance.

\paragraph{Null energy condition} Using Einstein's equations with cosmological constant $\Lambda = -1$, we find $\rho + p_r = 0$ and:
\begin{equation}
8\pi G_N(\rho+p_\theta)=\frac{1}{2}\left(\frac{d^2 F_A(r)}{dr^2}-\frac{1}{r}\frac{d F_A(r)}{dr}\right)
 =2r^2 \frac{d^2 F_A}{d(r^2)^2}
\end{equation}
Thus, the null energy condition follows so long as $F_A(r)$ is everywhere convex as a function of $r^2$.

\paragraph{Exclusion of unwanted phases} Using the definition of the complement gaps~(\ref{eq:choicecomplements}), the better of the CC/TT candidates and the better of the CT/TC candidate surfaces have combined lengths:
\begin{align}
S_{{\rm CC/TT}} & = {\rm const.} - |\!\pm \tilde{x}_i - \tilde{y}_j|/2 \\
S_{{\rm CT/TC}} & = {\rm const.} - |\!\mp \tilde{x}_i - \tilde{y}_j|/2 + 2 \pi R_0
\end{align} 
The signs depend on whether we are describing an $A^+ B^-$ or an $A^- B^-$-type region; viz. equations~(\ref{ffrectanglexy}) and (\ref{vvrectangle}). The difference between them is positive:
\begin{align}
S_{{\rm CT/TC}} - S_{{\rm CC/TT}} 
& = 2\pi R_0 + \frac{|\!\pm \tilde{x}_i - \tilde{y}_j| - |\!\mp \tilde{x}_i - \tilde{y}_j|}{2} \nonumber \\
& \geq 2\pi R_0 - \min\{ |\tilde{x}_i|,\, |\tilde{y}_j|\} > 0 
\end{align}
The last inequality follows from the limit~(\ref{eq:choicecomplements}) and from (\ref{eq:horizonchoice}).

To exclude the connected phase, we compare the lengths of the connected geodesics to the renormalized lengths~(\ref{eq:linearscaling}). This is sufficient because the large-$r$ divergences are the same in the single-sided and horizon-crossing geodesics. Choose any $R_0 < \tilde{R} < \min\{ r_{\mathrm{j}A},\, r_{\mathrm{j}B}\}$ outside the smoothing range of $\tilde{F}_{A,B}(r)$. The shortest distance between the surfaces $r = \tilde{R}$ on the $A$- and $B$-sides is:
\begin{equation}
2 L_0 \int_{R_0}^{\tilde{R}} \frac{dr}{\sqrt{r^2 - R_0^2}} =  2L_0 \cosh^{-1} (\tilde{R} / R_0)
\end{equation}
Every horizon-crossing candidate Ryu-Takayanagi surface for regions $A_i^\pm B_j^-$ incurs this cost twice. On the other hand, the renormalized lengths~(\ref{eq:linearscaling}) are independent of $L_0$. Thus, a sufficiently large curvature radius in the connecting tube ensures that connected geodesics remain subdominant.

\section{Continuum limit of loops of \texorpdfstring{$\Gamma$}{Γ}}
\label{app:continuumloop}

In Section~\ref{sec:noncontractible-diffent}, we studied the contribution of noncontractible loops to the integral in~(\ref{continuumuv}). We found that noncontractible loops without detours have a simple and compelling continuum limit. For a loop with wrapping numbers $(1,1)$ or $(1,-1)$, no detours means that it crosses either exactly $2m$ faces in the horizontal direction or $2n$ faces in the vertical direction. Such loops evaluate to $ S_{\rm diff}^A $ or $ S_{\rm diff}^B$; viz. equation~(\ref{pqcontinuumsimple}). In this formula, the differential entropies compute circumferences of the envelopes of RT surfaces of regions $A_i^+$ and $B_j^+$.

\paragraph{Noncontractible loops with detours}
We found that detours give rise to additional terms, which in the simplest case are given by equation~(\ref{extraBterms}). In this appendix, we study the continuum limit of these terms and explain how and why they produce the object shown in Figure~\ref{Fig:geometric picture of open curves}.

We first convert the sums in (\ref{extraBterms}) into integrals. To keep the notation simple, we convert the discrete indices into continuum variables using the uniformizing coordinates $\phi_{L, R}^B = 2\pi k / n$, which were introduced in Section~\ref{sec:continuum}. Treating the sums in (\ref{extraBterms}) as Riemann sums, we find:
\begin{equation}
\begin{aligned}
\lim_{n,\,\Delta K \to \infty} \!\!\!\sum_{k=K_0}^{K_0+\Delta K} S\big(B_{k+(n-1)/2}\, |\, B_{k}^-\big)
&\!=\!\! \int_{\phi_R^B(i)}^{\phi_R^B(f)}
d\phi_{R}^B\,\frac{\partial S(\phi_{L}^B,\phi_{R}^B)}{\partial \phi_{R}^B} \Big|_{\phi_{L}^B = \phi_{R}^B - \pi}
\\
&\equiv
I_R^B\big(\phi_R^B(i), \phi_R^B(f)\big)
\end{aligned}
\label{rightintegral}
\end{equation}
\begin{equation}
\begin{aligned}
\lim_{n,\,\Delta K \to \infty} \!\!\!\sum_{k=K_0}^{K_0+\Delta K} S\big(B_k\, |\, B_{k+1}^-\big)
&\!= - \int_{\phi_L^B(i)}^{\phi_L^B(f)}
d\phi_{L}^B\,\frac{\partial S(\phi_{L}^B,\phi_{R}^B)}{\partial \phi_{L}^B} \Big|_{\phi_{R}^B = \phi_{L}^B + \pi}
\\
&\equiv
I_L^B\big(\phi_L^B(i), \phi_L^B(f)\big)
\end{aligned}
\label{leftintegral}
\end{equation} 
On the right hand side, we converted the discrete ranges of the sums to their continuous counterparts: 
\begin{align}
\phi_R^B(i) = 2 \pi K_0 / n + \pi \qquad & \qquad \phi_R^B(f) = 2 \pi (K_0 + \Delta K ) / n + \pi
\nonumber \\
\phi_L^B(i) = 2 \pi K_0 / n \phantom{ + \pi \,\,\,}\qquad & \qquad \phi_L^B(f) = 2 \pi (K_0 + \Delta K) / n 
\end{align}
Up to total derivatives, integrals~(\ref{rightintegral}-\ref{leftintegral}) compute the length of the same bulk open curve. It is the common envelope of the RT surfaces of boundary intervals $(\phi^B, \phi^B + \pi)$ for $\phi_L^B(i) \leq \phi^B \leq \phi_L^B(f)$. The other two terms in the sum of (\ref{extraBterms}) compute the length of the other open curve.

Reference~\cite{Czech:2014ppa} showed that the correct boundary terms are:
\begin{align}
I_R^B\big(\phi_R^B(i), \phi_R^B(f)\big) 
\!= & -\!  \big(\textrm{distance from $\phi_R^B(i)$ on boundary to initial endpoint of curve}\big)
\nonumber \\
& +  \big(\textrm{length of open curve}\big) 
\label{leftintegralrewrite} \\
& +  \big(\textrm{distance from final endpoint of curve to $\phi_R^B(f)$ on boundary}\big)
\nonumber
\end{align}
\begin{align}
I_L^B\big(\phi_L^B(i), \phi_L^B(f)\big) 
& =  \big(\textrm{distance from $\phi_L^B(i)$ on boundary to initial endpoint of curve}\big)
\nonumber \\
& +  \big(\textrm{length of open curve}\big) 
\label{rightintegralrewrite} \\
& -  \big(\textrm{distance from final endpoint of curve to $\phi_L^B(f)$ on boundary}\big)
\nonumber
\end{align}
We remind the reader that the bulk curve in question is by construction tangent to the RT surface of CFT region $(\phi_L^B(i), \phi_R^B(i))$ at its initial point, and to the one for $(\phi_L^B(f), \phi_R^B(f))$ at its final point. The distances in equations~(\ref{leftintegralrewrite}) and (\ref{rightintegralrewrite}) are lengths of segments of those RT geodesics. 

To write down the continuum limit of (\ref{extraBterms}), we let $\Phi \equiv 2 \pi K/n$, which is assumed fixed as $n$ is sent to infinity. Substituting (\ref{rightintegral}-\ref{leftintegral}) and including the corner terms, we obtain:
\begin{align}
\frac{1}{2}\, \Big(
I_R^B\big(\pi, \Phi+\pi) + I_L^B\big(0, \Phi) + I_R^B\big(0, \Phi) \,& + I_L^B\big(\pi, \Phi+\pi) 
   \nonumber \\
+ S(\Phi, \Phi+\pi) - S(\Phi+\pi, \Phi+2\pi) \,& + S(\pi, 2\pi) - S(0, \pi)
\Big) 
\end{align}
Quantities $S(\cdot, \cdot)$ are entanglement entropies in the \emph{cis}-phase, i.e. lengths of geodesics, which subtend the relevant intervals. We now plug in (\ref{leftintegralrewrite}) and (\ref{rightintegralrewrite}) and cancel out overlapping segments of RT surfaces with opposite signs. The final answer is:
\begin{align}
& + \big(\textrm{length of open curve \#1}\big)
\label{finalcontractible} \\
& + \big(\textrm{distance from final endpoint of curve \#1 to $\Phi + \pi$ on boundary}\big)
\nonumber \\
& - \big(\textrm{distance from $\Phi + \pi$ on boundary to final endpoint of curve \#2}\big)
\nonumber \\
& + \big(\textrm{length of open curve \#2}\big) 
\nonumber \\
& + \big(\textrm{distance from initial endpoint of curve \#2 to $\pi$ on boundary}\big)
\nonumber \\
& - \big(\textrm{distance from $\pi$ on boundary to initial endpoint of curve \#1}\big)
\nonumber
\end{align}
Here open curves \#1 and \#2 are envelopes of boundary intervals $(\phi, \phi+\pi)$, which range over $0 \leq \phi \leq \Phi$ for curve \#1 and over $\pi \leq \phi \leq \pi + \Phi$ for curve \#2.

Expression~(\ref{finalcontractible}) represents the combination of lengths, which is shown in Figure~\ref{Fig:geometric picture of open curves}.

\bibliographystyle{JHEP}
\bibliography{ref}

@article{Maldacena:1997re,
    author = "Maldacena, Juan Martin",
    title = "{The Large $N$ limit of superconformal field theories and supergravity}",
    eprint = "hep-th/9711200",
    archivePrefix = "arXiv",
    reportNumber = "HUTP-97-A097, HUTP-98-A097",
    doi = "10.4310/ATMP.1998.v2.n2.a1",
    journal = "Adv. Theor. Math. Phys.",
    volume = "2",
    pages = "231--252",
    year = "1998"
}

@article{Witten:1998qj,
    author = "Witten, Edward",
    title = "{Anti de Sitter space and holography}",
    eprint = "hep-th/9802150",
    archivePrefix = "arXiv",
    reportNumber = "IASSNS-HEP-98-15",
    doi = "10.4310/ATMP.1998.v2.n2.a2",
    journal = "Adv. Theor. Math. Phys.",
    volume = "2",
    pages = "253--291",
    year = "1998"
}

@article{Ryu:2006bv,
    author = "Ryu, Shinsei and Takayanagi, Tadashi",
    title = "{Holographic derivation of entanglement entropy from AdS/CFT}",
    eprint = "hep-th/0603001",
    archivePrefix = "arXiv",
    reportNumber = "NSF-KITP-06-11, NSF-KITP-06-11",
    doi = "10.1103/PhysRevLett.96.181602",
    journal = "Phys. Rev. Lett.",
    volume = "96",
    pages = "181602",
    year = "2006"
}

@article{Ryu:2006ef,
    author = "Ryu, Shinsei and Takayanagi, Tadashi",
    title = "{Aspects of holographic entanglement entropy}",
    eprint = "hep-th/0605073",
    archivePrefix = "arXiv",
    reportNumber = "NSF-KITP-06-31, KUNS-2021, NSF-KITP-06-31, KUNS-2021",
    doi = "10.1088/1126-6708/2006/08/045",
    journal = "JHEP",
    volume = "08",
    pages = "045",
    year = "2006"
}

@article{Hubeny:2007xt,
    author = "Hubeny, Veronika E. and Rangamani, Mukund and Takayanagi, Tadashi",
    title = "{A covariant holographic entanglement entropy proposal}",
    eprint = "0705.0016",
    archivePrefix = "arXiv",
    primaryClass = "hep-th",
    reportNumber = "DCPT-07-13, KUNS-2069",
    doi = "10.1088/1126-6708/2007/07/062",
    journal = "JHEP",
    volume = "07",
    pages = "062",
    year = "2007"
}

@article{Swingle:2009bg,
    author = "Swingle, Brian",
    title = "{Entanglement renormalization and holography}",
    eprint = "0905.1317",
    archivePrefix = "arXiv",
    primaryClass = "cond-mat.str-el",
    doi = "10.1103/PhysRevD.86.065007",
    journal = "Phys. Rev. D",
    volume = "86",
    pages = "065007",
    year = "2012"
}

@article{Czech:2012bh,
    author = "Czech, Bartlomiej and Karczmarek, Joanna L. and Nogueira, Fernando and Van Raamsdonk, Mark",
    title = "{The gravity dual of a density matrix}",
    eprint = "1204.1330",
    archivePrefix = "arXiv",
    primaryClass = "hep-th",
    doi = "10.1088/0264-9381/29/15/155009",
    journal = "Class. Quant. Grav.",
    volume = "29",
    pages = "155009",
    year = "2012"
}

@article{Swingle:2012wq,
    author = "Swingle, Brian",
    title = "{Constructing holographic spacetimes using entanglement renormalization}",
    eprint = "1209.3304",
    archivePrefix = "arXiv",
    primaryClass = "hep-th",
    month = "9",
    year = "2012"
}

@article{VanRaamsdonk:2010pw,
    author = "Van Raamsdonk, Mark",
    title = "{Building up spacetime with quantum entanglement}",
    eprint = "1005.3035",
    archivePrefix = "arXiv",
    primaryClass = "hep-th",
    doi = "10.1142/S0218271810018529",
    journal = "Gen. Rel. Grav.",
    volume = "42",
    pages = "2323--2329",
    year = "2010"
}

@article{Vidal:2006sxo,
    author = "Vidal, Guifre",
    title = "{Entanglement renormalization}",
    eprint = "cond-mat/0512165",
    archivePrefix = "arXiv",
    doi = "10.1103/PhysRevLett.99.220405",
    journal = "Phys. Rev. Lett.",
    volume = "99",
    number = "22",
    pages = "220405",
    year = "2007"
}

@article{Vidal:2008zz,
    author = "Vidal, G.",
    title = "{Class of quantum many-body states that can be efficiently simulated}",
    eprint = "quant-ph/0610099",
    archivePrefix = "arXiv",
    doi = "10.1103/PhysRevLett.101.110501",
    journal = "Phys. Rev. Lett.",
    volume = "101",
    pages = "110501",
    year = "2008"
}

@article{Engelhardt:2014gca,
    author = "Engelhardt, Netta and Wall, Aron C.",
    title = "{Quantum extremal surfaces: Holographic entanglement entropy beyond the classical regime}",
    eprint = "1408.3203",
    archivePrefix = "arXiv",
    primaryClass = "hep-th",
    doi = "10.1007/JHEP01(2015)073",
    journal = "JHEP",
    volume = "01",
    pages = "073",
    year = "2015"
}

@article{Almheiri:2014lwa,
    author = "Almheiri, Ahmed and Dong, Xi and Harlow, Daniel",
    title = "{Bulk locality and quantum error correction in AdS/CFT}",
    eprint = "1411.7041",
    archivePrefix = "arXiv",
    primaryClass = "hep-th",
    reportNumber = "SU-ITP-14-30, SU-ITP-14/30",
    doi = "10.1007/JHEP04(2015)163",
    journal = "JHEP",
    volume = "04",
    pages = "163",
    year = "2015"
}

@article{Dong:2016eik,
    author = "Dong, Xi and Harlow, Daniel and Wall, Aron C.",
    title = "{Reconstruction of bulk operators within the entanglement wedge in gauge-gravity duality}",
    eprint = "1601.05416",
    archivePrefix = "arXiv",
    primaryClass = "hep-th",
    reportNumber = "NSF-KITP-16-005, NSF-KITP-16-005",
    doi = "10.1103/PhysRevLett.117.021601",
    journal = "Phys. Rev. Lett.",
    volume = "117",
    number = "2",
    pages = "021601",
    year = "2016"
}

@article{Pastawski:2015qua,
    author = "Pastawski, Fernando and Yoshida, Beni and Harlow, Daniel and Preskill, John",
    title = "{Holographic quantum error-correcting codes: Toy models for the bulk/boundary correspondence}",
    eprint = "1503.06237",
    archivePrefix = "arXiv",
    primaryClass = "hep-th",
    doi = "10.1007/JHEP06(2015)149",
    journal = "JHEP",
    volume = "06",
    pages = "149",
    year = "2015"
}

@article{Hayden:2016cfa,
    author = "Hayden, Patrick and Nezami, Sepehr and Qi, Xiao-Liang and Thomas, Nathaniel and Walter, Michael and Yang, Zhao",
    title = "{Holographic duality from random tensor networks}",
    eprint = "1601.01694",
    archivePrefix = "arXiv",
    primaryClass = "hep-th",
    doi = "10.1007/JHEP11(2016)009",
    journal = "JHEP",
    volume = "11",
    pages = "009",
    year = "2016"
}

@article{Faulkner:2013ana,
    author = "Faulkner, Thomas and Lewkowycz, Aitor and Maldacena, Juan",
    title = "{Quantum corrections to holographic entanglement entropy}",
    eprint = "1307.2892",
    archivePrefix = "arXiv",
    primaryClass = "hep-th",
    doi = "10.1007/JHEP11(2013)074",
    journal = "JHEP",
    volume = "11",
    pages = "074",
    year = "2013"
}

@article{Headrick:2014cta,
    author = "Headrick, Matthew and Hubeny, Veronika E. and Lawrence, Albion and Rangamani, Mukund",
    title = "{Causality {\&} holographic entanglement entropy}",
    eprint = "1408.6300",
    archivePrefix = "arXiv",
    primaryClass = "hep-th",
    reportNumber = "DCPT-14-33, BRX-TH-6284",
    doi = "10.1007/JHEP12(2014)162",
    journal = "JHEP",
    volume = "12",
    pages = "162",
    year = "2014"
}

@article{Balasubramanian:2014sra,
    author = "Balasubramanian, Vijay and Chowdhury, Borun D. and Czech, Bartlomiej and de Boer, Jan",
    title = "{Entwinement and the emergence of spacetime}",
    eprint = "1406.5859",
    archivePrefix = "arXiv",
    primaryClass = "hep-th",
    doi = "10.1007/JHEP01(2015)048",
    journal = "JHEP",
    volume = "01",
    pages = "048",
    year = "2015"
}

@article{Czech:2015kbp,
    author = "Czech, Bartlomiej and Lamprou, Lampros and McCandlish, Samuel and Sully, James",
    title = "{Tensor networks from kinematic space}",
    eprint = "1512.01548",
    archivePrefix = "arXiv",
    primaryClass = "hep-th",
    reportNumber = "SU-ITP-15-18, SLAC-PUB-16292",
    doi = "10.1007/JHEP07(2016)100",
    journal = "JHEP",
    volume = "07",
    pages = "100",
    year = "2016"
}

@article{Penington:2019npb,
    author = "Penington, Geoffrey",
    title = "{Entanglement wedge reconstruction and the information paradox}",
    eprint = "1905.08255",
    archivePrefix = "arXiv",
    primaryClass = "hep-th",
    doi = "10.1007/JHEP09(2020)002",
    journal = "JHEP",
    volume = "09",
    pages = "002",
    year = "2020"
}

@article{Almheiri:2019psf,
    author = "Almheiri, Ahmed and Engelhardt, Netta and Marolf, Donald and Maxfield, Henry",
    title = "{The entropy of bulk quantum fields and the entanglement wedge of an evaporating black hole}",
    eprint = "1905.08762",
    archivePrefix = "arXiv",
    primaryClass = "hep-th",
    doi = "10.1007/JHEP12(2019)063",
    journal = "JHEP",
    volume = "12",
    pages = "063",
    year = "2019"
}

@article{Almheiri:2019qdq,
    author = "Almheiri, Ahmed and Hartman, Thomas and Maldacena, Juan and Shaghoulian, Edgar and Tajdini, Amirhossein",
    title = "{Replica wormholes and the entropy of Hawking radiation}",
    eprint = "1911.12333",
    archivePrefix = "arXiv",
    primaryClass = "hep-th",
    doi = "10.1007/JHEP05(2020)013",
    journal = "JHEP",
    volume = "05",
    pages = "013",
    year = "2020"
}

@article{Penington:2019kki,
    author = "Penington, Geoff and Shenker, Stephen H. and Stanford, Douglas and Yang, Zhenbin",
    title = "{Replica wormholes and the black hole interior}",
    eprint = "1911.11977",
    archivePrefix = "arXiv",
    primaryClass = "hep-th",
    doi = "10.1007/JHEP03(2022)205",
    journal = "JHEP",
    volume = "03",
    pages = "205",
    year = "2022"
}

@article{RG1,
    author = "Balasubramanian, Vijay and Kraus, Per",
    title = "{Space-time and the holographic renormalization group}",
    eprint = "hep-th/9903190",
    archivePrefix = "arXiv",
    reportNumber = "HUTP-99-A016, EFI-99-9, NSF-ITP-99-18",
    doi = "10.1103/PhysRevLett.83.3605",
    journal = "Phys. Rev. Lett.",
    volume = "83",
    pages = "3605--3608",
    year = "1999"
}

@article{RG2,
    author = "Myers, Robert C. and Sinha, Aninda",
    title = "{Seeing a \emph{c}-theorem with holography}",
    eprint = "1006.1263",
    archivePrefix = "arXiv",
    primaryClass = "hep-th",
    doi = "10.1103/PhysRevD.82.046006",
    journal = "Phys. Rev. D",
    volume = "82",
    pages = "046006",
    year = "2010"
}

@article{Balasubramanian:2013lsa,
    author = "Balasubramanian, Vijay and Chowdhury, Borun D. and Czech, Bartlomiej and de Boer, Jan and Heller, Michal P.",
    title = "{Bulk curves from boundary data in holography}",
    eprint = "1310.4204",
    archivePrefix = "arXiv",
    primaryClass = "hep-th",
    doi = "10.1103/PhysRevD.89.086004",
    journal = "Phys. Rev. D",
    volume = "89",
    number = "8",
    pages = "086004",
    year = "2014"
}

@article{Headrick:2014eia,
    author = "Headrick, Matthew and Myers, Robert C. and Wien, Jason",
    title = "{Holographic holes and differential entropy}",
    eprint = "1408.4770",
    archivePrefix = "arXiv",
    primaryClass = "hep-th",
    reportNumber = "BRX-TH-6283",
    doi = "10.1007/JHEP10(2014)149",
    journal = "JHEP",
    volume = "10",
    pages = "149",
    year = "2014"
}

@article{Czech:2014ppa,
    author = "Czech, Bart{\l}omiej and Lamprou, Lampros",
    title = "{Holographic definition of points and distances}",
    eprint = "1409.4473",
    archivePrefix = "arXiv",
    primaryClass = "hep-th",
    doi = "10.1103/PhysRevD.90.106005",
    journal = "Phys. Rev. D",
    volume = "90",
    pages = "106005",
    year = "2014"
}

@article{Czech:2015qta,
    author = "Czech, Bartlomiej and Lamprou, Lampros and McCandlish, Samuel and Sully, James",
    title = "{Integral geometry and holography}",
    eprint = "1505.05515",
    archivePrefix = "arXiv",
    primaryClass = "hep-th",
    reportNumber = "SU-ITP-15-07",
    doi = "10.1007/JHEP10(2015)175",
    journal = "JHEP",
    volume = "10",
    pages = "175",
    year = "2015"
}

@article{Hayden:2011ag,
    author = "Hayden, Patrick and Headrick, Matthew and Maloney, Alexander",
    title = "{Holographic mutual information is monogamous}",
    eprint = "1107.2940",
    archivePrefix = "arXiv",
    primaryClass = "hep-th",
    reportNumber = "BRX-TH-638, BRX-TH-638",
    doi = "10.1103/PhysRevD.87.046003",
    journal = "Phys. Rev. D",
    volume = "87",
    number = "4",
    pages = "046003",
    year = "2013"
}

@article{Czech:2026tgj,
    author = "Czech, Bartlomiej and Shuai, Sirui",
    title = "{Renormalization group is the principle behind the holographic entropy cone}",
    eprint = "2601.02472",
    archivePrefix = "arXiv",
    primaryClass = "hep-th",
    doi = "10.1007/JHEP07(2026)165",
    journal = "JHEP",
    volume = "07",
    pages = "165",
    year = "2026"
}

@article{Bao:2015bfa,
    author = "Bao, Ning and Nezami, Sepehr and Ooguri, Hirosi and Stoica, Bogdan and Sully, James and Walter, Michael",
    title = "{The holographic entropy cone}",
    eprint = "1505.07839",
    archivePrefix = "arXiv",
    primaryClass = "hep-th",
    reportNumber = "CALT-TH-2015-020, IPMU15-0074, SLAC-PUB-16294, SU-ITP-15-08, CALT-TH 2015-020, IPMU15-0074, SLAC-PUB-16294, SU-ITP-15/08",
    doi = "10.1007/JHEP09(2015)130",
    journal = "JHEP",
    volume = "09",
    pages = "130",
    year = "2015"
}

@article{nestingisnotcontracting,
    author = "Czech, Bartlomiej and Shuai, Sirui",
    title = "{Nesting is not contracting}",
    eprint = "2501.17222",
    archivePrefix = "arXiv",
    primaryClass = "hep-th",
    doi = "10.1007/JHEP06(2025)122",
    journal = "JHEP",
    volume = "06",
    pages = "122",
    year = "2025"
}

@article{HernandezCuenca:2019wgh,
    author = "Hern{\'a}ndez Cuenca, Sergio",
    title = "{Holographic entropy cone for five regions}",
    eprint = "1903.09148",
    archivePrefix = "arXiv",
    primaryClass = "hep-th",
    doi = "10.1103/PhysRevD.100.026004",
    journal = "Phys. Rev. D",
    volume = "100",
    number = "2",
    pages = "026004",
    year = "2019"
}

@article{Czech:2023xed,
    author = "Czech, Bartlomiej and Shuai, Sirui and Wang, Yixu and Zhang, Daiming",
    title = "{Holographic entropy inequalities and the topology of entanglement wedge nesting}",
    eprint = "2309.15145",
    archivePrefix = "arXiv",
    primaryClass = "hep-th",
    doi = "10.1103/PhysRevD.109.L101903",
    journal = "Phys. Rev. D",
    volume = "109",
    number = "10",
    pages = "L101903",
    year = "2024"
}

@article{Czech:2024rco,
    author = "Czech, Bartlomiej and Liu, Yu and Yu, Bo",
    title = "{Two infinite families of facets of the holographic entropy cone}",
    eprint = "2401.13029",
    archivePrefix = "arXiv",
    primaryClass = "hep-th",
    doi = "10.21468/SciPostPhys.17.3.084",
    journal = "SciPost Phys.",
    volume = "17",
    pages = "084",
    year = "2024"
}

@article{Lieb1973,
  author = {Lieb, Elliott H. and Ruskai, Mary Beth},
  title = {Proof of the strong subadditivity of quantum‐mechanical entropy},
  journal = {J. Math. Phys.},
  volume = {14},
  number = {12},
  pages = {1938--1941},
  year = {1973},
  doi = {10.1063/1.1666274},
  bibcode = {1973JMP....14.1938L},
  issn = {0022-2488},
  publisher = {AIP Publishing}
}

@article{Banados:1992wn,
    author = "Ba{\~n}ados, M{\'a}ximo and Teitelboim, Claudio and Zanelli, Jorge",
    title = "{The black hole in three-dimensional space-time}",
    eprint = "hep-th/9204099",
    archivePrefix = "arXiv",
    reportNumber = "PRINT-92-0151 (CHILE), IASSNS-HEP-92-29",
    doi = "10.1103/PhysRevLett.69.1849",
    journal = "Phys. Rev. Lett.",
    volume = "69",
    pages = "1849--1851",
    year = "1992"
}

@article{Freivogel:2014lja,
    author = "Freivogel, Ben and Jefferson, Ro and Kabir, Laurens and Mosk, Benjamin and Yang, I-Sheng",
    title = "{Casting shadows on holographic reconstruction}",
    eprint = "1412.5175",
    archivePrefix = "arXiv",
    primaryClass = "hep-th",
    doi = "10.1103/PhysRevD.91.086013",
    journal = "Phys. Rev. D",
    volume = "91",
    number = "8",
    pages = "086013",
    year = "2015"
}

@article{Cui:2018dyq,
    author = "Cui, Shawn X. and Hayden, Patrick and He, Temple and Headrick, Matthew and Stoica, Bogdan and Walter, Michael",
    title = "{Bit threads and holographic monogamy}",
    eprint = "1808.05234",
    archivePrefix = "arXiv",
    primaryClass = "hep-th",
    reportNumber = "BRX-6330, Brown-HET-1764, MIT-CTP-5036",
    doi = "10.1007/s00220-019-03510-8",
    journal = "Commun. Math. Phys.",
    volume = "376",
    number = "1",
    pages = "609--648",
    year = "2020"
}

@article{Ryser:1957matrices,
    author = "Ryser, H. J.",
    title = "{Combinatorial properties of matrices of zeros and ones}",
    journal = "Canadian Journal of Mathematics",
    volume = "9",
    pages = "371--377",
    year = "1957",
    doi = "10.4153/CJM-1957-044-3"
}

@article{Kim:2013lonesum,
    author = "Kim, Hyun Kwang and Krotov, Denis S. and Lee, Joon Yop",
    title = "{Poly-Bernoulli numbers and lonesum matrices}",
    journal = "Linear Algebra and its Applications",
    volume = "438",
    number = "7",
    pages = "3107--3123",
    year = "2013",
    eprint = "1103.4884",
    archivePrefix = "arXiv",
    primaryClass = "math.CO",
    doi = "10.1016/j.laa.2012.11.027"
}

@article{Brown:2019python,
    author = "Brown, Adam R. and Gharibyan, Hrant and Penington, Geoff and Susskind, Leonard",
    title = "{The python's lunch: Geometric obstructions to decoding Hawking radiation}",
    journal = "JHEP",
    volume = "08",
    pages = "121",
    year = "2020",
    doi = "10.1007/JHEP08(2020)121",
    eprint = "1912.00228",
    archivePrefix = "arXiv",
    primaryClass = "hep-th"
}

@article{Mollabashi:2014qfa,
    author = "Mollabashi, Ali and Shiba, Noburo and Takayanagi, Tadashi",
    title = "{Entanglement between two interacting CFTs and generalized holographic entanglement entropy}",
    eprint = "1403.1393",
    archivePrefix = "arXiv",
    primaryClass = "hep-th",
    reportNumber = "YITP-14-18, IPMU-14-0049, IPM-P-2014-010, YITP-14-18, IPMU-14-0049, IPM/P-2014/010",
    doi = "10.1007/JHEP04(2014)185",
    journal = "JHEP",
    volume = "04",
    pages = "185",
    year = "2014"
}

@article{Karch:2014pma,
    author = "Karch, Andreas and Uhlemann, Christoph F.",
    title = "{Holographic entanglement entropy and the internal space}",
    eprint = "1501.00003",
    archivePrefix = "arXiv",
    primaryClass = "hep-th",
    doi = "10.1103/PhysRevD.91.086005",
    journal = "Phys. Rev. D",
    volume = "91",
    number = "8",
    pages = "086005",
    year = "2015"
}

@article{Arias:2018tmw,
    author = "Arias, Ra{\'u}l E. and Casini, Horacio and Huerta, Marina and Pontello, Diego",
    title = "{Entropy and modular Hamiltonian for a free chiral scalar in two intervals}",
    eprint = "1809.00026",
    archivePrefix = "arXiv",
    primaryClass = "hep-th",
    doi = "10.1103/PhysRevD.98.125008",
    journal = "Phys. Rev. D",
    volume = "98",
    number = "12",
    pages = "125008",
    year = "2018"
}

@article{Asplund:2016koz,
    author = "Asplund, Curtis T. and Callebaut, Nele and Zukowski, Claire",
    title = "{Equivalence of emergent de Sitter spaces from conformal field theory}",
    eprint = "1604.02687",
    archivePrefix = "arXiv",
    primaryClass = "hep-th",
    doi = "10.1007/JHEP09(2016)154",
    journal = "JHEP",
    volume = "09",
    pages = "154",
    year = "2016"
}

@article{Blanco:2019xwi,
    author = "Blanco, David and P{\'e}rez-Nadal, Guillem",
    title = "{Modular Hamiltonian of a chiral fermion on the torus}",
    eprint = "1905.05210",
    archivePrefix = "arXiv",
    primaryClass = "hep-th",
    doi = "10.1103/PhysRevD.100.025003",
    journal = "Phys. Rev. D",
    volume = "100",
    number = "2",
    pages = "025003",
    year = "2019"
}

@article{Casini:2009sr,
    author = "Casini, H. and Huerta, M.",
    title = "{Entanglement entropy in free quantum field theory}",
    eprint = "0905.2562",
    archivePrefix = "arXiv",
    primaryClass = "hep-th",
    doi = "10.1088/1751-8113/42/50/504007",
    journal = "J. Phys. A",
    volume = "42",
    pages = "504007",
    year = "2009"
}

@article{Chen:2022nwf,
    author = "Chen, Bowen and Czech, Bartlomiej and Hung, Ling-Yan and Wong, Gabriel",
    title = "{Modular parallel transport of multiple intervals in 1+1-dimensional free fermion theory}",
    eprint = "2211.12545",
    archivePrefix = "arXiv",
    primaryClass = "hep-th",
    doi = "10.1007/JHEP03(2023)147",
    journal = "JHEP",
    volume = "03",
    pages = "147",
    year = "2023"
}

@article{Czech:2016xec,
    author = "Czech, Bartlomiej and Lamprou, Lampros and McCandlish, Samuel and Mosk, Benjamin and Sully, James",
    title = "{A stereoscopic look into the bulk}",
    eprint = "1604.03110",
    archivePrefix = "arXiv",
    primaryClass = "hep-th",
    reportNumber = "SU-ITP-16-07",
    doi = "10.1007/JHEP07(2016)129",
    journal = "JHEP",
    volume = "07",
    pages = "129",
    year = "2016"
}

@article{Czech:2017zfq,
    author = "Czech, Bartlomiej and Lamprou, Lampros and McCandlish, Samuel and Sully, James",
    title = "{Modular Berry connection for entangled subregions in AdS/CFT}",
    eprint = "1712.07123",
    archivePrefix = "arXiv",
    primaryClass = "hep-th",
    doi = "10.1103/PhysRevLett.120.091601",
    journal = "Phys. Rev. Lett.",
    volume = "120",
    number = "9",
    pages = "091601",
    year = "2018"
}

@article{Fitzpatrick:2016mtp,
    author = "Fitzpatrick, A. Liam and Kaplan, Jared and Li, Daliang and Wang, Junpu",
    title = "{Exact Virasoro blocks from Wilson lines and background-independent operators}",
    eprint = "1612.06385",
    archivePrefix = "arXiv",
    primaryClass = "hep-th",
    doi = "10.1007/JHEP07(2017)092",
    journal = "JHEP",
    volume = "07",
    pages = "092",
    year = "2017"
}

@article{Czech:2019vih,
    author = "Czech, Bartlomiej and de Boer, Jan and Ge, Dongsheng and Lamprou, Lampros",
    title = "{A modular sewing kit for entanglement wedges}",
    eprint = "1903.04493",
    archivePrefix = "arXiv",
    primaryClass = "hep-th",
    doi = "10.1007/JHEP11(2019)094",
    journal = "JHEP",
    volume = "11",
    pages = "094",
    year = "2019"
}

@article{Chen:2022fbg,
    author = "Chen, Bowen and Czech, Bartlomiej and de Boer, Jan and Lamprou, Lampros and Wang, Zi-zhi",
    title = "{Boundary and bulk notions of transport in the AdS$_3$/CFT$_2$ correspondence}",
    eprint = "2211.15684",
    archivePrefix = "arXiv",
    primaryClass = "hep-th",
    doi = "10.1007/JHEP05(2023)102",
    journal = "JHEP",
    volume = "05",
    pages = "102",
    year = "2023"
}

@article{Shenker:2013yza,
    author = "Shenker, Stephen H. and Stanford, Douglas",
    title = "{Multiple shocks}",
    eprint = "1312.3296",
    archivePrefix = "arXiv",
    primaryClass = "hep-th",
    reportNumber = "SU-ITP-13-24",
    doi = "10.1007/JHEP12(2014)046",
    journal = "JHEP",
    volume = "12",
    pages = "046",
    year = "2014"
}

@article{Balasubramanian:2014hda,
    author = "Balasubramanian, Vijay and Hayden, Patrick and Maloney, Alexander and Marolf, Donald and Ross, Simon F.",
    title = "{Multiboundary Wormholes and Holographic Entanglement}",
    eprint = "1406.2663",
    archivePrefix = "arXiv",
    primaryClass = "hep-th",
    doi = "10.1088/0264-9381/31/18/185015",
    journal = "Class. Quant. Grav.",
    volume = "31",
    pages = "185015",
    year = "2014"
}

@article{Czech:2014tva,
    author = "Czech, Bartlomiej and Hayden, Patrick and Lashkari, Nima and Swingle, Brian",
    title = "{The information theoretic interpretation of the length of a curve}",
    eprint = "1410.1540",
    archivePrefix = "arXiv",
    primaryClass = "hep-th",
    doi = "10.1007/JHEP06(2015)157",
    journal = "JHEP",
    volume = "06",
    pages = "157",
    year = "2015"
}

@article{Maldacena:2013xja,
    author = "Maldacena, Juan and Susskind, Leonard",
    title = "{Cool horizons for entangled black holes}",
    eprint = "1306.0533",
    archivePrefix = "arXiv",
    primaryClass = "hep-th",
    doi = "10.1002/prop.201300020",
    journal = "Fortsch. Phys.",
    volume = "61",
    pages = "781--811",
    year = "2013"
}

@article{Maxfield:2014kra,
    author = "Maxfield, Henry",
    title = "{Entanglement entropy in three dimensional gravity}",
    eprint = "1412.0687",
    archivePrefix = "arXiv",
    primaryClass = "hep-th",
    reportNumber = "DCPT-14-67",
    doi = "10.1007/JHEP04(2015)031",
    journal = "JHEP",
    volume = "04",
    pages = "031",
    year = "2015"
}

@article{Wei:2024kkp,
    author = "Wei, Zixia and Yoneta, Yasushi",
    title = "{Crosscap quenches and entanglement evolution}",
    eprint = "2412.18610",
    archivePrefix = "arXiv",
    primaryClass = "hep-th",
    doi = "10.1007/JHEP05(2026)230",
    journal = "JHEP",
    volume = "05",
    pages = "230",
    year = "2026"
}

@article{Devetak:2008oqm,
    author = "Devetak, Igor and Yard, Jon",
    title = "{Exact Cost of Redistributing Multipartite Quantum States}",
    eprint = "quant-ph/0612050",
    archivePrefix = "arXiv",
    doi = "10.1103/PhysRevLett.100.230501",
    journal = "Phys. Rev. Lett.",
    volume = "100",
    number = "23",
    pages = "230501",
    year = "2008"
}

@article{Fawzi:2015eym,
    author = "Fawzi, Omar and Renner, Renato",
    title = "{Quantum Conditional Mutual Information and Approximate Markov Chains}",
    eprint = "1410.0664",
    archivePrefix = "arXiv",
    primaryClass = "quant-ph",
    doi = "10.1007/s00220-015-2466-x",
    journal = "Commun. Math. Phys.",
    volume = "340",
    number = "2",
    pages = "575--611",
    year = "2015"
}

@article{Morin-Duchesne:2022raf,
    author = {Morin-Duchesne, Alexi and Kl{\"u}mper, Andreas and Pearce, Paul A.},
    title = "{Critical site percolation on the triangular lattice: from integrability to conformal partition functions}",
    eprint = "2211.12379",
    archivePrefix = "arXiv",
    primaryClass = "math-ph",
    doi = "10.1088/1742-5468/acc4b3",
    journal = "J. Stat. Mech.",
    volume = "2304",
    pages = "043103",
    year = "2023"
}

@article{Shiozaki:2015Mobius,
  author        = {Shiozaki, Ken and Sato, Masatoshi and Gomi, Kiyonori},
  title         = {{$Z_2$} topology in nonsymmorphic crystalline insulators:
                   {M{\"o}bius} twist in surface states},
  journal       = {Phys. Rev. B},
  volume        = {91},
  number        = {15},
  pages         = {155120},
  year          = {2015},
  doi           = {10.1103/PhysRevB.91.155120},
  eprint        = {1502.03265},
  archivePrefix = {arXiv},
  primaryClass  = {cond-mat.mes-hall}
}

@article{Hijano:2015zsa,
    author = "Hijano, Eliot and Kraus, Per and Perlmutter, Eric and Snively, River",
    title = "{Witten Diagrams Revisited: The AdS Geometry of Conformal Blocks}",
    eprint = "1508.00501",
    archivePrefix = "arXiv",
    primaryClass = "hep-th",
    doi = "10.1007/JHEP01(2016)146",
    journal = "JHEP",
    volume = "01",
    pages = "146",
    year = "2016"
}

@article{deBoer:2015kda,
    author = "de Boer, Jan and Heller, Michal P. and Myers, Robert C. and Neiman, Yasha",
    title = "{Holographic de Sitter Geometry from Entanglement in Conformal Field Theory}",
    eprint = "1509.00113",
    archivePrefix = "arXiv",
    primaryClass = "hep-th",
    doi = "10.1103/PhysRevLett.116.061602",
    journal = "Phys. Rev. Lett.",
    volume = "116",
    number = "6",
    pages = "061602",
    year = "2016"
}

@article{Horodecki:2005vvo,
    author = "Horodecki, Micha{\l} and Oppenheim, Jonathan and Winter, Andreas",
    title = "{Partial quantum information}",
    eprint = "quant-ph/0505062",
    archivePrefix = "arXiv",
    doi = "10.1038/nature03909",
    journal = "Nature",
    volume = "436",
    number = "7051",
    pages = "673--676",
    year = "2005"
}

@article{Kitaev:1997wr,
    author = "Kitaev, A. Yu.",
    title = "{Fault tolerant quantum computation by anyons}",
    eprint = "quant-ph/9707021",
    archivePrefix = "arXiv",
    doi = "10.1016/S0003-4916(02)00018-0",
    journal = "Annals Phys.",
    volume = "303",
    pages = "2--30",
    year = "2003"
}

\end{document}